\documentclass[10pt,letterpaper]{article}
\usepackage[T1]{fontenc}
\usepackage[utf8]{inputenc}
\usepackage[letterpaper,margin=1in]{geometry}
\usepackage{lmodern,amsmath,graphicx,booktabs,longtable,array}
\usepackage[super,comma,sort&compress,numbers]{natbib}
\usepackage[nopatch=footnote]{microtype}
\usepackage{caption}
\usepackage{needspace}
\usepackage{xcolor}
\definecolor{linkblue}{HTML}{175576}
\usepackage[unicode,bookmarksnumbered=true,bookmarksopen=false,colorlinks=true,allcolors=linkblue]{hyperref}
\hypersetup{pdftitle={A comprehensive benchmark for water with foundation machine learned interatomic potentials},
pdfauthor={Scott Kaiser, Yuxing Peng, Franco Pellegrini, Aidan Lindsay, Kuntal Ghosh, Christopher Knight, Emine Kucukbenli, Gregory A. Voth},
pdfsubject={Manuscript and Supporting Information}}
\makeatletter
\g@addto@macro\UrlBreaks{\do\a\do\b\do\c\do\d\do\e\do\f\do\g\do\h\do\i\do\j\do\k\do\l\do\m\do\n\do\o\do\p\do\q\do\r\do\s\do\t\do\u\do\v\do\w\do\x\do\y\do\z\do\0\do\1\do\2\do\3\do\4\do\5\do\6\do\7\do\8\do\9}
\makeatother
\newcolumntype{L}[1]{>{\raggedright\arraybackslash}p{#1}}
\makeatletter
\def\ps@paper{\def\@oddhead{}\def\@evenhead{}\def\@oddfoot{\hfil{\normalfont\fontsize{10.5}{12.6}\selectfont\thepage}\hfil}\let\@evenfoot\@oddfoot}
\makeatother
\begin{document}
\pdfbookmark[0]{Main manuscript}{paperstart}
\begin{center}
{\LARGE\bfseries A comprehensive benchmark for water with foundation machine learned interatomic potentials\par}
\vspace{1em}
{\large Scott~Kaiser\textsuperscript{1,$\dagger$}, Yuxing~Peng\textsuperscript{2,$\dagger$}, Franco~Pellegrini\textsuperscript{2}, Aidan~Lindsay\textsuperscript{1}, \\[.25em]Kuntal~Ghosh\textsuperscript{1}, Christopher~Knight\textsuperscript{3}, Emine~Kucukbenli\textsuperscript{2}, Gregory~A.~Voth\textsuperscript{1,*}\par}
\vspace{.7em}
{\small
\textsuperscript{\textit{1}} \textit{Chicago Center for Theoretical Chemistry, Department of Chemistry, The University of Chicago, 5735 South Ellis Avenue, Chicago, Illinois 60637, United States}\par\textsuperscript{\textit{2}} \textit{NVIDIA Corporation, 2788 San Tomas Expressway, Santa Clara, California 95051, United States}\par\textsuperscript{\textit{3}} \textit{Computational Science Division, Argonne National Laboratory, 9700 South Cass Avenue, Lemont, Illinois 60439, United States}\par}
\vspace{.5em}
{\small $^\ast$Corresponding Author: \href{mailto:gavoth@uchicago.edu}{gavoth@uchicago.edu}\\
$^\dagger$S.K. and Y.P. contributed equally to this work.\par}
\end{center}

\begin{abstract}
Foundation machine learned interatomic potentials (FMLIPs) may provide for transferable and accurate
simulations of complex chemical systems where polarization, charge transfer, and bond rearrangements can
be important. Their ability to faithfully reproduce the competing many-body interactions that govern
liquid water is crucial for their application to condensed phase aqueous simulation, and a test of FMLIP
capability in its own right. We benchmark here a number of frontier FMLIPs against experiment,
established water potentials, and coupled-cluster energies, while examining thermodynamics, liquid
structure, transport, and collective orientational correlations. Agreement with experiment varies
substantially across observables: several models predict overly dense liquids with reduced tetrahedral
order, and agreement in individual properties does not ensure an accurate overall description. Many-body
decomposition of water cluster interaction energies reveals both inheritance of electronic structure
reference biases and energy cancellation between body orders as contributions to condensed phase errors.
Together, the results show that accurate total cluster energies or isolated bulk observables can conceal
deficiencies in the underlying interactions and collective organization of liquid water. Assessing these
quantities together provides a stringent test of whether apparently successful predictions reflect
transferable molecular physics or compensating errors.
\end{abstract}

\section{Introduction}\label{main:1}

Water is the bedrock of virtually all of biochemistry and many areas of materials chemistry. A physically
faithful depiction of aqueous condensed-phase dynamics is crucial for predictive simulations of the
solvation of proteins and biomolecules (and thus their structure, dynamics, and
thermodynamics),\cite{m001,m002,m003} the transport of water and ions through channels and
pores,\cite{m004,m005} aqueous acid--base chemistry and proton transport,\cite{m006,m007} and the
titration of amino acids,\cite{m008} to name just a few among many other applications.

Empirical molecular water models have been used extensively for the past 50 years in the study of water
and aqueous systems, beginning with the work of Stillinger and Rahman in the early 1970s.\cite{m009,m010}
This led, in the following decade, to the development of computationally inexpensive, fixed-site rigid
water models like SPC, SPC/E, TIP3P, and TIP4P,\cite{m011,m012,m013} followed by refinements such as
TIP4P/2005\cite{m014} that improved the description of thermodynamic and phase behavior while maintaining
the same basic functional form. Despite well-known deficiencies in its description of neat water
structure, transport, and thermodynamics,\cite{m015,m016} TIP3P remains ubiquitous in biomolecular
simulation because extensive parameter ecosystems for the simulation of ions, small molecules, and
proteins were subsequently developed around it.\cite{m017} In parallel, various efforts have aimed to
reconcile approximations of the rigid, fixed-site paradigm. Flexible potentials such as SPC/Fw\cite{m018}
and q-TIP4P/F\cite{m019} introduced intramolecular degrees of freedom, with variants designed
particularly for the treatment of nuclear quantum effects via path integral simulations.\cite{m020}
Polarizable models removed the fixed-charge limitation and allow for water to polarize in response to
changes in the chemical environment via fluctuating charges,\cite{m021} induced dipoles and
multipoles,\cite{m022} and classical Drude oscillators.\cite{m023} More recently, largely \textit{ab
initio} derived many-body potentials like MB-pol\cite{m024,m025,m026,m027} have achieved a remarkably
accurate and unified description of water across the phase diagram by fitting low order many-body
interactions to high level electronic structure data and describing higher order induction with explicit
polarization.

Ab initio molecular dynamics (AIMD) studies of water have also been carried out,\cite{m028,m029,m030} in
particular with density functional theory (DFT), an electronic structure theory which is renowned for its
favorable cost-to-accuracy ratio.\cite{m031} In contrast to empirical models, polarization and charge
transfer emerge naturally from the explicit consideration of electronic density. However, AIMD studies of
water face several limitations due to 1) the high computational expense of DFT and 2) approximations
within the DFT exchange-correlation functional. Perhaps the most infamous examples come from DFT studies
of water with generalized gradient approximation (GGA) functionals, in particular the
Perdew--Burke--Ernzerhof (PBE) functional.\cite{m032} AIMD of water with semi-local GGA functionals
predicts an overstructured and underdiffusive liquid that does not exhibit the correct phase
behavior.\cite{m033,m034,m035} More advanced hybrid and meta-GGA based DFTs perform more sensibly at
near-ambient conditions.\cite{m030} In particular, models trained on SCAN data have reproduced many
features of the experimental phase diagram.\cite{m036} However, no single DFT method has managed to
capture the complete phase diagram correctly\cite{m037} (something, by contrast, the MB-pol potential
has achieved).\cite{m038}
A tension emerges in that it is often only feasible to validate DFT accuracy on microscopic measures of
water accuracy, i.e., the energy and force errors of water clusters against wavefunction methods. This
validation is necessary but not sufficient to guarantee that the downstream structure, dynamics, and
thermodynamics of liquid water will be accurate. Consequently, empirical potentials often reproduce
nonreactive bulk properties more accurately---and at vastly lower cost---than AIMD.

Machine Learned Interatomic Potentials (MLIPs) have advanced in the past four years, with a promise to
significantly impact the field by providing an accurate surrogate for expensive first principles
electronic structure calculations at a fraction of the cost for applications which principally require
evaluation and time-propagation of the energies and forces. If realized, this would allow for more
accurate force fields for molecular simulation, at a cost only moderately higher than classical
(empirical) force fields. Furthermore, they may allow for the more routine sampling of chemical
reactions. The evolution of MLIPs has been described at length elsewhere,\cite{m039,m040} but we briefly
outline the dominant paradigms here to contextualize where things stand at present. The field draws its
roots from the work of Behler-Parrinello in 2007.\cite{m041} In the past 20 years, the field has moved to
increasingly expressive and data-efficient representations: from early hand designed Behler-Parrinello
symmetry functions towards approaches based on graph neural network (GNN) representations of atoms, where
information is exchanged via message passing.\cite{m042,m043} Subsequent developments have included
equivariant representations\cite{m044,m045} and schemes to incorporate long-range
effects.\cite{m046,m047,m048} Recently, graph and attention-based models have been proposed to prioritize
computational scalability without necessarily enforcing full equivariance.\cite{m049,m050,m051}
Transformer architectures include the Point Edge Transformer (PET), which can be symmetrized to
enforce rotational equivariance,\cite{pozdnyakov2023pet} and EquiformerV3, which incorporates
$SE(3)$ equivariance directly into graph attention.\cite{liao2026equiformerv3}

In addition to architectural changes, there has been a significant shift in training paradigms. Early
efforts typically trained an MLIP with a modest amount of data ($10^{3}$--$10^{6}$ atomic configurations)
for a specific chemical system or task. While task-specific MLIPs generally perform well as a surrogate
given a narrow enough scope, they can be arduous to train, requiring significant compute time and careful
dataset construction to avoid physical failures from out-of-distribution configurations, such as rare
events.\cite{m052,m053,m054} In the past three years, the availability of large, general-purpose datasets
like OMat24\cite{m055} and OMol25\cite{m056} have enabled the development of \textit{foundation models},
where an MLIP with millions of parameters is trained on a large dataset of $10^{7}$ or more atomic
configurations with a wider coverage of chemical space. Often, these foundation MLIPs (FMLIPs) will
outperform task-specific MLIPs on specialized tasks, without any system-specific optimization, and (due
to the breadth of their pretraining data) can be more robust to encountering out-of-distribution
configurations during inference.\cite{m057,m058} Crucially, these FMLIPs may not typically require
system-specific optimization or fine-tuning to provide reasonable accuracy, and, if fine tuning is
necessary or desired, it is usually more data efficient, often requiring around $10^{2}$--$10^{3}$ atomic
configurations.\cite{m059,m060} Training data for current FMLIPs consist overwhelmingly of energies and
forces obtained from DFT calculations, although several recent models have begun to incorporate reference
data from more expensive and more accurate correlated wavefunction methods.\cite{m061,m062,m063}

An MLIP trained on a given corpus of electronic structure data will tend to inherit any systematic biases
or flaws in the underlying DFT.\cite{m064,m065} This---in addition to the MLIP architecture and inductive
biases chosen---comprises the primary sources of error in an FMLIP. As FMLIPs have become more and more
capable, and are used in more areas of chemistry, a prerequisite to their routine use in the many areas
of aqueous chemistry, biochemistry, and molecular biology that rely on an accurate water model is to
establish a clear picture of exactly where---and to what extent---a given FMLIP accurately depicts the
structure, dynamics, and thermodynamics of water. Furthermore, an accurate, first-principles description
of structural, dynamic, and thermodynamic water properties across the temperature and phase diagram can
require a strong understanding and correct balance of subtle many-body effects. Therefore, water reflects
a key benchmark and a stringent test of FMLIP capabilities in this regard. In this work, we assess a
number of the current generation of foundation models for water structure, dynamics, and thermodynamics,
thereby aiming to provide a useful guide to the strengths and deficiencies of these models to motivate
their use in aqueous chemistry and their improvement.

\section{Results \& Discussion}\label{main:2}

\subsection{Models Benchmarked}\label{main:2.1}

We benchmarked thirteen water models spanning three families. Two widely used rigid, fixed-charge force
fields---TIP3P\cite{m012} and OPC\cite{m066}---establish what careful empirical parameterization
achieves. MB-pol in its original parametrization,\cite{m025,m026} a many-body polarizable potential with
key terms fit to high-level electronic structure data, serves as the \textit{ab initio}-quality
reference.

The remaining ten are learned-potential variants spanning foundation and task-specific models. In many
cases, there are several variants of a given FMLIP, differing by model size or version. We provide more
detailed in-family comparisons in the Supporting Information (SI) and generally present the best
performing models in the main text. All models are available for interactive comparison on our online
dashboard (\url{https://uchicago-voth.github.io/water-benchmarks/}).

The model families studied are as follows:

\begin{itemize}\setlength{\itemsep}{3pt}\setlength{\parsep}{0pt}

\item \textbf{MACE-OFF},\cite{m067} an FMLIP based on the Message Passing Atomic Cluster Expansion (MACE)
architecture developed by the Csányi group.\cite{m045} The MACE architecture utilizes an
$E(3)$-equivariant message-passing GNN that explicitly constructs higher body-order correlations through
atomic cluster expansion (ACE) tensor products of pooled neighbor features. It is designed for neutral,
closed-shell organic systems containing H, C, N, O, F, P, S, Cl, Br, and I. It is trained on the SPICE
dataset\cite{m068} at the $\omega$B97M-D3(BJ)/def2-TZVPPD level of theory. The medium MACE-OFF24 model
(OFF24-M) is presented in the main text.

\item \textbf{MACE-MH-1},\cite{m069} a MACE FMLIP with modifications to the original architecture that
include nonlinear factors in the tensor decomposition of the product basis. It was trained using a
cross-learning procedure to incorporate datasets at several levels of theory, starting with pre-training
on the OMat24 dataset\cite{m055} of inorganic crystals at the PBE and PBE+$U$ levels of theory. A
multi-head replay post-training process\cite{m058,m069} then incorporated several additional datasets.
For this work, we assess the heads trained on SPICE-1 and OMol-1\%,\cite{m069} corresponding to
SPICE\cite{m068} and 1\% of OMol25,\cite{m056} respectively; we refer to them as MH-1/SPICE and
MH-1/OMol.

\item \textbf{MACE-POLAR},\cite{m048} a MACE FMLIP that explicitly incorporates long-range electrostatics
and polarization through field-dependent updates of learned atomic multipoles, with a learned
equilibration scheme enforcing the total charge and spin. It is trained on the OMol25 dataset\cite{m056}
at the $\omega$B97M-V/def2-TZVPD level of theory. MACE-POLAR-1-M (POLAR-M) is presented in the main text.

\item \textbf{Equivariant Smooth Energy Network-OMol (eSEN-OMol)}, an FMLIP based on the eSEN
architecture,\cite{m070} featuring an edge-aligned equivariant message-passing graph neural network (GNN)
developed by the Meta FAIR Chemistry team. It is trained on the OMol25 dataset\cite{m056} at the
$\omega$B97M-V/def2-TZVPD level of theory. The small conserving model is benchmarked and referred to as
eSEN in the main text.

\item \textbf{The Universal Model for Atoms (UMA)},\cite{m057} an FMLIP developed by FAIR Chemistry at
Meta using an eSEN-derived equivariant message-passing architecture. Its small and medium variants
incorporate a mixture of linear experts within the equivariant convolutional layers. It is trained on
several large datasets, including OMol25,\cite{m056} OMat24,\cite{m055} OC20,\cite{m071} and
ODAC25,\cite{m072} spanning approximately 500 million training examples and multiple levels of DFT.
UMA-S~1.2.1 with the OMol task is benchmarked and referred to as UMA in the main text.

\item \textbf{DPA4},\cite{m073} an FMLIP implemented in DeePMD-kit using an $SE(3)$-equivariant
message-passing architecture. Its edge-conditioned, multi-focus attention (EMFA) convolution combines
low-rank coupling of edge and node features in bond-aligned $SO(2)$ frames with attention-based message
aggregation. Forces are obtained conservatively, as gradients of the predicted energy. DPA4 is trained on
the OMol25 dataset.\cite{m056} DPA4 Air is presented in the main text, and the Neo and Nano variants in
the SI.

\item \textbf{OrbMol-v2}, from a series of FMLIPs developed by Orbital Materials using the Orb\cite{m074}
and Orb-v3\cite{m050} architectures. Orb is a non-equivariant message-passing GNN architecture that
learns approximate rotational symmetry from data rather than enforcing it in the architecture. OrbMol-v2
is trained on OMol25\cite{m056} and OPoly26\cite{m075}, incorporating explicit long-range Coulomb
interactions through learned atomic charges and a charge-conditioned energy readout. OrbMol-v2 is
benchmarked with conservative force prediction.

\item \textbf{revPBE-D3OPT},\cite{m076} a task-specific water MLIP based on the MACE architecture,
developed by Ferretti et al. Its reference energies and forces are computed using the revPBE GGA
functional with D3 dispersion parameters reoptimized against diffusion Monte Carlo interaction energies
for liquid water. The training set comprises liquid-water configurations initially sampled using
TIP4P/2005 and subsequently expanded through active learning with classical and path-integral molecular
dynamics.

\item \textbf{SPLICE},\cite{m077} a series of FMLIPs developed by the authors that are specialized for
biomolecular systems and aim to strike a balance between efficiency and accuracy. They are based on the
MACE architecture and trained on the SPICE\cite{m068} and OMol25\cite{m056} datasets. SPLICE (SPLine
Interatomic Cluster Expansion) is designed for inference speed: it retains MACE's equivariant message
passing and correlation-order-three symmetric contractions, but replaces the radial basis with learnable
free-knot cubic splines evaluated inside a fused message-passing kernel, and it decouples the width of
the edge tensor product from that of the node features. All variants use a 6~\AA{} cutoff and spherical
harmonics up to $l = 3$, and none includes explicit long-range electrostatics. Four variants are
benchmarked. SPLICE-L (9.4~M parameters, two interaction layers) is trained on the neutral molecules of
the curated SPICE~2 dataset.\cite{m078} SPLICE-C-L has the same layer widths (12.2~M parameters) but is
also trained on the charged SPICE~2 systems, which add five elements, and is conditioned on the total
charge and spin multiplicity. SPLICE-C-S (0.70~M parameters) is trained on the same data with four-fold
narrower channels and only scalar features passed between layers. SPLICE-OMol-7 (214~M parameters, three
interaction layers, charge- and spin-conditioned) is trained on OMol25. The SPICE-trained variants thus
share the $\omega$B97M-D3(BJ)/def2-TZVPPD level of theory of MACE-OFF, and SPLICE-OMol-7 the
$\omega$B97M-V/def2-TZVPD level of the other OMol25 models. SPLICE-L is presented in the main text and
the other variants in the SI.

\end{itemize}

Simulations follow a common constant
$\mathit{NPT}$~$\rightarrow$~$\mathit{NVT}$~$\rightarrow$~$\mathit{NVE}$ ensemble protocol (see Methods).
The force fields and the MLIPs use $N = 1000$ water molecules; MB-pol, which is roughly two orders of
magnitude more expensive per step and evaluated through a separate many-body driver, uses $N = 256$. The
empirical force-field $\mathit{NPT}$/$\mathit{NVT}$ campaign employed six temperatures (275, 277.15, 280,
290, 298.15 and 310~K), with five MD replicas per state for the rigid models and three for the flexible
fixed-charge models. MB-pol and most MLIPs used three replicas at four temperatures (277.15, 290, 298.15
and 310~K). For both rigid and flexible fixed-charge models, the separate $\mathit{NVE}$ comparisons use
one trajectory per state at those four temperatures. Simulation coverage, analyzed windows and
observable-specific exclusions are specified in the SI, Section~S1, Tables~S2 and~S5, and the numerical
supplement. Following standard practice for this class of comparison, each model is simulated and
analyzed with the molecular flexibility for which it is valid: the rigid-fitted force fields rigid, and
the flexible potentials (MB-pol and every MLIP) flexible. We organize the discussion around three classes
of observable---equilibrium thermodynamics, liquid structure, and liquid dynamics---some models perform
well on various thermodynamic properties yet poorly on structure or dynamics, or vice versa, so it is
essential to look at the results holistically.

\subsection{Equilibrium density and thermal expansion}\label{main:2.2}

\begin{table}[!htbp]
    \centering
    \small
    \caption{Near-ambient thermodynamic properties of water predicted by selected FMLIPs.}
    \label{tab:thermodynamic-properties}
    \setlength{\tabcolsep}{6pt}
    \renewcommand{\arraystretch}{1.15}
    \begin{tabular}{@{}lccc@{}}
        \toprule
        Model & $\kappa_T$ & $\alpha_p$ & $\Delta H_{\mathrm{vap}}$ \\
        & (GPa$^{-1}$) & ($10^{-4}$ K$^{-1}$) & (kcal/mol) \\
        \midrule
        MH-1 (OMol)        & $0.330 \pm 0.025$ & $3.25 \pm 0.84$ & $11.524 \pm 0.010$ \\
        MH-1 (SPICE)       & $0.449 \pm 0.059$ & $3.93 \pm 0.57$ & $10.802 \pm 0.006$ \\
        POLAR-M            & $0.346 \pm 0.014$ & $7.70 \pm 0.73$ & $11.486 \pm 0.013$ \\
        UMA                & $0.290 \pm 0.035$ & $5.96 \pm 0.92$ & $11.572 \pm 0.004$ \\
        DPA4 Air           & $0.395 \pm 0.031$ & $2.08 \pm 0.78$ & $11.686 \pm 0.004$ \\
        eSEN               & $0.295 \pm 0.035$ & $7.68 \pm 0.69$ & $11.723 \pm 0.004$ \\
        OrbMol-v2          & $0.331 \pm 0.048$ & $5.28 \pm 0.54$ & $11.528 \pm 0.015$ \\
        OFF24-M            & $0.426 \pm 0.022$ & $9.26 \pm 1.23$ & $11.257 \pm 0.017$ \\
        SPLICE-L           & $0.626 \pm 0.042$ & $4.41 \pm 0.69$ & $10.774 \pm 0.053$ \\
        revPBE-D3OPT (MLIP) & $0.329 \pm 0.085$ & $3.31 \pm 0.70$ & $21.535 \pm 0.013$ \\
        \midrule
        MB-pol             & $0.434 \pm 0.022$ & $3.83 \pm 0.82$ & $10.93$ \\
        Experiment         & $0.452$          & $2.573$         & $10.519$ \\
        \bottomrule
    \end{tabular}
\end{table}

\begin{figure}[tbp]
\centering
\includegraphics[width=\linewidth,height=.61\textheight,keepaspectratio]{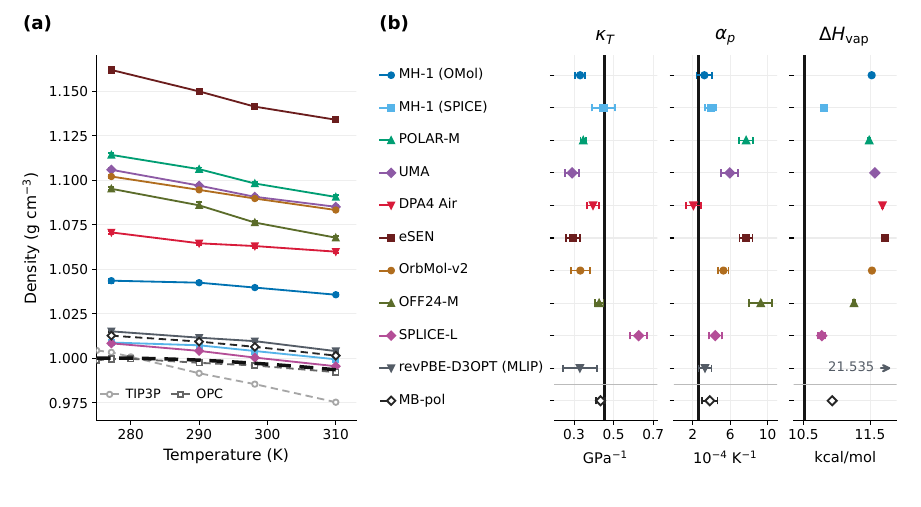}
\caption{\textbf{Thermodynamics of water predicted by selected FMLIPs.} (a) Density at near-ambient temperatures
from constant $\mathit{NPT}$ simulations at 1~bar, except MB-pol and DPA4 at 1~atm. (b) Isothermal
compressibility $\kappa_{T}$, thermal expansivity $\alpha_{p}$, and enthalpy of vaporization $\Delta
H_{\mathrm{vap}}$ near 298.15~K. The black density curve and reference lines in the property columns
denote experiment.\cite{m079} Points in (b) show model estimates, with error bars giving the
property-specific uncertainties defined in Methods. The arrow marks the off-scale revPBE-D3OPT
vaporization enthalpy; its numerical value is retained. The revPBE-D3OPT gas-reference discrepancy with
the original study\cite{m076} is discussed in the SI. Simulation and calculation details are presented in
Methods, with additional model comparisons in the SI.}
\label{fig:thermo}
\end{figure}

Figure~\ref{fig:thermo}(a) shows the mass density across the temperature range. All MLIPs examined here
exhibit their highest sampled density at 277.15 K, close to the experimental temperature of maximum
density under standard atmospheric pressure. Both MH-1 heads reproduce the pronounced flattening of the
experimental density curve upon cooling toward this temperature, whereas several other FMLIPs continue to
exhibit substantial increases in density. As 277.15 K is the lowest temperature we sampled for the MLIPs,
additional simulations at lower temperatures would be required to establish whether they reproduce the
density maximum itself. At 298.15~K, the two empirical force fields are essentially exact ($- 1.2\%$ for
TIP3P, $- 0.1\%$ for OPC), which is expected and helps to validate the workflow applied to all of the
models. MB-pol, which was not fitted to bulk density, reproduces it to within approximately $1\%$ at
ambient temperature.

The FMLIPs behave very differently: \textit{every} machine-learned potential examined here predicts water
that is too dense (in contrast to the common intuition that DFT \textit{underestimates} the density of
water, which is true of most GGA functionals).

The models fall into three buckets: 1) those which overestimate density by a very small amount, roughly
within noise, 2) those which overestimate density by a somewhat larger amount, roughly $5\%$. 3) Those
which overestimate density by a substantially larger amount, roughly $10\text{--}15\%$, consistent with
B97-family DFT. MACE-MH-1/SPICE ($+ 0.7\%$), revPBE-D3OPT ($+ 1.2\%$), and SPLICE-L ($+ 0.3\%$) fall into
the first category, giving deviations comparable to classical MB-pol. Then, MACE-MH-1/OMol ($+ 4.3\%$)
and DPA4 Air ($+ 6.6\%$) fall into the second. OFF24-M, OrbMol-v2, POLAR-M, and UMA fall into the third,
predicting substantially larger excesses, approximately $8$--$10\%$. eSEN gives the largest excess among
the models shown, $+ 14.5\%$.

The thermal expansivity, $\alpha_{p}$, quantifies the temperature dependence apparent in the density
curves (Figure~\ref{fig:thermo}(a,b), Table~\ref{tab:thermodynamic-properties}). Several models exhibit
an incorrect density--temperature relationship, precluding the density overestimate from being
straightforwardly solved by a constant offset. POLAR-M and eSEN have ambient expansivity estimates
approximately three times the experimental value, with OFF24-M's estimate slightly larger and UMA's
slightly lower. OrbMol-v2 yields an estimate roughly twice experiment. MH-1/SPICE, MH-1/OMol, and
revPBE-D3OPT show more moderate excesses, yielding predictions comparable to classical MB-pol. Despite
its nearly experimental ambient density, SPLICE-L overestimates the expansivity by about $70\%$. DPA4 Air
is the only model to give an estimate lower than experiment.

Isothermal compressibilities, obtained from pressure--density relations or $\mathit{NPT}$ volume
fluctuations as described in Methods, provide a complementary test of the pressure response
(Figure~\ref{fig:thermo}(b), Table~\ref{tab:thermodynamic-properties}). MH-1/SPICE agrees closely with
experiment, giving $0.449 \pm 0.059\,{\mathrm{G}\mathrm{P}\mathrm{a}}^{-1}$, compared with $0.452$
experimentally. OFF24-M also gives a relatively close estimate, $0.426 \pm 0.022$, despite its excessive
density and thermal expansivity. MH-1/OMol, POLAR-M, OrbMol-v2, and revPBE-D3OPT have ambient
compressibilities approximately $25\%$ below experiment. UMA and eSEN give still smaller values, $0.290
\pm 0.035$ and $0.295 \pm 0.035$, respectively, around $35\%$ below experiment. DPA4 Air gives $0.395 \pm
0.031$, roughly $15\%$ below experiment, whereas SPLICE-L gives $0.626 \pm 0.042$, $40\%$ above it. Thus,
errors in equilibrium density, temperature dependence, and pressure response do not follow a single,
simple ordering across models.

The available foundation model vaporization enthalpy estimates all exceed experiment, by between
$2$--$12\%$ (Figure~\ref{fig:thermo}(b), Table~\ref{tab:thermodynamic-properties}). MH-1/SPICE and
SPLICE-L show modest excesses of $2.7\%$ and $2.4\%$, respectively, comparable to classical MB-pol's
$3.9\%$, whereas MH-1/OMol, POLAR-M, UMA, OrbMol-v2, and OFF24-M show larger deviations. DPA4 Air and
eSEN give $11.686 \pm 0.004$ and $11.723 \pm 0.004$~kcal/mol, respectively, corresponding to excesses of
$11.1\%$ and $11.4\%$. The much larger revPBE-D3OPT discrepancy arises primarily from its incorrect
isolated monomer energy, which we discuss further in Section~\ref{sec:isomers}.

MACE-MH-1 (SPICE head) provides the best overall thermodynamic performance among the MLIPs, with the OMol
head close behind. The task-specific revPBE-D3OPT also performs well on condensed-phase properties. It is
worth noting that revPBE-D3OPT is derived from a lower-quality GGA DFT, and yet it overall performs
better on these thermodynamic questions than the models trained on the more sophisticated $\omega$B97M-V.
The primary limitation of the revPBE-D3OPT model becomes apparent when looking at $\Delta
H_{\mathrm{vap}}$, where it misses dramatically, due to a lack of understanding of the isolated monomer
energetics.

\subsection{Liquid structure}\label{main:2.3}

\begin{figure}[tbp]
\centering
\includegraphics[width=\linewidth,height=.61\textheight,keepaspectratio]{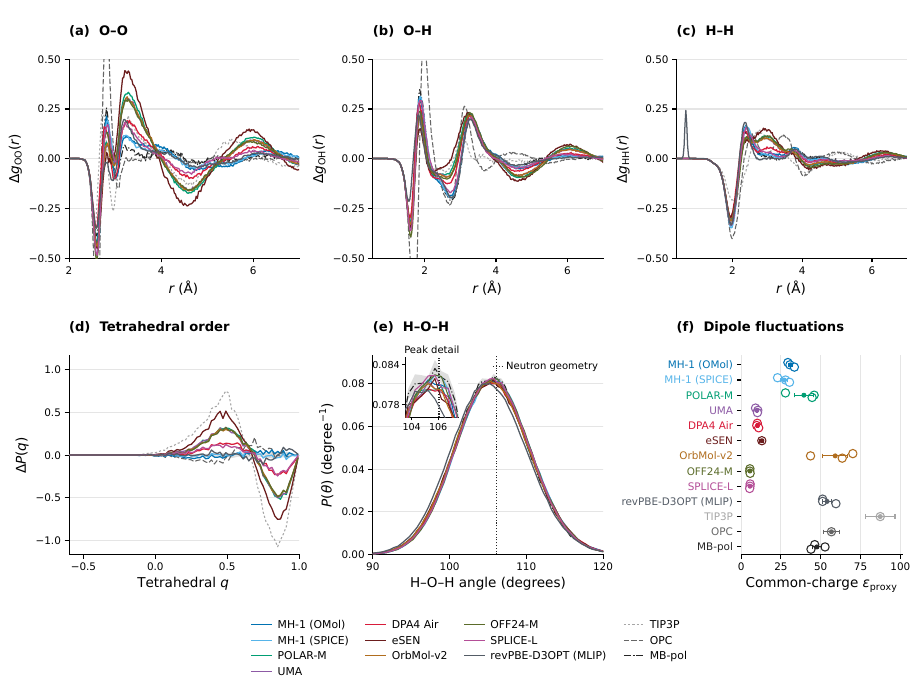}
\caption{\textbf{Local structure and collective dipole response of water predicted by selected FMLIPs.} (a--c)
Errors of the O--O, intermolecular O--H, and intermolecular H--H radial distribution functions from
experimental reference data.\cite{m080} (d) Deviations of the tetrahedral-order distribution $P(q)$ from
classical MB-pol.\cite{m026} (e) Absolute intramolecular H--O--H angular distributions, with an inset
magnifying the peak region. The dotted vertical line indicates the peak angle inferred from neutron
diffraction O--D and D--D distances.\cite{m081} (f) Collective dipole fluctuation proxy
$\epsilon_{\mathrm{proxy}}$ evaluated using fixed charges. Full distributions, O--O--O angular
distributions, convergence checks, and additional model comparisons are available in the SI.}
\label{fig:structure}
\end{figure}

Figures~\ref{fig:structure}(a--c) compare the calculated radial distribution functions (without nuclear
quantum effects) with the experimental reference distributions obtained by Soper from a joint analysis of
X-ray and neutron scattering data.\cite{m080} Most models overestimate the first O--O peak. Despite their
nearly experimental equilibrium densities, OPC substantially overestimates its height, while TIP3P shows
a smaller excess. Among the MLIPs, the revPBE-D3OPT model most closely reproduces the experimental peak
height. eSEN, UMA, OrbMol-v2, and POLAR-M show small excesses, followed by OFF24-M, DPA4 Air, and
SPLICE-L. Both MACE-MH-1 variants and classical MB-pol give somewhat larger peaks.

More important than the first peak height are the first minimum and second maximum, which indicate the
separation of the solvent shells and thus the hydrogen-bond network of the liquid. Classical MB-pol and
both MACE-MH-1 variants retain a pronounced first minimum and second maximum, with the revPBE-D3OPT MLIP
showing a broadly similar shell structure. SPLICE-L and DPA4 Air show moderately weaker shell separation.
The first minimum is substantially filled in for OFF24-M, POLAR-M, OrbMol-v2, UMA, and most strongly for
eSEN, whose second shell maximum is also poorly resolved. Thus, eSEN's nearly experimental first peak
height coexists with pronounced errors in the surrounding shell structure.

The tetrahedral order distributions provide a complementary test of the angular organization of the
oxygen network (Figure~\ref{fig:structure}(d)). Both MACE-MH-1 variants and the revPBE-D3OPT MLIP closely
follow classical MB-pol. SPLICE-L and DPA4 Air, show an intermediate reduction in tetrahedral order. UMA,
POLAR-M, OrbMol-v2, and OFF24-M have fewer highly tetrahedral environments and greater probability at
intermediate $q$, while eSEN shows the strongest reduction among the MLIPs. Together, the reduced
tetrahedral order and shallower first minimum in $g_{\mathrm{OO}}$ indicate an unphysically disordered
hydrogen-bond network, consistent with the excessive densities predicted by these models.

The MLIPs also overestimate the first intermolecular O--H and H--H peaks
(Figure~\ref{fig:structure}(b,c)). Both MACE-MH-1 variants, SPLICE-L, and DPA4 Air give peak heights
broadly similar to classical MB-pol, including its deviations from experiment. UMA, POLAR-M, OrbMol-v2,
and OFF24-M generally have smaller excesses, while eSEN has the smallest O--H peak excess among the MLIPs
despite its poor oxygen network structure. In contrast to the O--O RDF results, these deviations from
experiment generally indicate the neglect of nuclear quantum effects rather than an incorrect solvent
environment. Feynman path integral simulations of MB-pol have been shown to soften the first
intermolecular O--H and H--H peaks, improving agreement with experiment. We expect the same would hold
for those MLIP simulations that most closely match the classical MB-pol results.\cite{m082}

In contrast to the intermolecular geometry, the intramolecular geometry is remarkably uniform. The
H--O--H angle distributions (Figure~\ref{fig:structure}(e)) of all flexible models have mean angles
between $105^{\circ}$ and $106^{\circ}$ and standard deviations close to $5^{\circ}$. Despite substantial
differences in density and solvent-shell structure, the models agree on the mean molecular angle to
within a degree. The physics that separates them is thus unambiguously intermolecular---the description
of hydrogen bonding and many-body polarization---rather than any deficiency in the intramolecular
potential.

\subsection{Dynamics: self-diffusion and reorientation}\label{main:2.4}

\begin{figure}[tbp]
\centering
\includegraphics[width=\linewidth,height=.61\textheight,keepaspectratio]{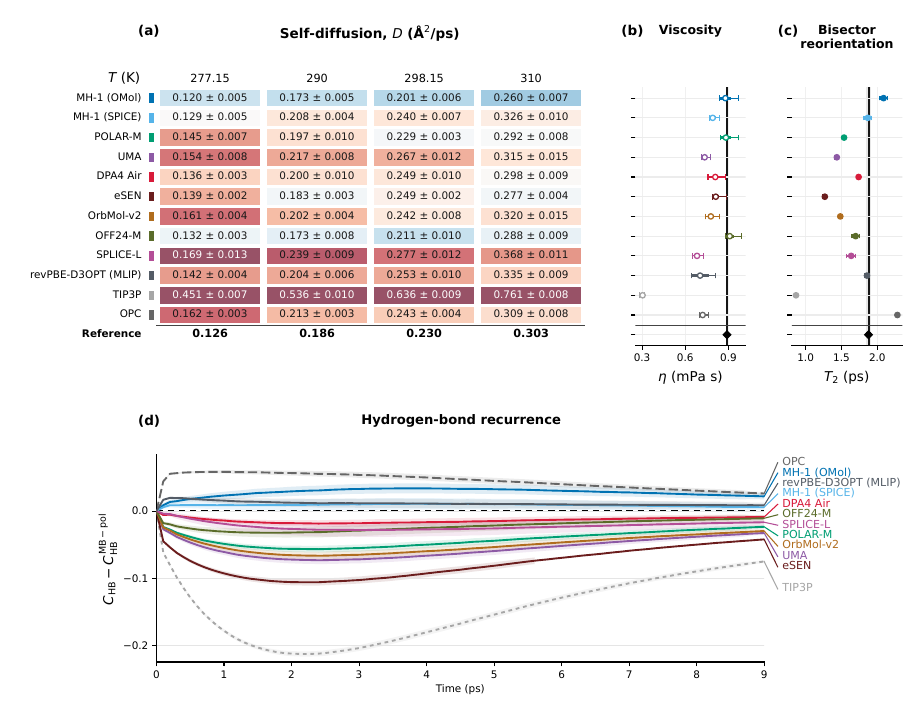}
\caption{\textbf{Transport and molecular relaxation of water predicted by selected FMLIPs.} (a) Self-diffusion
coefficients $D$ from constant $\mathit{NVE}$ simulations, in
$\text{\AA{}}^{2}\,{\mathrm{p}\mathrm{s}}^{-1}$, including Yeh--Hummer finite-size corrections using the
viscosity evaluated for each model and state.\cite{m083} Columns give nominal temperatures; cell shading
compares with experiment at the measured temperatures (blue: lower; red: higher), saturating at $\pm
30\%$. The bold reference row gives experimental values at the nominal temperatures.\cite{m084} (b)
Near-ambient viscosity $\eta$; thick bars show sampling uncertainty, and thin bars additionally include
sensitivity to the extrapolation. (c) Reorientation times $T_{2}$ from exponential fits to the
second-rank molecular-bisector correlation function $C_{2}(t) = \langle P_{2}\lbrack\mathbf{u}(0) \cdot
\mathbf{u}(t)\rbrack\rangle$. Black reference markers in (b,c) denote experiment and classical MB-pol,
respectively.\cite{m026,m079} (d) Intermittent hydrogen-bond recurrence relative to MB-pol,
$C_{\mathrm{HB}}(t) - C_{\mathrm{HB}}^{\text{MB-pol}}(t)$; bands show combined model and reference
sampling uncertainty. Panels (b--d) use near-ambient $\mathit{NVE}$ data. Simulation states, uncertainty
definitions, and additional comparisons are presented in Methods and the SI.}
\label{fig:dynamics}
\end{figure}

Self-diffusion coefficients (Figure~\ref{fig:dynamics}(a)) are obtained from the Einstein relation for
oxygen mean-squared displacements in constant $\mathit{NVE}$ ensemble simulations and corrected for
periodic box finite-size effects using the Yeh--Hummer expression with viscosities derived from each
model.\cite{m083}

The two MACE-MH-1 heads exhibit a clear difference in self-diffusion. Near room temperature, the OMol
head underestimates diffusion, whereas the SPICE head gives a small excess over experiment.\cite{m084}
OFF24-M also predicts somewhat slow diffusion. In contrast, OrbMol-v2, eSEN, and DPA4 yield modest
diffusion excesses, with UMA somewhat higher. SPLICE-L is the fastest among the MLIPs despite its nearly
experimental equilibrium density. POLAR-M gives diffusion close to experiment near room temperature, but
overestimates it at the coldest state. Among the empirical comparisons, TIP3P predicts much faster
diffusion than any of the MLIPs, whereas OPC is closer to experiment.

Across the sampled temperature range, MH-1/OMol and POLAR-M show a weaker increase in diffusion than
experiment. MH-1/SPICE, OFF24-M, revPBE-D3OPT, UMA, and DPA4 Air more closely reproduce the overall
experimental increase, although their absolute diffusion coefficients differ. The diffusion excesses of
UMA and DPA4 Air diminish toward the warmer end of the range, where DPA4 Air closely approaches
experiment. eSEN overestimates diffusion at the coldest state but remains close to experiment at the
three warmer measured temperatures. In contrast, revPBE-D3OPT and SPLICE-L remain systematically fast
across the sampled temperatures despite broadly following the experimental increase. These comparisons
show why agreement at a single temperature is an incomplete test of translational dynamics.

The contrast between the MH-1 heads is also instructive and may illustrate tradeoffs when fine-tuning on
multiple levels of theory. Both originate from the same base model pretrained on OMat24 at the
PBE/PBE+$U$ level and reflect subsequent multi-head fine-tuning at different levels of theory:
$\omega$B97M-V for OMol and $\omega$B97M-D3(BJ) for SPICE.\cite{m068,m069} PBE-based pretraining is a
likely contributor to the suppressed mobility of MH-1/OMol, given the overly slow water dynamics obtained
with PBE.\cite{m085} The better diffusion of the SPICE head is perhaps due to the different dispersion
treatment of $\omega$B97M-D3(BJ). Additionally, condensed-phase chemistry likely has greater salience for
the SPICE head given its exclusive focus on it, in contrast to the selected subset of OMol25, which spans
a much wider range of organic and inorganic chemistries. The interpretation of these differences---and
the apparent good agreement of both heads with MB-pol on many dynamic properties examined here---is
complicated by the neglect of nuclear quantum effects. In MB-pol, the competing effects of intermolecular
quantum fluctuations and intramolecular O--H zero-point stretching essentially cancel, resulting in
little change in diffusion at ambient temperature.\cite{m082} Given the substantial differences in the
underlying many-body interactions revealed in Section 2.6, it is unlikely that both MH-1 heads will
reproduce the same balance of competing nuclear quantum effects as MB-pol despite their agreement with
several of its classical predictions.

Viscosity provides a complementary measure of collective transport (Figure~\ref{fig:dynamics}(b)).
MH-1/OMol, POLAR-M, and OFF24-M give estimates close to experiment. MH-1/SPICE and DPA4 Air predict
moderately lower viscosities, while UMA, OrbMol-v2, revPBE-D3OPT, and SPLICE-L lie further below the
experimental reference. OPC also underestimates viscosity, while TIP3P gives a substantially lower value
than any of the MLIPs. The estimates are obtained by extrapolating transverse current correlations to the
long-wavelength limit; the displayed intervals incorporate sampling uncertainty and sensitivity to the
extrapolation choices (Methods and SI).

Molecular reorientation reveals a different ordering (Figure~\ref{fig:dynamics}(c)). The plotted
relaxation time $T_{2}$ is extracted from the decay of $C_{2}(t) = \langle P_{2}\lbrack\mathbf{u}(0)
\cdot \mathbf{u}(t)\rbrack\rangle$, where $\mathbf{u}$ is the molecular H--O--H bisector. At the sampled
near-ambient states, MH-1/OMol relaxes more slowly than classical MB-pol, while UMA, POLAR-M, and
OrbMol-v2 reorient substantially faster. SPLICE-L also exhibits faster reorientation, with OFF24-M and
DPA4 Air showing more moderate reductions in relaxation time. MH-1/SPICE and revPBE-D3OPT, remain closer
to the reference. eSEN has the shortest bisector relaxation time among the MLIPs in
Figure~\ref{fig:dynamics}(c). TIP3P reorients considerably faster than the MLIPs, whereas OPC relaxes
more slowly.

The hydrogen bond correlations corroborate the molecular reorientation findings
(Figure~\ref{fig:dynamics}(d)). The intermittent correlation $C_{\mathrm{HB}}(t)$ measures the
probability that an initially bonded donor H/acceptor O pair is bonded again after time $t$, allowing for
breaking and reformation in between. MH-1/OMol retains greater correlation between the original partners
than MB-pol over several picoseconds, consistent with its slower diffusion and reorientation. eSEN shows
the largest reduction in recurrence among the MLIPs, followed by UMA, OrbMol-v2, and POLAR-M. OFF24-M and
SPLICE-L show more moderate reductions, while DPA4 Air remains closer to MB-pol. Together with their
faster reorientation, these reductions are consistent with faster rearrangement of the more disordered
hydrogen bond networks identified in Figure~\ref{fig:structure}. MH-1/SPICE remains close to MB-pol,
while revPBE-D3OPT shows an initial excess that diminishes at longer times. The empirical models bracket
these behaviors: TIP3P shows much weaker recurrence, while OPC retains stronger correlations between the
original partners.

Together, the four panels show that accuracy in bulk transport and local network relaxation need not
coincide. POLAR-M is the clearest example: nearly experimental ambient diffusion and viscosity coexist
with faster reorientation and reduced hydrogen-bond recurrence relative to the classical MB-pol
benchmark. Conversely, OFF24-M combines slightly slow diffusion with faster reorientation. The models
therefore alter translation, collective flow, and local hydrogen-bond rearrangement to different extents.
This establishes the importance of validating not merely self-diffusion, but also reorientation and
hydrogen-bond recurrence, as correct diffusion can coexist with incorrect other microscopic dynamics.

\subsection{Dielectric response}\label{sec:dielectric}

Figure~\ref{fig:structure}(f) examines collective orientational organization through fluctuations of the
total molecular dipole. We assign the same SPC/E charges to the instantaneous molecular geometries from
every model, including TIP3P, OPC, and MB-pol, and calculate the fluctuation proxy
$\epsilon_{\mathrm{proxy}}$.\cite{m013} This mapping does not yield physical static dielectric constants,
because it omits the dependence of molecular dipoles on their local environment and the electronic
response to an applied electric field. FMLIPs trained to predict energies and forces do not generally
provide these electrical properties directly. A quantitative dielectric calculation would therefore
require additional electronic structure calculations or a separately validated polarization model that is
beyond the scope of the present benchmark. We instead use a common charge mapping to compare collective
dipole fluctuations consistently across models.

OFF24-M and SPLICE-L exhibit the strongest suppression of collective dipole fluctuations, both yielding
$\epsilon_{\mathrm{proxy}} \simeq 5.5$. The UMA-S~1.2.1 and DPA4 Air models also give strongly suppressed
values of $9.9$ and $10.3$, respectively. The suppression is less pronounced for eSEN, which gives
$13.0$, but all five models lie well below the values for MB-pol ($47.6$), OPC ($56.7$), and TIP3P
($87.4$). For UMA, OFF24-M, DPA4 Air, and SPLICE-L, the low values persist across independent replicas
and when the sampled mean polarization is not subtracted.

{\raggedright The suppression reflects strong cancellation between different molecules' dipoles. Writing $\mathbf{M} =
\sum_{i}\boldsymbol{\mu}_{i}$, where \textit{i} sums across molecules in the simulation cell, we define\par}

\begin{equation}
R = \frac{\langle|\mathbf{M}|^2\rangle}{\sum_i\langle|\boldsymbol{\mu}_i|^2\rangle},
\end{equation}

\noindent which equals unity for independently and isotropically oriented molecules. We obtain $R \simeq 0.42$ for
UMA-S~1.2.1, $0.22$ for OFF24-M, and $R \simeq 0.45$ for DPA4 Air. SPLICE-L likewise exhibits strong
intermolecular cancellation, with $R \simeq 0.23$, while eSEN gives $R \simeq 0.54$. In contrast, MB-pol
yields $R \simeq 2.77$. Replacing molecular dipoles with unit-length molecular bisectors gives nearly
identical ratios, establishing that the low values are not a consequence of the assigned dipole values.

These results provide substantial evidence for a deficient collective orientational response. The
suppressed fluctuations suggest that molecular reorientation produces too little net polarization in
response to a weak electric field. This would weaken the orientational contribution to electrostatic
screening, with likely consequences for ion pairing and the relative stability of charged solutes and
reaction intermediates.

Accurate hydration free energies have been reported with MACE-OFF24-SC,\cite{m086} for neutral solutes,
alongside successful UMA predictions of nonaqueous electrolyte structure and aqueous ion adsorption
trends.\cite{m087,m088} These successes do not establish accurate collective screening: errors can
compensate in hydration free energies, and accurate ion solvation structure does not guarantee a correct
bulk dielectric response. UMA-S~1.1 has also shown unstable simulations and large errors in aqueous
metal-ion redox benchmarks.\cite{m048} Our dipole analysis identifies a specific concern that these
successful applications leave unresolved: strong cancellation of molecular dipoles despite reasonable
local structure or transport. This anomalous collective organization raises concerns about solvent
screening and whether UMA (which targets charged chemistry) is producing accurate aqueous electrolyte
behavior through a physically accurate description of the solvent, rather than compensating errors.

\subsection{Isomer energetics}\label{sec:isomers}

\begin{figure}[tbp]
\centering
\includegraphics[width=\linewidth,height=.61\textheight,keepaspectratio]{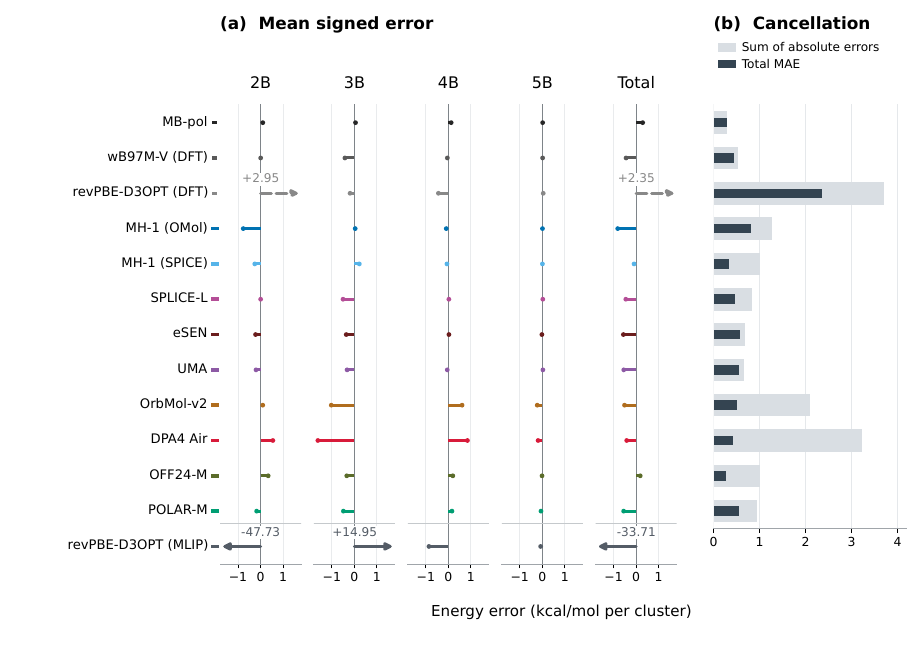}
\caption{\textbf{Many-body errors in water cluster energetics.} Errors, evaluated relative to coupled-cluster
references \cite{m089,m090} for 20 water cluster isomers containing two to six molecules. (a) Mean signed
errors in the two- through five-body contributions and total interaction energy; negative errors indicate
overbinding and positive errors indicate underbinding. Arrows mark values outside the displayed range.
(b) Mean absolute error in the total interaction energy (dark bars) and mean sum of absolute errors in
the individual many-body contributions (light bars). All values are in kcal/mol per cluster, with equal
weight assigned to each isomer. Computational details are described in the Methods and Supporting
Information.}
\label{fig:isomer-energetics}
\end{figure}

Figure~\ref{fig:isomer-energetics}(a) and Table~\ref{tab:isomer-energetics} decompose interaction energy
errors relative to coupled-cluster references for 20 isomers spanning the dimer through the hexamer. All
energies are in kcal/mol per cluster, using monomers frozen in their parent geometries and excluding
intramolecular deformation. Two features connect these results to the liquid benchmarks: several FMLIPs
inherit biases from their electronic structure reference, and cancellation of error can conceal serious
errors in the underlying interactions that manifest in downstream condensed phase properties.
Cancellation occurs both between body orders within an isomer and between oppositely signed errors across
geometries when a body order mean is reported. These effects must be distinguished to interpret the
apparent accuracy of the models.

\begin{table}[!htbp]
    \centering
    \small
    \caption{Many-body interaction energy errors for the 20 water isomers corresponding to Figure~\ref{fig:isomer-energetics} (kcal/mol per cluster).}
    \label{tab:isomer-energetics}
    \setlength{\tabcolsep}{3pt}
    \renewcommand{\arraystretch}{1.15}
    \begin{tabular}{@{}lrrrrrrrr@{}}
        \toprule
        & \multicolumn{6}{c}{Mean signed error}
        & \multicolumn{2}{c}{Absolute errors} \\
        \cmidrule(lr){2-7}\cmidrule(l){8-9}
        Model & 2B & 3B & 4B & 5B & 6B & Total & MAE & Sum \\
        \midrule
        MB-pol                  & $+0.10$ & $+0.05$ & $+0.12$ & $+0.02$ & $0.00$  & $+0.29$  & $0.29$  & $0.30$ \\
        $\omega$B97M-V (DFT)    & $+0.01$ & $-0.42$ & $-0.04$ & $+0.02$ & $0.00$  & $-0.45$  & $0.45$  & $0.53$ \\
        revPBE-D3OPT (DFT)       & $+2.95$ & $-0.20$ & $-0.44$ & $+0.04$ & $0.00$  & $+2.35$  & $2.35$  & $3.70$ \\
        \midrule
        MH-1 (OMol)             & $-0.77$ & $+0.03$ & $-0.09$ & $+0.01$ & $0.00$  & $-0.82$  & $0.82$  & $1.28$ \\
        MH-1 (SPICE)            & $-0.26$ & $+0.22$ & $-0.06$ & $+0.01$ & $0.00$  & $-0.09$  & $0.35$  & $1.01$ \\
        SPLICE-L                & $0.00$  & $-0.51$ & $+0.02$ & $+0.02$ & $0.00$  & $-0.46$  & $0.46$  & $0.84$ \\
        eSEN                    & $-0.22$ & $-0.36$ & $+0.02$ & $-0.02$ & $+0.01$ & $-0.57$  & $0.57$  & $0.69$ \\
        UMA                     & $-0.20$ & $-0.33$ & $-0.05$ & $+0.03$ & $0.00$  & $-0.55$  & $0.55$  & $0.65$ \\
        OrbMol-v2               & $+0.10$ & $-1.03$ & $+0.61$ & $-0.22$ & $+0.03$ & $-0.52$  & $0.52$  & $2.09$ \\
        DPA4 Air                & $+0.55$ & $-1.63$ & $+0.85$ & $-0.19$ & $0.00$  & $-0.42$  & $0.42$  & $3.22$ \\
        OFF24-M                 & $+0.34$ & $-0.34$ & $+0.20$ & $-0.01$ & $0.00$  & $+0.18$  & $0.27$  & $1.01$ \\
        POLAR-M                 & $-0.17$ & $-0.49$ & $+0.16$ & $-0.06$ & $0.00$  & $-0.56$  & $0.56$  & $0.95$ \\
        \midrule
        revPBE-D3OPT (MLIP)      & $-47.73$ & $+14.95$ & $-0.86$ & $-0.07$ & $0.00$ & $-33.71$ & $33.71$ & $63.64$ \\
        \bottomrule
    \end{tabular}
\end{table}

Excessive three-body attraction is the clearest evidence of inherited reference bias. The mean three-body
error of OMol25's reference functional, $\omega$B97M-V, is $- 0.42$. This attractive bias is retained by
eSEN ($- 0.36$), UMA ($- 0.33$) and POLAR-M ($- 0.49$).

Riera et al.\cite{m089} isolated the liquid consequences of this reference bias for the reference
functional by replacing only MB-pol's three-body term with a fit to $\omega$B97M-V: the resulting liquid
was less tetrahedral, whereas replacing only the two-body term largely preserved the accurate structure.
Our results from eSEN, UMA, and POLAR-M show the corresponding combination of three-body overbinding,
excessive density, and reduced tetrahedral order (Figs.~\ref{fig:thermo} and~\ref{fig:structure}). UMA,
for example, has a density of $1.091$~g\,cm${}^{-3}$ near 298~K and mean tetrahedral order $q = 0.617$,
compared with $0.655$ for MB-pol. Together with the controlled many-body comparison, these results
support inherited three-body overbinding as the primary contributor to the liquid errors for these
models. SPLICE-L is a partial exception to this trend: it achieves nearly the correct density at 298~K
without density being a direct target of its training. Its structure appears closer to MB-pol and
experiment, but its diffusion remains anomalously high, and the collective dipole fluctuations remain
suppressed.

The OMol and SPICE heads of MH-1 suggest that interpolation between different levels of reference theory
can offer a more accurate condensed phase picture than training on one level of theory alone. MH-1/OMol
has substantial two-body overbinding ($- 0.77$), but a small mean three-body error ($+ 0.03$). MH-1/SPICE
has a smaller two-body overbinding ($- 0.26$) and a modest three-body underbinding ($+ 0.22$). This
balance of errors likely emerges as a result of their pretraining on PBE-level reference data (which is
widely known to underbind water) combined with post training on $\omega$B97M-V and $\omega$B97M-D3(BJ),
respectively. On average, these two models demonstrated the strongest average performance across the
benchmark range.

Our results suggest that accurate three-body and higher-order many-body interactions are essential for an
accurate depiction of water. This is not a new observation: it has been discussed extensively by Paesani
and coworkers in their development of MB-pol.\cite{m025,m089,m091} What is novel here is that these
results suggest some design rules for how well the liquid properties can absorb different amounts of
error in the various body order interactions. They suggest essentially any amount of 3B overbinding will
severely distort the liquid structure and dynamics. The liquid properties appear more resilient to
somewhat larger amounts of 2B overbinding (on the order of $0.8$ kcal/mol), and modest 3B underbinding.

Figure~\ref{fig:isomer-energetics}(b) isolates cancellation between body orders by comparing the total
interaction MAE with the mean sum of absolute body order errors (the Sum column in
Table~\ref{tab:isomer-energetics}). The absolute values and sum are evaluated within each isomer before
averaging, retaining contributions through six-body order. This comparison tests whether accurate totals
arise from accurate components, following earlier many-body assessments of water models.\cite{m090} For
UMA and eSEN, the two- and three-body errors largely reinforce one another. Their total MAEs are $0.55$
and $0.57$, respectively, compared with component-error sums of $0.65$ and $0.69$. These models exhibit
relatively little cancellation between orders.

In contrast, two of the models (DPA4 and OrbMol-v2) rely on substantial cancellation of error between
body orders to achieve reasonable overall isomer errors. In DPA4, three-body overbinding ($- 1.63$) is
partly offset by two- and four-body underbinding ($+ 0.55$ and $+ 0.85$), leaving a total MAE of only
$0.42$ despite summed component errors of $3.22$. OrbMol-v2 similarly combines excessive three-body
attraction with four-body underbinding ($+ 0.61$), giving a total MAE of $0.52$ against a component-error
sum of $2.09$.

POLAR-M shows more moderate cancellation ($0.56$ versus $0.95$). For OFF24-M, the total MAE ($0.27$) is
comparable to MB-pol's ($0.29$), but its component error sum is more than three times larger ($1.01$
versus $0.30$). MH-1/SPICE likewise has a small total MAE ($0.35$) relative to its component error sum
($1.01$). Similar total accuracies therefore conceal markedly different descriptions of the
intermolecular interactions.

In a few cases, looking at the errors on different types of structures at each body order provides
additional information. For instance, SPLICE-L has nearly zero mean two-body error ($+ 0.004$), but this
conceals larger errors on different geometries which largely cancel in the overall two-body total.
Compact hexamers are overbound at this order by $- 0.24$, while cyclic hexamers are underbound ($+
0.43$). These errors bias the relative energies toward compact arrangements even though they largely
cancel in the overall mean. Combined with three-body overbinding ($- 0.51$), the model gives a total MAE
of $0.46$ against summed component errors of $0.84$. Its nearly experimental liquid density thus coexists
with an uneven description of the interactions, excessive compressibility, and overly rapid diffusion. A
further discussion of these effects---along with additional comparisons on alternate SPLICE models---is
presented in the SI.

Reference level compensation is also evident in revPBE-D3OPT. Two-body underbinding ($+ 2.95$) is partly
offset by three- and four-body overbinding ($- 0.20$ and $- 0.44$), reducing the total MAE to $2.35$ from
a component-error sum of $3.70$. This is consistent with the broader error-compensation picture
established for standard revPBE-D3, although the optimized variant has its own error balance.\cite{m089}
The task-specific revPBE-D3OPT MLIP instead exhibits much larger errors: two-body overbinding ($- 47.73$)
is partly cancelled by three-body underbinding ($+ 14.95$), leaving a mean total error of $- 33.71$.
These large errors indicate a lack of transferability to gas phase fragments and clusters, consistent
with the model's more limited training corpus.

Taken together, the results show how reference bias can survive training, while fitting and
transferability errors modify its expression. Cancellation between body orders can make total energies
appear accurate; cancellation across configurations can make a body order mean appear accurate. Both
types of error cancellation hide errors in the relative stability of competing hydrogen-bond
arrangements. Evaluating these interactions alongside condensed phase properties seems to be essential to
determine whether successful liquid predictions are supported by an accurate underlying energy landscape,
and for many models provide explanations and a mechanism for why some condensed phase properties may look
correct while others do not.

\subsection{Transferability from bulk water to the liquid--vapor interface}\label{main:2.7}

Accurate bulk water properties do not necessarily imply a transferable intermolecular potential. Paesani
and co-workers demonstrated a ``short blanket'' problem in DeePMD potentials fitted to MB-pol: improving
the description of many-body interactions and vapor--liquid equilibrium could compromise agreement with
bulk-liquid properties and vice-versa. Subsequent work identified pronounced orientational ordering
extending into the slab interior for several DNN models, including DNN@MB-pol, while MB-pol recovered a
bulk-like interior \cite{m092,m093}. A liquid--vapor slab therefore provides a useful complementary test
of whether the same model preserves realistic organization when the homogeneous bulk environment is
replaced by an interface.

\begin{figure}[tbp]
\centering
\includegraphics[width=\linewidth,height=.61\textheight,keepaspectratio]{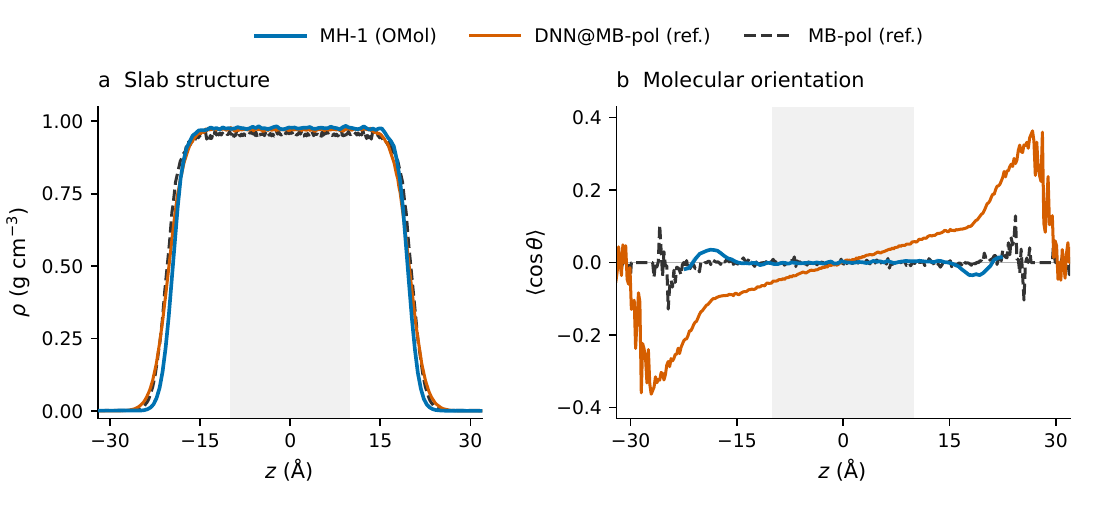}
\caption{\textbf{Bulk-to-interface transferability of MH-1/OMol.} (a) Slab density and (b) signed
molecular-orientation profiles, compared with MB-pol and DNN@MB-pol traces extracted from Figure~6 of
Zhai et al.~\cite{m093}. The MH-1 curve is an average of three 1~ns, 400~K trajectories. The gray region
marks the fixed core, $|z| \leq 10$~\AA{}. For MH-1, orientation is the normalized sum of unit O--H
vectors. $z$ is measured from the instantaneous slab center, and the signed main profile uses $+ z$. MH-1
orientation bins with density below $0.02\ \mathrm{g}\,\mathrm{c}\mathrm{m}^{-3}$ in any replica, or
fewer than five occupied blocks, are omitted to avoid poorly sampled vapor values.}
\label{fig:mh1-interface-transfer}
\end{figure}

We tested the MACE-MH-1/OMol foundation model used in our bulk calculations without additional interface
specific fitting. Three replicas of a 512-water slab in a $20 \times 20 \times 100$~\AA{}${}^{3}$
periodic cell were simulated at 400~K in the $\mathit{NVT}$ ensemble with a 0.5~fs timestep, each
supplying 1~ns of production after 25~ps of equilibration. The density and molecular-orientation profiles
show a stable liquid slab and a largely bulk-like interior, without the pronounced slab-spanning ordering
in the published DNN@MB-pol result (Figure~\ref{fig:mh1-interface-transfer}). A weak outward core
preference remains, $\langle\cos\theta_{\mathrm{out}}\rangle = (0.64\text{--}1.80) \times 10^{-3}$ across
replicas. Together with our bulk structural and dynamical results, these profiles indicate physically
reasonable local organization and collective orientational behavior across bulk and interfacial
environments.

Likely contributors to this improved qualitative behavior are MH-1's higher-order equivariant message
passing, absent from the local embedding/fitting architecture of the DeepMD models, and its broader
training coverage. \cite{m069,m094} Controlled comparisons have shown that message passing can strongly
reduce interfacial ordering artifacts, although it does not replace genuinely long-range
interactions.\cite{m047} Our hexamer decomposition identifies two-body overbinding, rather than a large
net higher body error, as the main source of MH-1/OMol's preferential stabilization of compact isomers.
This energetic imbalance is consistent with the remaining bulk overdensity and excess cohesion but does
not establish the origin of the weak interfacial orientational bias---orientation dependent pair errors
could contribute to that bias.

\section{Methods}\label{sec:water-methods}

\subsection{Models and bulk simulations}\label{main:3.1}

The main bulk comparison comprised MACE-MH-1 with the OMol and SPICE heads, MACE-POLAR-1-M, UMA-S~1.2.1
with the OMol task, eSEN-OMol, OrbMol-v2, MACE-OFF24-M, DPA4 Air, SPLICE-L, and the water-specific
revPBE-D3OPT MLIP. The bulk MLIP simulations used classical nuclei and 1000 water molecules in periodic
cubic cells at nominal temperatures of 277.15, 290, 298.15, and 310~K. Density and thermal expansion were
obtained from constant $\mathit{NPT}$ simulations, while compressibility was estimated from either
fixed-density constant $\mathit{NVT}$ pressure--density relations or $\mathit{NPT}$ volume fluctuations,
as specified below. Structural and collective dipolar analyses used $\mathit{NVE}$ trajectories. All
dynamics shown in the main comparison were obtained from $\mathit{NVE}$ trajectories. Reference
simulations used TIP3P, OPC, and classical MB-pol.\cite{m012,m025,m066}

Except for MB-pol, DPA4, eSEN-OMol, and SPLICE, bulk simulations used OpenMM~8.\cite{m095} The OpenMM
MLIPs were evaluated in single precision on GPUs with PyTorch,\cite{m096} coupled through openmm-ml to
each model's own library (mace-torch with cuEquivariance kernels, fairchem-core, orb-models, or aimnet),
with no engine-side cutoff. Each model therefore retained its native interaction range and long-range
terms. MB-pol, evaluated with MBX,\cite{m097} and DPA4, evaluated with DeePMD-kit,\cite{m098} were
propagated with i-PI.\cite{m099}

In OpenMM, each cubic box was built by tiling a pre-equilibrated water box followed by an energy
minimization. Replicas of a state point shared these initial coordinates and differed in their
Maxwell--Boltzmann velocities, drawn from replica-specific seeds. Unless stated otherwise, each replica
underwent 100~ps of $\mathit{NVT}$ equilibration, 400~ps of $\mathit{NPT}$ at 1~bar, and 500~ps of
$\mathit{NVT}$ production from the final $\mathit{NPT}$ configuration and box, saved every 0.5~ps. The
standard density analysis used the second half of the $\mathit{NPT}$ phase. Temperature was controlled by
a Nosé--Hoover chain\cite{m100} of length three with collision frequency 1~ps${}^{-1}$, and pressure by
an isotropic Monte Carlo barostat\cite{m101} attempting a volume move every 25 steps. All atoms carried
standard masses without hydrogen mass repartitioning. The MLIPs used a 0.5~fs timestep, while the
flexible force fields and AMOEBA14 used 1~fs; these simulations were unconstrained. Rigid force fields
used SETTLE\cite{m102} with a 2~fs timestep. The force fields used particle-mesh Ewald
electrostatics\cite{m103} and van der Waals interactions truncated at 0.9~nm with a long-range dispersion
correction, except for CHARMM-TIP3P, whose force-field file disables that correction.

The standard constant $\mathit{NVE}$ protocol branched from equilibrated $\mathit{NPT}$ states rescaled
to the mean $\mathit{NPT}$ density. After assigning replica-specific velocities, systems underwent 100~ps
of $\mathit{NVT}$ equilibration and a 50~ps pre-production stage with velocity rescaling every 2~ps.
Subsequent $\mathit{NVE}$ production used Verlet integration for 100~ps with frames every 5~fs at all
four temperatures, and for 50~ps with frames every 2~fs at 298.15~K, storing positions, velocities, and
forces. Rigid forcefield $\mathit{NVE}$ runs used one replica per temperature, 20~ps of $\mathit{NVT}$
equilibration, a 20~ps pre-production stage, and 400~ps of production saved every 4~fs. UMA-S~1.2.1 used
200~ps of $\mathit{NPT}$ and, before $\mathit{NVE}$ production, 10~ps of $\mathit{NVT}$ equilibration and
a 10~ps pre-production stage.

MB-pol simulations used the original parametrization\cite{m025,m026} with 256 molecules and a white-noise
Langevin thermostat ($\tau = 25$~fs), the Bussi--Zykova-Timan--Parrinello barostat\cite{m104} ($\tau =
250$~fs), and 1~ns of constant $\mathit{NPT}$ at 1~atm. Its fixed volume $\mathit{NVT}$ and
$\mathit{NVE}$ runs used a density of 0.9972~g\,cm${}^{-3}$ and integration timesteps of 0.1 and 0.2~fs,
respectively; the $\mathit{NVT}$ runs lasted 100~ps. The expanded $\mathit{NVE}$ reference analyzed here
comprised three replicas with recorded configurations spaced by 40~fs and a mean measured temperature of
296.9~K. DPA4 used a Langevin thermostat ($\tau = 100$~fs), the same barostat ($\tau = 1$~ps) at 1~atm,
and 200~ps each of $\mathit{NPT}$ and $\mathit{NVT}$.

eSEN-OMol and the SPLICE models were simulated using the SPLICE software stack.\cite{m077} In SPLICE,
models are written in JAX\cite{m105} and Equinox,\cite{m106} and message-passing operations are compiled
into fused GPU kernels by its Loom compiler. A GPU-resident molecular dynamics harness maintains the
system state on the device and provides a cell-list neighbor list, an energy minimizer, and a Monte Carlo
barostat. Our driver used these components but replaced the harness's Langevin thermostat with a
velocity-Verlet integrator coupled to a Nosé--Hoover chain\cite{m100} of length three and 1~ps time
constant, integrated by Trotter factorization.\cite{m107} The barostat attempted isotropic volume moves
every 25 steps at 1~bar, scaling molecular centers of mass.\cite{m101}

These simulations were unconstrained and used standard masses, a 0.5~fs timestep, and single-precision
coordinates and velocities. SPLICE models evaluated their dense linear layers in TF32, as specified in
their architecture files, whereas eSEN-OMol was evaluated entirely in FP32. Each replica started from its
own clash-free cubic lattice of randomly oriented molecules at 0.997~g\,cm${}^{-3}$, generated from a
state-point- and replica-specific seed that also determined the initial velocities and barostat moves.
After 200 minimization steps, 100~ps of $\mathit{NVT}$ equilibration, and 400~ps of $\mathit{NPT}$, the
final configuration was rescaled by its molecular centers to the mean density from the second half of the
$\mathit{NPT}$ trajectory. This was followed by 500~ps of $\mathit{NVT}$ production saved every 0.5~ps.
SPLICE $\mathit{NVE}$ runs started from the same rescaled state and followed the standard schedule above,
storing positions and velocities. SPLICE-L, SPLICE-C-L, and SPLICE-C-S used three replicas per
temperature, while SPLICE-OMol-7 and eSEN-OMol used one.

eSEN-OMol used a JAX port of the released eSEN-sm conserving OMol25 checkpoint (6.3~M parameters, 6~\AA{}
cutoff), with per-element reference energies set to zero. This constant shift leaves forces and energy
differences between configurations of the same composition unchanged, while allowing single-precision
arithmetic to resolve the energy changes of barostat moves.

Analyses used accepted contiguous trajectory segments, generally after an additional 10~ps discard from
constant $\mathit{NVE}$ production. The protocol durations above do not imply identical retained windows
or replica counts for every observable. Measured $\mathit{NVE}$ temperatures and densities vary somewhat
between models, following the common $\mathit{NPT}$ and $\mathit{NVT}$ protocols. Software versions,
model interaction ranges, precision settings, output saving intervals, accepted analysis windows, and
observable specific replica counts are specified in the Supporting Information.

\subsection{Structure and collective dipolar response}\label{main:3.2}

Radial distribution functions (RDFs) used minimum-image distances and finite-pair normalization; O--H and
H--H RDFs excluded intramolecular pairs. Tetrahedral order $q$ was calculated from the six angles between
each oxygen's four nearest oxygen neighbors.\cite{m108} Intramolecular H--O--H distributions were
normalized probability densities. RDF deviations used Soper's experiment-constrained EPSR curves at
295~K;\cite{m080} $q$ deviations used our expanded classical MB-pol $\mathit{NVE}$ reference.

Collective dipolar fluctuations were compared using the same imposed charges, $q_{\mathrm{H}} = +
0.4238e$ and $q_{\mathrm{O}} = - 0.8476e$, for every model. With whole molecules reconstructed across
periodic boundaries, $\mathbf{M} = \sum_{i}q_{\mathrm{H}}(\mathbf{r}_{i,{\mathrm{O}\mathrm{H}}_{1}} +
\mathbf{r}_{i,{\mathrm{O}\mathrm{H}}_{2}})$ and

\begin{equation}
\epsilon_{\mathrm{proxy}}=1+
\frac{\langle |\mathbf M|^2\rangle-
|\langle\mathbf M\rangle|^2}
{3\epsilon_0 V k_{\mathrm B}T}.
\end{equation}

The centered fluctuation was evaluated separately for each replica at its measured temperature and
volume. This common-charge structural proxy omits induced and electronic response and is not a
model-native dielectric constant.

\subsection{Thermodynamic properties}\label{main:3.3}

Density was averaged over accepted $\mathit{NPT}$ windows, with equal replica weights where multiple
replicas were available. Near 298.15~K, compressibility was obtained from a weighted linear
pressure--density isotherm fitted to three native $\mathit{NVT}$ boxes where these data were available:

\begin{equation}
\kappa_T=
\left[\rho\left(\frac{\partial P}{\partial\rho}\right)_T
\right]^{-1},
\end{equation}

evaluated at the fitted 1-bar crossing. Pressure was calculated from finite-volume derivatives of the
full periodic potential energy, scaling molecular centers while holding internal geometry fixed, and
adding the molecular ideal kinetic term.

For eSEN, MB-pol, and OrbMol-v2, compressibility was instead estimated from $\mathit{NPT}$ volume
fluctuations:

\begin{equation}
\kappa_T=
\frac{\langle V^2\rangle-\langle V\rangle^2}
{k_{\mathrm B}T\langle V\rangle}.
\end{equation}

The OrbMol-v2 estimate uses volume fluctuations from three $\mathit{NPT}$ replicas. Its uncertainty
combines sampling variability and sensitivity to the retained window. Window definitions and remaining
restart timing limitations are described in the SI.

Thermal expansivity was estimated from the nonuniform 290/298.15/310~K stencil using $\alpha_{p} =
\langle V\rangle^{-1}\partial\langle V\rangle/\partial T$, or its density-based approximation where
mean-volume records were incomplete.

Classical vaporization estimates used

\begin{equation}
\Delta H_{\mathrm{vap}}^{\mathrm{cl}}
\simeq \overline{u}_{\mathrm{gas}}(T)
-\overline{u}_{\mathrm{liquid}}(T)+RT,
\end{equation}

where $u$ denotes potential energy per mole of water. Isolated monomer configurational quadrature and
liquid energies used the same model, with the gas average matched to the measured liquid temperature.
Liquid energies came from fixed density $\mathit{NVE}$ states. These estimates omit the liquid $pV$
contribution and include no nuclear quantum correction.

For SPLICE-L, the FP32 gas average was adjusted by the mean TF32-minus-FP32 energy difference evaluated
on the FP32 monomer distribution before comparison with the native-TF32 liquid energy. This offset
treatment approximates the gas reference without resampling the canonical distribution in TF32. Its
reported uncertainty includes a separate precision-sensitivity allowance in addition to sampling error;
the calculation and allowance are specified in the Supporting Information.

Experimental thermodynamic references were evaluated from IAPWS-95.\cite{m079} MB-pol density,
compressibility, and expansivity were calculated from the expanded local $\mathit{NPT}$ simulations. Its
vaporization enthalpy was retained from the published classical reference at its reported
state.\cite{m109}

\subsection{Dynamical properties}\label{main:3.4}

Self-diffusion coefficients were obtained from one-sixth of the oxygen mean-squared-displacement slope,
primarily over 10--30~ps, after periodic unwrapping and centroid-drift removal. All plotted MLIP
diffusion values include the cubic Yeh--Hummer correction, $\Delta D = 2.837297k_{\mathrm{B}}T/(6\pi\eta
L)$, using the corresponding model/state viscosity and measured temperature and box length.\cite{m083}
Viscosity was inferred from molecular transverse-current correlations and extrapolated as $\eta(k) =
\eta_{0} + ak^{2}$ over four reciprocal-space shells.\cite{m110} Three-shell fits quantify sensitivity to
the extrapolation range. Diffusion is reported in \AA{}${}^{2}$\,ps${}^{-1}$; reference diffusion and
viscosity use Holz et al.~and IAPWS, respectively.\cite{m084,m111}

Molecular reorientation used $C_{2}(t) = \langle P_{2}\lbrack\mathbf{u}(0) \cdot
\mathbf{u}(t)\rbrack\rangle$, where $\mathbf{u}$ is the normalized sum of the two unit O--H vectors.
Resolved decays were fitted to $A\exp( - t/T_{2})$. Hydrogen bonds required O$\cdots$O $< 3.5$~\AA{} and
O--H$\cdots$O $> 150^{\circ}$, with identities defined by donor hydrogen and acceptor oxygen.
Intermittent correlations allow breaking and reformation; their 0--9~ps integrals summarize recurrence
over that window rather than complete exchange lifetimes. The expanded MB-pol $\mathit{NVE}$ data
provided matching-definition rotational and hydrogen-bond references. These comparisons use the measured
near-ambient states, which may differ slightly in temperature and density across models.

Observable specific uncertainty calculations distinguish between-replica variability, within-trajectory
sampling, and numerical or fit range sensitivity. In particular, the OrbMol-v2 compressibility and
SPLICE-L vaporization intervals include additional sensitivity allowances and are not conventional
standard errors. Definitions and propagation procedures are given in the Supporting Information.

\subsection{Isomer interaction energies}\label{main:3.5}

The benchmark comprised 20 fixed water-cluster geometries from dimer to hexamer.\cite{m089,m090}
Isolated, neutral fragments retained their parent geometry. Inclusion--exclusion over all 776 nonempty
subsets yielded two- through six-body interaction energies, subtracting each method's own frozen monomer
energies.

MLIP inference precision was model-specific. The eSEN production calculations used FP32 with TF32
disabled; FP64 calculations were used separately as a precision diagnostic. SPLICE isomer calculations
used ordinary FP32 rather than the TF32 arithmetic used in its bulk simulations. Model-specific precision
settings and validation checks are detailed in the Supporting Information.

Additional molecular revPBE-D3OPT calculations used aug-cc-pVQZ and the published optimized dispersion
parameters.\cite{m076} Coupled-cluster reference contributions and published $\omega$B97M-V errors were
assembled from the cited sources as detailed in the Supporting Information. Each parent geometry received
equal weight. Total interaction-energy mean absolute error (MAE) and the mean sum of absolute many-body
errors were calculated separately to expose cancellation between orders.

\subsection{Liquid--vapor interface}\label{main:3.6}

MACE-MH-1/OMol slab simulations used LAMMPS with a modified Symmetrix/Kokkos
implementation.\cite{m058,m067,m112} A 512-water slab occupied a fixed $20 \times 20 \times
100$~\AA{}${}^{3}$ cell with periodic boundaries in all directions. Three trajectories with separately
initialized velocities were propagated at 400~K using a 0.5~fs timestep and a Nosé--Hoover chain of
length three with 0.05~ps damping. Each supplied 1~ns of production after discarding the first 25~ps.
Configurations saved every 0.1~ps were centered by the circular mean of oxygen $z$ coordinates and
analyzed in 0.5~\AA{} bins. Orientation was $\langle\mathbf{u} \cdot \hat{\mathbf{z}}\rangle$, with the
geometric bisector defined above. Curves average replicas equally; shading spans the range of replica
means. Digitized literature interface profiles provide qualitative comparisons.\cite{m093}

\section{Conclusions}\label{main:4}

We have benchmarked foundation MLIPs against empirical, polarizable and many-body water models across
equilibrium thermodynamics, liquid structure, dynamics, collective dipolar response, the many-body
energetics of water clusters and, for one model, the liquid--vapor interface. The FMLIPs are trained
almost entirely on quantum-chemical energies and forces of isolated molecules and small clusters, and
none were fitted to liquid water. Every FMLIP in our main comparison sustained stable simulations of the
flexible liquid over the nanosecond-scale protocols used here, and the best of them are mostly
quantitatively accurate. MACE-MH-1 with its SPICE head and SPLICE-L reproduce the ambient density to
within 1\% and the vaporization enthalpy to within 3\%, MACE-MH-1/SPICE also reproduces the isothermal
compressibility, and all MLIPs with dynamical data give self-diffusion and viscosity closer to
experiment, and reorientation closer to MB-pol, than the widely used TIP3P model. Across all classes of
property, the two heads of MACE-MH-1 gave the most balanced performance. This transferability from
molecular training data to the condensed phase removes several limitations of empirical force fields at
once: intramolecular flexibility, polarization and other many-body effects are learned from the reference
data rather than imposed by a fixed functional form, the same model describes the solvent and its solutes
without reparameterization, and agreement with experiment is a prediction rather than a target of the
fit.

The shared weakness of the FMLIPs lies in the hydrogen-bond network. The vast majority of the
contemporary foundation models predict a water that is too dense, by up to 14.5\% for eSEN-OMol, and
almost all of these show a degraded oxygen--oxygen structure: a filled-in first minimum and a weakened
second shell in $g_{\mathrm{OO}}(r)$, together with reduced tetrahedral order. The intramolecular
geometry, by contrast, is nearly identical across all flexible models, and the remaining excess in the
intermolecular O--H and H--H peaks of the models closest to MB-pol is consistent with the neglect of
nuclear quantum effects; the errors that separate the models are therefore intermolecular. Our many-body
decomposition of cluster energetics traces the structural defect to three-body interactions. The
reference functional of OMol25, $\omega$B97M-V, overbinds the three-body energy of the water isomers by
$0.42$~kcal/mol per cluster, and eSEN-OMol, UMA and MACE-POLAR-1 retain this bias ($- 0.33$ to $-
0.49$~kcal/mol); replacing only the three-body term of MB-pol by a fit to the same functional yields a
similarly less tetrahedral liquid.\cite{m089} These models have thus learned their reference faithfully,
and the dominant error lies in the electronic-structure method rather than in the machine-learning
architecture. It has been noted by some\cite{m048,m089} that a more experimentally faithful hydrogen bond
network can be obtained by imposing the experimental density onto the simulation rather than allowing the
system to equilibrate in the NPT ensemble. We find this to be an inadequate solution, as under these
conditions the model still produces incorrect dynamics (in particular, overly fast diffusion and
incorrect dipole fluctuations). These failures will have direct consequences for downstream applications,
e.g., proton transport and ion and enzyme solvation.

MACE-MH-1, pretrained on PBE data that underbind water, does not show this same three-body overbinding.
The liquid tolerates two-body overbinding of up to about $0.8$~kcal/mol, and modest three-body
underbinding, far better than any three-body overbinding. Total interaction energies can mislead, because
cancellation between body orders, or between geometries, can hide exactly the errors that the liquid
exposes, as for DPA4 and OrbMol-v2.

The dynamics and the collective response follow from this picture but add failure modes of their own.
Models with disordered hydrogen-bond networks reorient too fast and lose their hydrogen-bond partners too
quickly, whereas MACE-MH-1/OMol, plausibly through its PBE pretraining, is too slow; correct diffusion at
one temperature can coexist with incorrect reorientation or an incorrect temperature dependence. Several
FMLIPs, UMA, eSEN, SPLICE-L, MACE-OFF24-M and DPA4 Air among them, show strongly suppressed collective
dipole fluctuations, with $\epsilon_{\mathrm{proxy}}$ of 5--13 against 47 for MB-pol, which arise from
cancellation between molecular dipoles rather than from the assigned charges. This points to weak
orientational dielectric screening, with likely consequences for ion pairing and charged solutes that
neither local structure nor transport would reveal.

The liquid--vapor interface tests transferability to a different orientational environment. Deep
potentials fitted to MB-pol have shown that bulk accuracy does not guarantee a transferable
intermolecular potential: they produced orientational order extending through the interior of a water
slab, which MB-pol itself does not.\cite{m092,m093} MACE-MH-1/OMol, applied without any
interface-specific fitting, instead gave a stable slab at 400~K with a bulk-like interior and only a weak
residual orientational preference, $\langle\cos\theta_{\mathrm{out}}\rangle \sim 10^{-3}$. A foundation
model trained on hybrid-DFT and PBE data thus avoided an artifact of a model fitted to a more accurate
reference, which suggests that equivariant message passing and broad training coverage matter for
transfer between environments as much as the accuracy of the reference does. This test is limited to one
model at one temperature, with qualitative comparison to published profiles, and the origin of the
residual bias, possibly orientation-dependent pair errors, remains open. Because message passing does not
replace genuinely long-range interactions,\cite{m047} interfaces are also a natural test for the models
with explicit electrostatics discussed below.

Model size, by contrast, is a weak lever. A larger model fits its training data much more closely: across
the SPLICE family, a 260-fold increase in parameter count reduces the errors on held-out SPICE~2 energies
and forces four- to sevenfold.\cite{m077} The benefit for bulk water, compared across the model variants
in the SI, is much smaller and inconsistent. Capacity matters for the smallest models: DPA4 Nano does not
hold the liquid density, SPLICE-C-S (0.7~M parameters) has twice the density excess of SPLICE-C-L
(12.2~M), and MACE-OFF23-L reduces the density excess of the medium model from 19\% to 10\%. Beyond such
sizes there are diminishing or even negative returns: MACE-POLAR-1-M and -L are nearly indistinguishable,
the mid-sized DPA4 Neo has a smaller density excess than the larger DPA4 Air, and the 214~M-parameter
SPLICE-OMol-7 has a larger density excess, lower tetrahedral order and faster dynamics than SPLICE-C-L; a
water-density test in the SPLICE study likewise favored its mid-sized models.\cite{m077} No increase in
size removed an error inherited from the reference. Changes of training data at fixed architecture have
larger effects: the SPICE and OMol heads of MACE-MH-1, which share one backbone, differ by 3.6 percentage
points in ambient density, and SPLICE-L and its charge-aware twin SPLICE-C-L differ by 4.3 points.
SPLICE-L, trained only on neutral SPICE~2 molecules, comes within 0.3\% of the experimental density and
2.4\% of the vaporization enthalpy at about one-eighth of the per-step cost of SPLICE-OMol-7 and
one-fortieth of that of eSEN-OMol on the same type of GPU, although its compressibility and diffusion
remain too high. The water-specific revPBE-D3OPT model shows the opposite limit of specialization:
accurate bulk properties, but large errors for the isolated monomer and for gas-phase clusters. A
moderate-sized model trained on data at a very high quality of electronic structure theory that cover its
target domain therefore appears to offer the best balance between accuracy and cost.

These results suggest two directions for future models. The first are smaller, domain-specific models,
for example for biomolecular simulation. The smallest SPLICE models run at 0.2--0.5~$\mu$s per atom per
step on a single GPU, within one to two orders of magnitude of classical fixed-charge force fields and
roughly two orders of magnitude faster than mainstream foundation models,\cite{m077} which possibly
brings the time and length scales of biomolecular simulation within reach, depending on what properties
are targeted from the simulation. For such models, the quality of the training data will matter more than
their size. The three-body errors identified here belong to the hybrid-DFT reference, so neither more
capacity nor more data at that level can remove them, and the nominal rung of a functional is no reliable
guide: the GGA-based, water-specific revPBE-D3OPT describes bulk thermodynamics better than the models
trained on $\omega$B97M-V. Reference data at the coupled-cluster level, CCSD(T), will therefore be
critical to the accuracy of future models. MB-pol, built on CCSD(T) many-body energies, is accurate in
each body order rather than only in total, and reproduces the ambient density to within 1\% without being
fitted to it.\cite{m025,m027} The smaller data sets of domain-specific models make CCSD(T) labels
affordable, either directly or through transfer learning from abundant DFT data,\cite{m113} and the
multi-head training of MACE-MH-1, which balances the errors of different reference levels, shows how such
data can be combined with DFT. Recent commercial efforts, including Vitrify\cite{m063} and
OrbMol-v4-CCSD(T),\cite{m062} illustrate the growing recognition that coupled cluster accuracy is a
requirement for the application of MLIPs to many problems. Whatever their reference, these models must be
qualified on condensed phase observables rather than on energy and force errors alone.

The second direction is models with explicit charges. Models trained only on energies and forces provide
no physical charges or dipoles, so their dielectric response can only be estimated through proxies such
as ours. Explicit charges would make electrostatic and long-range interactions physically interpretable
and the electrical response directly accessible, and they are the natural interface for hybrid MLIP/MM
simulations,\cite{m114,m115} in which a machine-learned region is electrostatically embedded in a
molecular-mechanics environment. Explicit electrostatics alone did not correct the density and structure
of MACE-POLAR-1 and OrbMol-v2, which carry the same three-body bias, so the two directions are
complementary: accurate, coupled-cluster quality reference data for the short-range many-body
interactions, and explicit physics for the long-range part.

Both of these directions are exemplified by the recently described PENNe model by D.E. Shaw
Research.\cite{m061} Particularly relevant to the present findings is PENNe's explicit incorporation of
the molecular many-body expansion into its training objective. PENNe employs different levels of
electronic structure theory for monomer deformation, two-body interactions, and higher order many-body
interactions, retaining $\omega$B97M-V for the first, employing coupled-cluster quality reference data
for the second, and MP2 supplemented with many-body dispersion for the third. This approach directly
addresses two of the principal limitations of current-generation FMLIPs identified in the present work.
It allows the electronic structure reference to be selected according to its accuracy for each
contribution and independently constrains interactions whose errors might otherwise cancel. It is also
instructive that the polarizable and nonpolarizable variants of PENNe yield nearly identical
oxygen--oxygen radial distribution functions yet differ substantially in their accuracy for ionic
hydration free energies.

Finally, agreement in one class of observable does not imply agreement in another. In SPLICE-L, a
near-experimental density coexists with a 70\% excess in thermal expansivity and fast diffusion; in
MACE-POLAR-1-M, accurate diffusion coexists with fast reorientation; and in DPA4 and OrbMol-v2, accurate
total cluster energies coexist with large compensating many-body errors. Our results are subject to the
classical treatment of nuclei, a single system size and a fixed-charge dielectric proxy. Within these
limits, a benchmark that spans thermodynamics, structure, dynamics, many-body energetics and interfaces
is needed to establish where an FMLIP can be trusted for aqueous simulation, and the data and online
dashboard accompanying this work are intended to serve that purpose for future models. These various
mixed (and at times unpredictable) results for the FMLIPs also speak to the continuing value of
``first-principles'' water models, developed from the underlying physics.

\section*{Supporting Information}\addcontentsline{toc}{section}{Supporting Information}

\begin{itemize}\setlength{\itemsep}{3pt}\setlength{\parsep}{0pt}

\item Simulation protocols, model implementations, software and precision settings, trajectory selection,
and reference data (Section S1 and Tables S1--S7)

\item Comparisons within model families and near-ambient thermodynamic, structural, and transport
properties (Section S2 and Tables S8--S10)

\item Full radial distribution functions and tetrahedral-order, O--O--O, and H--O--H distributions
(Figures S1--S3 and S12--S14)

\item Collective orientational correlations, molecular self and intermolecular cross contributions, and
sampling-duration diagnostics (Section S3 and Figures S4 and S5)

\item Observable estimators and uncertainty treatment, viscosity sampling and extrapolation, and eSEN
vaporization-enthalpy components (Section S4, Table S11, and Figure S6)

\item Geometry-resolved two- through six-body water-cluster interaction errors and cancellation within
and between body orders (Section S5, Table S12, and Figures S7--S10)

\item Liquid--vapor interface protocols and replica-resolved density and orientational profiles (Section
S6 and Figure S11)

\item AllScAIP energy-conservation tests, potential modification, and bulk-water diagnostics (Section
S1.4, Table S6, and Figure S15)

\item Additional SO3LR-Tauri-M thermodynamic, structural, collective-orientational, and dynamical
comparisons (Figures S16--S19)

\end{itemize}

\section*{Acknowledgements}\addcontentsline{toc}{section}{Acknowledgements}

This work was funded by the Department of Energy, Computational Chemical Sciences (DOE-CCS) and DOE Basic
Energy Sciences, Computational and Theoretical Chemistry (DOE-CTC) programs under contract numbers
DE-SC0023318 and DE-SC0026744.

The authors thank the Argonne Leadership Computing Facility and NVIDIA Corporation for computational
resources. This research used resources of the Argonne Leadership Computing Facility, which is a U.S.
Department of Energy Office of Science User Facility operated under contract DE-AC02-06CH11357.

S.K. wishes to acknowledge support from the Department of Energy, Office of Science, Office of Workforce
Development for Teachers and Scientists, Office of Science Graduate Student Research (SCGSR) program. The
SCGSR program is administered by the Oak Ridge Institute for Science and Education (ORISE) for the DOE.
ORISE is managed by ORAU under contract number DE-SC0014664.

The authors disclose the use of generative A.I. tools (in particular, OpenAI's GPT-5.6 Sol, GPT-6 Astra,
and GPT-6.3 Astra) for assistance with simulation setup and monitoring, implementation of
author-specified analyses, and elements of preparation of this manuscript including plotting figures,
assembling tables, and reviewing prose for self-consistency. The conclusions presented herein are
entirely those of the authors, who take full responsibility for the content of this work.

The submitted manuscript has been created by UChicago Argonne, LLC, Operator of Argonne National
Laboratory (``Argonne''). Argonne, a U.S. Department of Energy Office of Science laboratory, is operated
under Contract No. DE-AC02-06CH11357. The U.S. Government retains for itself, and others acting on its
behalf, a paid-up nonexclusive, irrevocable worldwide license in said article to reproduce, prepare
derivative works, distribute copies to the public, and perform publicly and display publicly, by or on
behalf of the Government. The Department of Energy will provide public access to these results of
federally sponsored research in accordance with the DOE Public Access Plan.
\url{http://energy.gov/downloads/doe-public-access-plan}

The authors declare no competing financial interest.

\Needspace{10\baselineskip}
\section*{Data Availability Statement}\addcontentsline{toc}{section}{Data Availability Statement}

Analysis scripts, simulation input files, and numerical results are available at
\url{https://github.com/uchicago-voth/water-benchmarks}. An online dashboard at
\url{https://uchicago-voth.github.io/water-benchmarks/} provides access to and interactive visualization
of all benchmark results reported in this work. Simulation trajectories are available from the
corresponding author upon request.

\phantomsection

\clearpage
\newgeometry{margin=.8in}
\pagestyle{plain}
\setcounter{page}{1}
\setcounter{section}{0}
\setcounter{subsection}{0}
\setcounter{equation}{0}
\setcounter{figure}{0}
\setcounter{table}{0}
\renewcommand{\thepage}{S\arabic{page}}
\renewcommand{\thesection}{S\arabic{section}}
\renewcommand{\thesubsection}{\thesection.\arabic{subsection}}
\renewcommand{\thefigure}{S\arabic{figure}}
\renewcommand{\thetable}{S\arabic{table}}
\renewcommand{\theequation}{S\arabic{equation}}
\renewcommand{\theHsection}{si.\arabic{section}}
\renewcommand{\theHsubsection}{\theHsection.\arabic{subsection}}
\renewcommand{\theHfigure}{si.\arabic{figure}}
\renewcommand{\theHtable}{si.\arabic{table}}
\renewcommand{\theHequation}{si.\arabic{equation}}
\setlength{\parindent}{0pt}
\setlength{\parskip}{5pt}
\setlength{\LTcapwidth}{\textwidth}
\pdfbookmark[0]{Supporting Information}{sistart}
\begin{center}
{\LARGE\bfseries Supporting Information\par}\vspace{1em}
{\Large\bfseries A comprehensive benchmark for water with foundation machine learned interatomic potentials\par}
\vspace{1em}
{\large Scott~Kaiser\textsuperscript{1,$\dagger$}, Yuxing~Peng\textsuperscript{2,$\dagger$}, Franco~Pellegrini\textsuperscript{2}, Aidan~Lindsay\textsuperscript{1}, \\[.25em]Kuntal~Ghosh\textsuperscript{1}, Christopher~Knight\textsuperscript{3}, Emine~Kucukbenli\textsuperscript{2}, Gregory~A.~Voth\textsuperscript{1,*}\par}
\vspace{.7em}
{\small
\textsuperscript{\textit{1}} \textit{Chicago Center for Theoretical Chemistry, Department of Chemistry, The University of Chicago, 5735 South Ellis Avenue, Chicago, Illinois 60637, United States}\par\textsuperscript{\textit{2}} \textit{NVIDIA Corporation, 2788 San Tomas Expressway, Santa Clara, California 95051, United States}\par\textsuperscript{\textit{3}} \textit{Computational Science Division, Argonne National Laboratory, 9700 South Cass Avenue, Lemont, Illinois 60439, United States}\par}
\vspace{.5em}
{\small $^\ast$Corresponding Author: \href{mailto:gavoth@uchicago.edu}{gavoth@uchicago.edu}\\
$^\dagger$S.K. and Y.P. contributed equally to this work.\par}
\end{center}
\vspace{1.5em}
\section*{Contents}
\begin{description}
\item[\ref{sec:si_protocols}] \hyperref[sec:si_protocols]{Simulation protocols and reference data} \dotfill\ \pageref{sec:si_protocols}
\item[\ref{sec:si_families}] \hyperref[sec:si_families]{Comparisons within model families and full structural distributions} \dotfill\ \pageref{sec:si_families}
\item[\ref{sec:si_collective}] \hyperref[sec:si_collective]{Collective orientational correlations and sampling} \dotfill\ \pageref{sec:si_collective}
\item[\ref{sec:si_estimators}] \hyperref[sec:si_estimators]{Estimator settings and uncertainty} \dotfill\ \pageref{sec:si_estimators}
\item[\ref{sec:si_isomers}] \hyperref[sec:si_isomers]{Geometry-resolved interaction errors} \dotfill\ \pageref{sec:si_isomers}
\item[\ref{sec:si_interface}] \hyperref[sec:si_interface]{Liquid--vapor interface} \dotfill\ \pageref{sec:si_interface}
\item[] \hyperref[si-bibliography]{\textbf{References}} \dotfill\ \pageref{si-bibliography}
\item[] \hyperref[fig:si_rdf1]{\textbf{Figures S1--S19}} \dotfill\ \pageref{fig:si_rdf1}
\end{description}
\clearpage
\section{Simulation protocols and reference data}
\label{sec:si_protocols}

\subsection{Models and simulation protocols}
UMA denotes UMA-S~1.2.1 with the OMol task; UMA~1.1 results are
labeled explicitly. OrbMol-v2 is the long-range model, while OrbMol-v3
denotes the conservative
\texttt{orb-v3-conservative-omol-20250820} checkpoint. The SPLICE comparison
includes L, C-L, C-S and OMol-7; only L appears in the main figures.
AllScAIP isolated-cluster results use the native potential; modified
bulk calculations are distinguished in Section~\ref{sec:si_allscaip_modification}.
eSEN uses NPT trajectories for density, compressibility and expansivity,
and NVE trajectories for structure, collective fluctuations, dynamics
and the liquid energy entering the vaporization enthalpy. Supplementary
bulk comparisons also include OFF23-M/L, POLAR-L, DPA4 Neo/Nano,
AIMNet2, MP-0, SO3LR-Tauri-M and the empirical potentials listed in
\textbf{Table~\ref{tab:si_protocols}.} DPA4 Nano has NVT structural data but
no NVE transport results.
The four-site empirical model is TIP4P-Ew. The
TIP4P/2005f (harmonic) implementation replaces its Morse bond with the harmonic
curvature at the minimum; details are given in
Section~\ref{sec:si-simulation-methods}.

\begin{table}[htbp]
\centering\small\setlength{\tabcolsep}{4pt}
\caption{Integration and sampling parameters for bulk NVE and NVT
interface simulations. DPA4 Nano's separate structural comparison uses NVT.
The OrbMol-v2 row describes its ambient structural comparison;
transport replica counts are specified in the text. Sample duration excludes equilibration
and is rounded to the nearest ps. Ranges reflect differences between
models, temperatures or runs; exact durations and exclusions are listed
in the supplementary run tables. Saved-frame spacing is distinct from
integration timestep. Trajectories containing the same configurations
at different output intervals are counted once.}
\label{tab:si_protocols}
\begin{tabular}{>{\raggedright\arraybackslash}p{0.35\linewidth}rrrr>{\raggedright\arraybackslash}p{0.13\linewidth}}
\toprule
Models & Waters & Step (fs) & Saved (fs) & Sample (ps) & Runs/state \\
\midrule
MH-1 (OMol/SPICE); OFF23-M/L, OFF24-M; POLAR-M/L; AIMNet2; MP-0;
UMA 1.1; OrbMol-v3; revPBE-D3OPT MLIP
& 1000 & 0.5 & 2 or 5 & $\sim$40--490 & 1--3 \\
UMA 1.2.1 & 1000 & 0.5 & 5 & 90--190 & 3 \\
OrbMol-v2 & 1000 & 0.5 & 5 & 90 & 3 \\
DPA4 Air/Neo & 1000 & 0.5 & 5 & 90 & 3 \\
AMOEBA14 & 1000 & 1 & 5 & 90 & 3 \\
SPLICE-L, C-L, C-S, OMol-7 & 1000 & 0.5 & 5 & 90 & 3; OMol-7: 1 \\
eSEN & 1000 & 0.5 & 5 & 90 & 1 \\
SO3LR-Tauri-M & 1000 & 0.5 & 5 & 90 & 1 \\
TIP3P, SPC/E, TIP4P-Ew, OPC, OPC3 & 1000 & 2 & 4 & 390 & 1 \\
SPC/Fw, TIP3P/Fw, TIP4P/2005f (harmonic) & 1000 & 1 & 5 & 490 & 1 \\
Classical MB-pol & 256 & 0.1 & 40 & 140 & 3 \\
MH-1 (OMol), interface & 512 & 0.5 & 100 & 1000 & 3 \\
\bottomrule
\end{tabular}

\end{table}

The bulk $NVE$ comparisons and most MLIP campaigns target 277.15, 290, 298.15 and 310~K.
The empirical $NPT$/$NVT$ campaigns also include 275 and 280~K. Rigid fixed-charge
models use five $NPT$/$NVT$ replicas per state and flexible fixed-charge models use
three; their separate $NVE$ comparisons use one trajectory per state at the four
temperatures. AMOEBA14 uses five $NPT$/$NVT$ replicas and three $NVE$ replicas per state.
DPA4 and
MB-pol NPT simulations target 1~atm; the other NPT simulations target
1~bar. Section~\ref{sec:si-simulation-methods} specifies the engines,
model files, numerical precision, preparation and coupling settings.
The analysis windows in \textbf{Table~\ref{tab:si_protocols}} exclude equilibration
and can be shorter than the full production lengths in
\textbf{Table~\ref{tab:si-sim-settings}.}
SPLICE and eSEN NPT analysis of density and pressure/temperature response
uses the final 200~ps of 400~ps trajectories.
SPLICE NVT analysis uses the 50--500~ps interval.
The selected SPLICE, eSEN and SO3LR NVE trajectories use 10--100~ps
with 5~fs output. Separate ambient 2~fs streams cover 10--50~ps;
they are not pooled with the longer streams.
Trajectories sharing configurations at different output intervals are
not independent replicas. For TIP3P, SPC/E, TIP4P-Ew, OPC, OPC3, SPC/Fw,
TIP3P/Fw and TIP4P/2005f, 20~ps of equilibration precedes saved NVE
production, of which the first 10~ps is discarded.

\subsection{Simulation software and settings}
\label{sec:si-simulation-methods}

This subsection documents the software and simulation settings behind the bulk-water trajectories in this work. All
fixed-charge force fields, AMOEBA14 and all machine-learned interatomic potentials (MLIPs) except DPA4, eSEN-OMol,
SPLICE and SO3LR-Tauri-M were simulated with one OpenMM workflow, described first; MB-pol and DPA4 were propagated by the i-PI engine and
are described in their own paragraphs. eSEN-OMol and SPLICE use a JAX-based driver described below; SO3LR-Tauri-M uses
its native driver. The AllScAIP
bulk calculations are described in Section~\ref{sec:si_allscaip_modification}. \textbf{Table~\ref{tab:si-sim-settings}} summarizes
the simulation settings; retained windows and observable-specific exclusions are given in
\textbf{Table~\ref{tab:si_analysis_selection}} and the numerical supplement. All simulations treat the
nuclei classically.

\paragraph{Common OpenMM workflow.}
Most bulk simulations were run with OpenMM~8.\cite{s001} A cubic box of exactly
$N$ water molecules was generated with OpenMM's \texttt{Modeller.addSolvent}, which tiles a pre-equilibrated water box
and retains $N$ molecules (initial density $\approx 0.90$~g\,cm$^{-3}$ for $N=1000$); because an MLIP consumes only the
O and H atoms, MLIP boxes were packed with TIP3P geometry. Each run then (i)~minimized the energy with OpenMM's
L-BFGS minimizer; (ii)~drew Maxwell--Boltzmann velocities at the target temperature with a replica-specific random seed,
so that the replicas of a state point share the initial coordinates but not the initial velocities; (iii)~equilibrated
for 100~ps at constant volume ($NVT$); (iv)~equilibrated for 400~ps at 1~bar ($NPT$); and (v)~sampled 500~ps of $NVT$
production started from the final $NPT$ configuration and box, saving a frame every 500~fs (1000 frames). The
equilibrium density is the mean over the second half (200~ps) of the $NPT$ phase. All thermostatted phases used
OpenMM's Nos\'e--Hoover chain integrator\cite{s002,s003,s004} with a chain length of
three, a collision frequency of 1~ps$^{-1}$, three multiple time steps and a seven-term Yoshida--Suzuki factorization;
a deterministic thermostat was chosen so that the dynamical observables are not damped by stochastic friction. Pressure
was controlled by an isotropic Monte Carlo barostat\cite{s005,s006} at 1~bar that attempts a
volume move every 25 steps. In the classical systems a trial move scales the molecular centers; the MLIP systems contain
no bonded terms, so OpenMM treats every atom as its own molecule and the trial moves scale atomic positions. All
systems used standard atomic masses without hydrogen-mass repartitioning and removed the center-of-mass motion at every
step. Restarts retained positions, velocities and box vectors, but reinitialized the thermostat-chain variables
and adaptive barostat volume step because these were not stored in the serialized state.

\paragraph{NVE protocol.}
Microcanonical trajectories were branched from an equilibrated $NPT$ end state at the target temperature: the replica's
own or, for several MACE models, one state shared by the replicas of that temperature. The box and the molecular
centers were first rescaled isotropically to the mean $NPT$ density of that temperature, leaving every molecule's
internal geometry unchanged. Replica~0 kept the velocities of its seed state, and replicas 1 and 2 received new
Maxwell--Boltzmann velocities from replica-specific seeds, so that replicas sharing a seed state diverge from the start.
The system was re-equilibrated by 100~ps of Nos\'e--Hoover $NVT$ at the fixed volume, followed by a 50~ps $NVE$ burn-in
in which the velocities were rescaled to the target temperature every 2~ps. Production then used OpenMM's leapfrog
Verlet integrator with the model's own time step and no thermostat, in two tiers: 100~ps saved every 5~fs at all four
temperatures (the 5~fs tier) and 50~ps saved every 2~fs at 298.15~K (the 2~fs tier). Positions, velocities and forces
were written at every frame, except for replica-0 2~fs trajectories containing positions and velocities only.
Replica-0 analysis windows can be subsets of longer continuous trajectories; shared configurations are not counted
as independent samples. Because production is not thermostatted, $NVE$ temperatures are measured rather than imposed,
and deviations of a few kelvin from the nominal value are expected. Model-specific deviations from this protocol are
given below.

\paragraph{Rigid fixed-charge force fields.}
TIP3P,\cite{s007} CHARMM-modified TIP3P,\cite{s008} SPC/E,\cite{s009}
TIP4P-Ew,\cite{s010} OPC\cite{s011} and OPC3\cite{s012} used the parameter files
distributed with OpenMM (\texttt{amber14/tip3p.xml}, \texttt{charmm36.xml} with \texttt{charmm36/water.xml},
\texttt{amber14/spce.xml}, \texttt{amber14/tip4pew.xml}, \texttt{amber14/opc.xml} and \texttt{amber14/opc3.xml}). The
four-site TIP4P-family model is TIP4P-Ew; the original TIP4P was not simulated.
Boxes were packed with TIP3P (TIP3P, CHARMM-TIP3P, OPC3), SPC/E (SPC/E) or
TIP4P-Ew geometry (TIP4P-Ew, OPC), and the model's own geometry was then imposed by the constraints. Following the
ensemble policy of the main text, all six were simulated rigid: SETTLE\cite{s013} held each molecule rigid
(constraint tolerance $10^{-5}$), the four-site M~sites were massless virtual sites, and the time step was 2~fs.
Electrostatics used smooth particle-mesh Ewald\cite{s014,s015} with a 0.9~nm real-space cutoff and
an Ewald error tolerance of $5\times10^{-4}$ (splitting parameter 2.92~nm$^{-1}$). Lennard-Jones interactions were truncated at 0.9~nm without a switching function and with the analytic
long-range dispersion correction, except for CHARMM-TIP3P, whose force-field file disables that correction (its
Lennard-Jones terms, including those on hydrogen, are evaluated by a separate pair force truncated at 0.9~nm).
Production used OpenMM~8.2 on the CUDA platform in mixed precision on NVIDIA RTX~A6000 GPUs, with five replicas at
275, 277.15, 280, 290, 298.15 and 310~K; boxes of 512 and 1728 molecules were also simulated, but only $N=1000$ is
analyzed here. The rigid $NVE$ runs (one replica at each of 277.15, 290, 298.15 and 310~K; OpenMM~8.4) kept SETTLE and
the 2~fs step and differ from the protocol above: each started from a separate 50~ps rigid $NPT$ equilibration of a
freshly built box, followed by 20~ps of $NVT$ at its final box and a 20~ps $NVE$ burn-in with velocity rescaling every
1~ps; production lasted 400~ps with a frame every 4~fs, since a 5~fs interval is not a multiple of the 2~fs step.

\paragraph{Flexible fixed-charge force fields.}
SPC/Fw,\cite{s016} TIP3P/Fw\cite{s016} and TIP4P/2005f\cite{s017} were implemented as
custom OpenMM force-field files with harmonic O--H bonds and H--O--H angles and no constraints. SPC/Fw uses
$r_0=1.012$~\AA{} and $\theta_0=113.23^\circ$ with SPC charges and Lennard-Jones parameters; TIP3P/Fw uses the same force
constants with $r_0=0.96$~\AA{}, $\theta_0=104.5^\circ$ and TIP3P charges and Lennard-Jones parameters. The Morse O--H
bond of TIP4P/2005f was replaced by its harmonic equivalent ($k=2D\beta^2$, $r_0=0.9419$~\AA{}), with
$\theta_0=107.4^\circ$ and the TIP4P/2005 charges on a massless M~site; this preserves the equilibrium geometry and the
curvature at the minimum but not the anharmonicity of the O--H stretch. Nonbonded interactions were treated as for the
rigid models (PME, 0.9~nm, long-range dispersion correction). The time step was 1~fs, and production used OpenMM~8.4 on
the CUDA platform in mixed precision (NVIDIA RTX PRO~6000 Blackwell GPUs) with three replicas at the six temperatures
listed above and $N=1000$. Their $NVE$ runs (one replica per temperature, 277.15--310~K) started from a separate 50~ps
flexible $NPT$ equilibration, followed by 20~ps of $NVT$ and a 20~ps burn-in, and sampled 500~ps every 5~fs.

\paragraph{AMOEBA14.}
The polarizable AMOEBA14 water model\cite{s018} was converted from Tinker's \texttt{water14.prm} into an
OpenMM force-field file. The force-field files shipped with OpenMM (\texttt{amoeba2013.xml}, \texttt{amoeba2018.xml})
contain the earlier AMOEBA03 water parameters; applied to Tinker's AMOEBA03 file, our converter reproduces OpenMM's
AMOEBA03 energy to a relative $10^{-6}$. Permanent multipoles and induced dipoles were treated with PME (0.9~nm
real-space cutoff, Ewald error tolerance $10^{-4}$, fifth-order B-splines), with mutual polarization converged to a
target $\epsilon$ of $10^{-5}$ and Thole damping. The buffered 14-7 van der Waals term was truncated at 0.9~nm, with
OpenMM's built-in taper from 0.81~nm and the long-range correction. The model is flexible (no constraints;
anharmonic bond and angle terms with Urey--Bradley coupling), and it was integrated with a 1~fs step in OpenMM~8.4 on
the CUDA platform in mixed precision (RTX PRO~6000 Blackwell GPUs), with five replicas at the six temperatures and
$N=1000$. Its 5~fs $NVE$ tier (three replicas at each of the four temperatures) follows the standard protocol; the
298.15~K 2~fs tier used 20~ps of $NVT$, a 10~ps burn-in and 50~ps of production, recording the total (permanent plus
induced) dipole.

\paragraph{MB-pol.}
MB-pol was evaluated in its original parametrization\cite{s019,s020,s021} (the
\texttt{h2o} monomer of MBX, not MB-pol(2023)) with MBX~v1.4.0\cite{s022}, compiled with OpenMP and run in
double precision on 48 CPU cores, coupled to i-PI~3.2.0 or 3.3.0\cite{s023} through MBX's i-PI driver over a
local TCP socket. The system comprised 256 flexible water molecules
in a cubic box of edge 19.7295~\AA{} (0.9972~g\,cm$^{-3}$), started from MBX's example liquid configuration;
The $NPT$ replicas differ in their random seeds; the $NVE$ branching procedure is specified below.
The two- and three-body terms were truncated at 9.5 and 7.0~\AA{},
electrostatics and dispersion used particle-mesh Ewald sums (real-space cutoff 9.5~\AA{}, $\alpha=0.6$, grid density
2.5, spline order~6), and the induced dipoles were propagated by always-stable predictor--corrector extrapolation
($k=6$) with periodic conjugate-gradient re-initialization (tolerance $10^{-16}$). i-PI used one bead (classical
nuclei), standard H and O masses, no constraints and fixed center of mass. $NPT$ runs used a 0.5~fs step for 1~ns, a
white-noise Langevin thermostat with $\tau=25$~fs and the isotropic Bussi--Zykova-Timan--Parrinello
barostat\cite{s024} ($\tau=250$~fs, with its own Langevin thermostat of $\tau=250$~fs) at 1~atm. $NVT$ runs
(0.5~fs, 100~ps, Langevin $\tau=25$~fs) kept the 0.9972~g\,cm$^{-3}$ box at every temperature rather than MB-pol's own
$NPT$ density; the strong thermostat makes these trajectories unsuitable for transport. $NVE$ runs used velocity Verlet
at the same 0.9972~g\,cm$^{-3}$ density. The low-frequency tier (dt 0.1~fs, 150~ps, a frame every 40~fs) was seeded
for replica~0 from the final $NVT$ state and brought to the target temperature by iterated 5--15~ps $NVE$ windows
with momentum rescaling (tolerance 0.8--1.5~K). Replicas~1 and~2 were branched from replica~0's rescaled trajectory
(16--131~ps into it) with the momenta permuted at random within each element and without further rescaling, so they
share replica~0's total energy. The 298.15~K 2~fs tier (dt 0.2~fs, 50~ps, positions, velocities, forces and the MBX
dipole every 2~fs) continued from the final state of the same replica's low-frequency run. Measured temperatures in
the low-frequency tier lie within 1.8~K of target except 290~K replica~2 (294.1~K) and 298.15~K replica~1 (295.9~K);
those of the 2~fs tier are 296.1--297.1~K.
The reported bulk structural and dynamical reference uses the 40~fs records;
the 2~fs tier is not used in the analyses presented here.

\paragraph{MLIP inference in OpenMM.}
The OpenMM MLIPs were coupled through openmm-ml\cite{s001} (version~1.7; 1.2 for the
TorchScript MACE-OFF23-S runs) and evaluated with PyTorch.\cite{s025} Their force evaluations are conservative:
the forces are the negative gradient of the predicted energy, obtained by automatic differentiation. Two coupling paths
were used. MACE-OFF23 small at 277.15, 298.15 and 310~K ran through openmm-torch, which executes a TorchScript
compilation of the model (with NNPOps kernels) as a force inside OpenMM's CUDA context. All other runs used openmm-ml's
ASE interface, in which a Python callback passes the positions and box vectors at every step to the model's own ASE
calculator\cite{s026} running on the GPU and returns the energy and forces: mace-torch~0.3.16 with
cuEquivariance~0.10 kernels\cite{s027} for the MACE family, fairchem-core~2.21.0\cite{s028} for UMA,
orb-models~0.7.0\cite{s029} for the Orb models, and aimnet~0.2.0 for AIMNet2. OpenMM applies no cutoff,
switching function or long-range correction to an MLIP: the interaction range is the model's own
(\textbf{Table~\ref{tab:si-mlip-software}}), and periodic images enter through each library's neighbour search using the current
box vectors. Every system was neutral closed-shell water (total charge 0 and, where the model takes it, spin
multiplicity 1). Models were evaluated in single precision (float32) with TF32 tensor-core matrix multiplication
disabled and without torch.compile, except where noted for the Orb models. The OpenMM side used OpenMM~8.5.2 (8.2.0 for
the TorchScript runs) on the CUDA platform in mixed precision or on the CPU
platform, which integrates Nos\'e--Hoover and Verlet dynamics with OpenMM's double-precision reference kernels; the
MLIP itself was always
evaluated on a single GPU (NVIDIA A100 or H100, 80~GB; a few segments on B300 or RTX PRO~6000 GPUs). All MLIPs were
integrated with a 0.5~fs time step and no constraints.

\paragraph{MACE-OFF.}
MACE-OFF23 small, medium and large and MACE-OFF24 medium\cite{s030} are MACE models\cite{s031}
for organic molecules trained on SPICE\cite{s032} at the $\omega$B97M-D3(BJ)/def2-TZVPPD level. They are
purely local, with radial cutoffs of 4.5~\AA{} (OFF23-S), 5.0~\AA{} (OFF23-M and -L) and 6.0~\AA{} (OFF24-M) and two
interaction layers (receptive fields of 9--12~\AA{}); dispersion enters only through the training labels, within that
range. OFF23-S at 277.15, 298.15 and 310~K used openmm-ml's built-in \texttt{mace-off23-small} potential through
openmm-torch in single precision without cuEquivariance (OpenMM~8.2.0, openmm-ml~1.2, PyTorch~2.5.1 with CUDA~11.8,
A100 GPUs). All other MACE-OFF runs, including OFF23-S at 290~K and in $NVE$, loaded the published checkpoints with
mace-torch's \texttt{mace\_off} loader in float32 with cuEquivariance and ran through the ASE interface (OpenMM~8.5.2,
PyTorch~2.5.1 with CUDA~12.1, A100 and H100 GPUs). OFF23-M and -L runs at 277.15, 298.15 and 310~K include
segments with CPU and CUDA integration. The checkpoints are distributed in float64 and were evaluated in
float32.

\paragraph{MACE-MP-0.}
The medium MACE-MP-0 materials model\cite{s033} (checkpoint \texttt{2023-12-03-mace-128-L1}, trained on
MPtrj\cite{s034} at the PBE/PBE+$U$ level) was loaded with mace-torch's \texttt{mace\_mp} loader and run as
MACE-OFF24-M (float32, cuEquivariance, ASE interface, OpenMM~8.5.2, PyTorch~2.5.1). It is local, with a 6.0~\AA{}
cutoff and two interaction layers; the optional D3 dispersion correction of \texttt{mace\_mp} was left disabled.

\paragraph{MACE-MH-1.}
MACE-MH-1\cite{s035} is a single checkpoint with six output heads, a 6.0~\AA{} cutoff, two
interaction layers and a short-range ZBL repulsion. Because openmm-ml does not expose head selection and would silently
use head~0, a materials head, we constructed mace-torch's \texttt{MACECalculator} directly with \texttt{head="omol"}
(trained on 1\% of OMol25,\cite{s036} $\omega$B97M-V/def2-TZVPD) or \texttt{head="spice\_wB97M"} (trained on
SPICE), in float32 with cuEquivariance, and passed it to openmm-ml's ASE interface (OpenMM~8.5.2, PyTorch~2.5.1 with
CUDA~12.1, A100 and H100 GPUs). The two heads are reported as separate models. The OMol-head runs at
277.15, 298.15 and 310~K include segments with CPU and CUDA integration.

\paragraph{MACE-POLAR.}
MACE-POLAR-1 S, M and L\cite{s037} (trained on OMol25,\cite{s036} $\omega$B97M-V/def2-TZVPD)
combine a local MACE (6.0~\AA{} cutoff; one, two and three interaction layers, respectively) with learned long-range
electrostatics. Each layer predicts Gaussian charge and dipole densities (width 1.5~\AA{}) whose electrostatic
interaction is summed in reciprocal space up to $|\mathbf k|=1.847$~\AA$^{-1}$, with no real-space cutoff and the
$\mathbf k=0$ term omitted; two non-self-consistent field-response updates and a Fukui-function charge equilibration that
enforces the total charge follow. The models were run with mace-torch's dedicated \texttt{mace\_polar} calculator (total
charge 0, spin multiplicity 1, zero external field) in float32; only internal normalization sums are accumulated in
float64, and the reciprocal-space sum is evaluated in float32. Production used OpenMM~8.5.2 with PyTorch~2.5.1 (CUDA~12.1)
and cuEquivariance on A100 and H100 GPUs. Some segments at 277.15, 298.15 and 310~K instead used H100 GPUs,
NGC PyTorch~2.12 pre-release (CUDA~13.2), OpenMM's CPU platform and kernels with or without cuEquivariance;
for POLAR-M this includes most of the $NVT$ production at those temperatures.
Coverage differs by size. For POLAR-M, three replica-0 trajectories of the 5~fs tier (277.15, 290 and
310~K) used a 50~ps settle, a 50~ps burn-in and 50~ps of production. POLAR-S has $NPT$ and $NVT$ only. For POLAR-L,
the 277.15, 298.15 and 310~K $NVT$ productions were shortened to 250~ps (replica~0) and 22--56~ps (replicas 1 and 2),
and its 5~fs $NVE$ tier lacks 290~K.

\paragraph{REVPBE-D3OPT.}
MLIP-revPBE-D3$^{\mathrm{OPT}}$\cite{s038} is a water-specific MACE model (0.51~M parameters; H and O only;
6.5~\AA{} cutoff; two interaction layers; one head) trained on revPBE-D3 data whose D3 parameters were re-optimized
against diffusion Monte Carlo; dispersion enters only through the training labels, and no D3 term was added at run
time. The published checkpoint (trained with MACE~0.3.8) was loaded with mace-torch~0.3.16's \texttt{MACECalculator}
(head \texttt{default}, float32, cuEquivariance) through the ASE interface (OpenMM~8.5.2, PyTorch~2.5.1, A100 and H100
GPUs).

\paragraph{Orb models.}
OrbMol-v2 and OrbMol-v3 (the Orb-v3-conservative-OMol model)\cite{s039,s040} were run with
orb-models~0.7.0\cite{s029} (pretrained \texttt{orbmol\_v2} and \texttt{orb\_v3\_conservative\_omol}, both with
forces from the energy gradient) through the ASE interface, with total charge 0 and spin multiplicity 1. Both use a
6.0~\AA{} cutoff, five message-passing layers and at most 120 neighbors per atom, a cap never reached in liquid water,
where about 90 atoms lie within 6~\AA{} of each atom. OrbMol-v2, trained on OMol25 and
OPoly26,\cite{s036,s041} adds learned atomic charges whose Coulomb energy is computed by
particle-mesh Ewald (relative accuracy $10^{-6}$, fourth-order splines); OrbMol-v3 is local apart from a ZBL
repulsion. The default precision of orb-models, \texttt{float32-high}, enables TF32 matrix multiplication, which made
OrbMol-v2 heat by tens to hundreds of kelvin in $NVE$. All OrbMol-v2 $NVE$ runs, and all OrbMol-v3 $NVE$ runs except the
290~K replica~0 of the 5~fs tier and the 2~fs-tier run, therefore used \texttt{float32-highest} (strict float32); the
$NPT$ and $NVT$ runs used the default. The exceptions are five OrbMol-v2 replicas (277.15~K replica~0, 298.15~K replicas
0 and 2, 310~K replicas 0 and 1), which instead used 20~ps of strict-FP32, warm-started $NPT$ from the end state
of the 290~K replica-1 run ($\approx 1.10$~g\,cm$^{-3}$, including velocities). Density was averaged over the final
10~ps, and 500~ps $NVT$ trajectories started from these states. The short $NPT$ windows do not establish convergence
of slow volume fluctuations; their use for compressibility and its sensitivity interval is described in
Section~\ref{sec:si_estimators}. OrbMol-v2 $NVE$ runs used the standard protocol, each seeded from its corresponding
$NPT$ end state, with 2~fs-tier velocity seeds distinct from their 5~fs-tier counterparts. The 310~K replicas 1 and 2
of the 5~fs tier used A100 GPUs; the other $NVE$ runs used H100 GPUs.
The environments combined OpenMM~8.5.2 with PyTorch~2.10 or 2.11 (CUDA~12.8--12.9). Most $NPT$ and $NVT$ runs and the
OrbMol-v3 $NVE$ runs used OpenMM's CPU platform with the model on A100 GPUs, and the OrbMol-v2 warm-started $NPT$ and H100 $NVE$ runs
used the CUDA platform in mixed precision. Inference was eager, except that orb-models compiled the model with torch.compile in the
five OrbMol-v2 warm-start $NPT$ runs (made on an RTX PRO~6000 GPU) and in the 277.15 and 298.15~K replica-0 OrbMol-v3
$NVE$ runs. One OrbMol-v3 $NPT$ run (298.15~K replica~2) lasted 253.5~ps. OrbMol-v3 5~fs-tier $NVE$ production comprises three
replicas at 277.15, 298.15 and 310~K and one replica at 290~K.

\paragraph{UMA.}
UMA-S~1.1 (\texttt{uma-s-1p1}) and UMA-S~1.2.1 (\texttt{uma-s-1p2p1})\cite{s042} were run with
fairchem-core~2.21.0:\cite{s028} the checkpoint was loaded by path as a prediction unit (float32, TF32 disabled, no
compilation) and wrapped in fairchem's ASE calculator with the \texttt{omol} task (OMol25, $\omega$B97M-V/def2-TZVPD)
and total charge 0, the spin multiplicity defaulting to a singlet. Both use a 6.0~\AA{} cutoff, four message-passing
layers with $l_{\max}=m_{\max}=2$, a mixture of linear experts (32 experts in 1.1, 64 in 1.2.1) and a 300-neighbour cap
that is not reached in water. Neither has an explicit long-range term, although 1.2.1 constrains three scalar channels
to sum to the total charge after each layer. The UMA-S~1.1 runs at 277.15, 298.15 and 310~K used H100 GPUs in an NGC
container (PyTorch~2.8.0, CUDA~12.8) with OpenMM's CPU platform, and its 290~K $NPT$ runs on H100 and A100 GPUs
(OpenMM~8.5.2, PyTorch~2.8.0). Its 290~K $NVT$ production is incomplete (18--145~ps), and its $NVE$ data comprise the
298.15~K replica~0 of the 5~fs tier, two incomplete runs and the 2~fs-tier replica~0. UMA-S~1.2.1 ran entirely on H100
GPUs on the CUDA platform in mixed precision (OpenMM~8.5.2, PyTorch~2.8.0 with CUDA~12.8), with 200~ps of $NPT$ (density
averaged over the last 100~ps). Its $NVE$ runs started from each replica's own $NPT$ end state with a shortened
equilibration of 10~ps $NVT$ and a 10~ps burn-in, and its 5~fs tier lasted 100--200~ps.

\paragraph{AIMNet2.}
AIMNet2\cite{s043} (aimnet~0.2.0, weights \texttt{aimnet2\_wb97m\_d3\_0}, trained at the
$\omega$B97M-D3(BJ) level) was run with openmm-ml's built-in \texttt{aimnet2} potential, which calls the AIMNet2
calculator through openmm-ml's Python callback with positions and box vectors in float32, for total charge 0 and spin
multiplicity 1. Its message passing is local, within 5.0~\AA{} over three passes, but it adds two explicit long-range
terms. The Coulomb energy of its learned atomic charges is evaluated under periodic boundaries by damped shifted-force
summation\cite{s044} ($\alpha=0.2$~\AA$^{-1}$, 15~\AA{} cutoff), and D3(BJ)
dispersion\cite{s045,s046} is switched off smoothly between 12 and 15~\AA{}. The environment
combined OpenMM~8.5.2 with PyTorch~2.10.0 (CUDA~12.8). Runs at 277.15, 298.15 and 310~K used OpenMM's CPU platform with the
model on A100 GPUs, and the 290~K runs and the $NVE$ runs used the CUDA platform in mixed precision on H100 GPUs. The 5~fs
$NVE$ tier holds one replica per temperature, taken as the first 100~ps of a 500~ps run, and the 2~fs tier holds one
replica.

\paragraph{DPA4.}
DPA4\cite{s047} Nano, Neo and Air (checkpoints DPA4-Nano-OMol25-100M-v20260820, DPA4-Neo-OMol25-100M-v20260820
and DPA4-Air-OMol25-100M-v20260820) were evaluated with
DeePMD-kit~3.2.0\cite{s048} on its PyTorch backend (PyTorch~2.11, CUDA~12.8), as ahead-of-time compiled
models frozen with TF32 disabled and run in float32 on one NVIDIA A100 GPU per simulation. Each model uses a 6.0~\AA{}
cutoff with two (Nano, Neo) or three (Air) interaction blocks and has no explicit long-range term; it was called as an
ASE calculator (charge 0, spin multiplicity 1) from i-PI~3.3.0\cite{s023} over a UNIX-domain socket. The
system comprised 1000 flexible water molecules placed with random orientations on a jittered cubic lattice at
0.997~g\,cm$^{-3}$ (edge 31.074~\AA{}), with replica-specific lattice and velocity seeds and no energy minimization.
i-PI used one bead, standard masses, no constraints and fixed center of mass. $NPT$ runs used a 0.5~fs step for
200~ps, a white-noise Langevin thermostat with $\tau=100$~fs and the isotropic Bussi--Zykova-Timan--Parrinello
barostat\cite{s024} ($\tau=1$~ps, with its own Langevin thermostat of $\tau=250$~fs) at 1~atm. $NVT$ runs (0.5~fs,
200~ps, Langevin $\tau=100$~fs, a frame every 100~fs) used a cubic box of the mean volume over the last 80\% of the
$NPT$ run but restarted from the initial lattice with fresh velocities, so they open with their own equilibration
transient. The 5~fs $NVE$ tier comprised a 50~ps burn-in of 25 consecutive 2~ps $NVE$ segments, with the kinetic
temperature rescaled to target between segments, followed by 100~ps of velocity-Verlet production saving positions,
velocities and forces every 5~fs; the 298.15~K 2~fs tier ran 50~ps from the same post-burn-in state, so the two tiers
are not independent. Neo and Air were run at four temperatures with three replicas; Nano was run for replica~0 only,
in $NPT$ and $NVT$ (its density, 0.76--0.78~g\,cm$^{-3}$, is far from that of water).

\paragraph{SPLICE.}
SPLICE-L, SPLICE-C-L, SPLICE-C-S and SPLICE-OMol-7\cite{s049} were simulated outside OpenMM, with our own driver
(\path{splice_water.py}) on the SPLICE software stack: the \texttt{mlip\_space} source at commit \texttt{8298a1e9},
JAX~0.10.2\cite{s050} with Equinox~0.13.8,\cite{s051} cuEquivariance~0.10.0 and CuPy~14.1.1
(CUDA~13), on one NVIDIA H100 80~GB GPU per run. The driver keeps SPLICE's GPU-resident system state, cell-list
neighbor list (rebuilt every step; its padded edge array grows on overflow, so no pair within the cutoff is dropped),
force evaluation, energy minimizer and Monte Carlo barostat, and replaces the Langevin thermostat of SPLICE's own MD
loop by velocity-Verlet integration with on-step velocities, coupled in thermostatted phases to a Nos\'e--Hoover
chain\cite{s004} with OpenMM's chain length (three), time constant (1~ps) and thermostat masses, integrated by
a Trotter factorization\cite{s052} with one second-order sub-step per half step (OpenMM: three
multiple time steps with a seven-term Yoshida--Suzuki factorization). Pressure was held at 1~bar by SPLICE's isotropic Monte Carlo
barostat,\cite{s005,s006} which attempts a volume move every 25 steps, adapts its step
size towards 50\% acceptance and scales molecular centers of mass using unwrapped coordinates, preserving the
internal geometry of molecules spanning periodic boundaries. Positions and velocities were stored in single
precision and the kinetic energy summed in double precision; the models' dense linear layers use TF32 tensor-core
arithmetic, as specified in their architecture files, and their tensor products and symmetric contractions FP32.
Unlike the OpenMM runs, every replica started from its own configuration: 1000 molecules of TIP3P geometry on a
simple cubic lattice at 0.997~g\,cm$^{-3}$ (edge 31.07~\AA{}), each randomly oriented and displaced by up to 0.15~\AA{}
and redrawn until no atom lay within 1.7~\AA{} of another molecule, from a seed ($1000\,T/\mathrm{K}+r$ for replica $r$)
that also drew the initial velocities and the barostat moves. After 200 steps of capped steepest descent (largest atomic
displacement 0.1~\AA{} per step), velocities were drawn from the Maxwell--Boltzmann distribution, freed of
center-of-mass motion and rescaled to the target temperature, and each replica ran 100~ps of $NVT$ at the lattice
volume and 400~ps of $NPT$; the density is the mean over the second half. The $NPT$ end state, rescaled by its
molecular centers of mass to the mean-density box and keeping its velocities, started both the 500~ps $NVT$
production (a frame every 500~fs) and the $NVE$ branch, which followed the common protocol (100~ps of Nos\'e--Hoover
$NVT$, 50~ps $NVE$ burn-in rescaled to the target temperature every 2~ps, 100~ps of production every 5~fs at all four
temperatures and 50~ps every 2~fs at 298.15~K from the same post-burn-in state) but stored only positions and on-step
velocities. The center-of-mass velocity was removed every 100 steps in thermostatted phases and at each burn-in
rescaling, and not during $NVE$ production. SPLICE-L, -C-L and -C-S were run with three replicas per temperature and
SPLICE-OMol-7 with one; the charge- and spin-conditioned models (SPLICE-C-L, -C-S and -OMol-7) were evaluated as
neutral singlets (total charge 0, spin multiplicity 1, the model default). Restarts retained positions, velocities,
box, thermostat-chain variables and adaptive barostat step from checkpoints every 5~ps (1~ps for SPLICE-OMol-7),
recomputed forces, and deterministically reseeded the barostat random-number stream from the checkpoint index.
Analysis excludes duplicated frames and checks continuity across restarts. The total energy of the $NVE$ productions
drifts by $-0.0003$ to $+0.0014$~meV\,atom$^{-1}$\,ps$^{-1}$, and their mean temperatures lie within 3.4~K of the target.
Model and driver checksums are listed in \textbf{Table~\ref{tab:si-splice-ids}.}

\paragraph{eSEN-OMol.}
eSEN-OMol is the conserving eSEN-sm checkpoint trained on OMol25\cite{s053,s036}
(\path{esen_sm_conserving_all.pt}, EMA weights; four message-passing blocks with $l_{\max}=m_{\max}=2$ and 128
channels, 6.0~\AA{} cutoff, 6.3~M parameters, forces from the energy gradient), run through the SPLICE stack's JAX port
of the architecture, whose full forward pass agrees with a reference implementation of the checkpoint to
double-precision round-off, with total charge 0 and spin multiplicity 1. It was evaluated entirely in float32 without TF32
(\path{jax_default_matmul_precision} set to \texttt{highest}). The port adds per-element reference energies
to the atomic energies, which puts the float32 total of 1000 molecules near $-2.08\times10^{6}$~eV, where it resolves
only 0.125~eV (about $5\,k_BT$), so that the Monte Carlo acceptance test would read rounding noise; we set these
reference energies to zero. At fixed composition this is a constant shift: forces and all energy differences are
unchanged, and the total, about $-290$~eV, resolves $\sim3\times10^{-5}$~eV. eSEN-OMol was run with the SPLICE workflow
above (MD5 c1911a75e1367119615761ee18dd1525, \path{splice_water_v2.py}), one replica per temperature, checkpoints every 0.5--1~ps, and about
0.42~s per step on one H100 GPU. Production comprises one 100~ps $NVE$ trajectory at each of
277.15, 290, 298.15 and 310~K, saved every 5~fs, and a separate 50~ps ambient trajectory saved every 2~fs.
The structural, collective and transport comparisons use the 5~fs trajectories after a 10~ps discard;
the two resolutions are not pooled. Retained analysis windows and observable-specific choices are specified in
\textbf{Table~\ref{tab:si_analysis_selection}} and Section~\ref{sec:si_estimators}.
The vaporization estimate also uses the ambient $NVE$ liquid energy, with the thermal monomer reference
matched to its measured temperature of 300.34~K (\textbf{Table~\ref{tab:si_esen_hvap_nve}}).

\paragraph{SO3LR-Tauri-M.}
The supplementary comparison uses the native \texttt{flash} MD engine (\path{so3lr-tauri-m-2606}), with 1000 flexible water molecules and a 0.5~fs integration step.
Each of 277.15, 290, 298.15 and 310~K is represented by one trajectory. The $NPT$ stage spans 400~ps
at 1~bar; the density and pressure-response estimates use its second half.
The recorded precision settings are \texttt{precision=mixed} and \texttt{matmul\_precision=highest}.
Both electrostatics and dispersion use PME with a 12~\AA{} long-range real-space cutoff.
The configuration specifies \texttt{kspace\_smearing=2.0}, \texttt{kspace\_spacing=1.55} and four
interpolation nodes, with the same settings for dispersion and \texttt{dispersion\_damping=2.0}.
The $NPT$ Nos\'e--Hoover parameters are \texttt{nhc\_thermo=4000} and \texttt{nhc\_baro=8000}
(reported damping times of 2 and 4~ps, respectively).
The $NVE$ trajectories use velocity Verlet with on-step velocities, a 50~ps burn-in, and 100~ps
of production saved every 5~fs; the ambient 2~fs stream is a separate 50~ps trajectory.
The supplementary comparisons retain 10--100~ps from the 5~fs stream and use measured kinetic
temperatures with the center-of-mass degrees of freedom removed. The ambient mean is 301.42~K.
The 277.15~K diffusion estimate is excluded by the diffusive-regime criterion; single-trajectory
sampling and the unresolved long-time relaxation limits are specified in Section~\ref{sec:si_estimators}.

\begin{table}[htbp]
\centering
\caption{Simulation protocol by model. $\Delta t$: integration time step; $N$: water molecules; $T\times$rep.: number of
temperatures times replicas; $NPT$/$NVT$: equilibration and production lengths per replica; the two $NVE$ columns give
the full production length (frame interval in parentheses where it differs from the tier name) and the simulation
coverage, before observable-specific exclusions or equilibration discard. Analyzed windows and replica counts are
specified separately in \textbf{Table~\ref{tab:si_analysis_selection}} and the numerical supplement. OpenMM runs
used a Nos\'e--Hoover chain thermostat (1~ps$^{-1}$) and a Monte Carlo barostat (1~bar, every 25 steps); i-PI runs used
Langevin thermostats and the Bussi--Zykova-Timan--Parrinello barostat (1~atm).}
\label{tab:si-sim-settings}
\footnotesize\renewcommand{\arraystretch}{1.15}
\setlength{\tabcolsep}{3pt}
\begin{tabular}{@{}L{3.1cm}L{2.25cm}cccL{1.67cm}L{2.25cm}L{1.38cm}@{}}
\toprule
Model & Engine & $\Delta t$ (fs) & $N$ & $T\times$rep. & $NPT$/$NVT$ (ps) & $NVE$, 5~fs tier & 2~fs tier \\
\midrule
TIP3P, CHARMM-TIP3P, SPC/E, TIP4P-Ew, OPC, OPC3 & OpenMM 8.2 & 2 (rigid) & 1000 & $6\times5$ & 400/500 & 400 ps (4 fs), $4\times1$ & -- \\
SPC/Fw, TIP3P/Fw, TIP4P/2005f (harmonic) & OpenMM 8.4 & 1 & 1000 & $6\times3$ & 400/500 & 500 ps, $4\times1$ & -- \\
AMOEBA14 & OpenMM 8.4 & 1 & 1000 & $6\times5$ & 400/500 & 100 ps, $4\times3$ & 50 ps, 1 \\
MB-pol & i-PI 3.2/3.3, MBX 1.4.0 & 0.5 & 256 & $4\times3$ & 1000/100 & 150 ps (40 fs), $4\times3$ & 50 ps, 3 \\
MACE-OFF23 S & OpenMM 8.2/8.5.2 & 0.5 & 1000 & $4\times3$ & 400/500 & 100 ps, $4\times3$ & 50 ps, 1 \\
MACE-OFF23 M & OpenMM 8.5.2 & 0.5 & 1000 & $4\times3$ & 400/500 & 100 ps, $4\times3$ & 50 ps, 2 \\
MACE-OFF23 L & OpenMM 8.5.2 & 0.5 & 1000 & $4\times3$ & 400/500 & 100 ps, $4\times3$ & 50 ps, 1 \\
MACE-OFF24 M & OpenMM 8.5.2 & 0.5 & 1000 & $4\times3$ & 400/500 & 100 ps, $4\times3$ & 50 ps, 2 \\
MACE-MP-0 M & OpenMM 8.5.2 & 0.5 & 1000 & $4\times3$ & 400/500 & 100 ps, $4\times3$ & 50 ps, 2 \\
MACE-MH-1 (OMol; SPICE) & OpenMM 8.5.2 & 0.5 & 1000 & $4\times3$ & 400/500 & 100 ps, $4\times3$ & 50 ps, 2 \\
MACE-POLAR-1 S & OpenMM 8.5.2 & 0.5 & 1000 & $4\times3$ & 400/500 & -- & -- \\
MACE-POLAR-1 M & OpenMM 8.5.2 & 0.5 & 1000 & $4\times3$ & 400/500 & 100 ps, $4\times3$ & 50 ps, 2 \\
MACE-POLAR-1 L & OpenMM 8.5.2 & 0.5 & 1000 & $4\times3$ & 400/500 & 100 ps, $3\times3$ & -- \\
revPBE-D3OPT & OpenMM 8.5.2 & 0.5 & 1000 & $4\times3$ & 400/500 & 100 ps, $4\times3$ & 50 ps, 2 \\
OrbMol-v2 & OpenMM 8.5.2 & 0.5 & 1000 & $4\times3$ & 400/500 & 100 ps, $4\times3$ & 50 ps, 3 \\
OrbMol-v3 & OpenMM 8.5.2 & 0.5 & 1000 & $4\times3$ & 400/500 & 100 ps, 10 runs & 50 ps, 1 \\
UMA-S 1.1 & OpenMM 8.5.2 & 0.5 & 1000 & $4\times3$ & 400/500 & 100 ps, 1 run & 50 ps, 1 \\
UMA-S 1.2.1 & OpenMM 8.5.2 & 0.5 & 1000 & $4\times3$ & 200/500 & 100--200 ps, $4\times3$ & 50 ps, 3 \\
AIMNet2 & OpenMM 8.5.2 & 0.5 & 1000 & $4\times3$ & 400/500 & 100 ps, $4\times1$ & 50 ps, 1 \\
DPA4 Neo, Air & i-PI 3.3, DeePMD-kit 3.2 & 0.5 & 1000 & $4\times3$ & 200/200 & 100 ps, $4\times3$ & 50 ps, 3 \\
DPA4 Nano & i-PI 3.3, DeePMD-kit 3.2 & 0.5 & 1000 & $4\times1$ & 200/200 & -- & -- \\
SPLICE-L, SPLICE-C-L, SPLICE-C-S & SPLICE (JAX 0.10.2) & 0.5 & 1000 & $4\times3$ & 400/500 & 100 ps, $4\times3$ & 50 ps, 3 \\
SPLICE-OMol-7 & SPLICE (JAX 0.10.2) & 0.5 & 1000 & $4\times1$ & 400/500 & 100 ps, $4\times1$ & 50 ps, 1 \\
eSEN-OMol & SPLICE (JAX 0.10.2) & 0.5 & 1000 & $4\times1$ & 400/500 & 100 ps, $4\times1$ & 50 ps, 1 \\
\bottomrule
\end{tabular}

\end{table}

\begin{table}[htbp]
\centering
\caption{MLIP software, numerical precision and interaction range. Coupling: TS, openmm-torch TorchScript force;
ASE, openmm-ml's ASE interface (Python callback); i-PI, socket driver; native, direct call from the MD driver. $r_c\times L$: radial cutoff times number of
interaction (message-passing) layers. All models were evaluated on GPUs.}
\label{tab:si-mlip-software}
\footnotesize\renewcommand{\arraystretch}{1.15}
\setlength{\tabcolsep}{3pt}
\begin{tabular}{@{}L{2.6cm}L{2.9cm}L{1.35cm}L{1.22cm}L{1.35cm}L{1.75cm}L{3.1cm}@{}}
\toprule
Model & Library & PyTorch & Coupling & Precision & $r_c\times L$ (\AA) & Long-range treatment \\
\midrule
MACE-OFF23 S & mace-torch 0.3.16 & 2.5.1 & TS, ASE & fp32 & $4.5\times2$ & none \\
MACE-OFF23 M, L & mace-torch 0.3.16, cuEquivariance 0.10 & 2.5.1 & ASE & fp32 & $5.0\times2$ & none \\
MACE-OFF24 M & as above & 2.5.1 & ASE & fp32 & $6.0\times2$ & none \\
MACE-MP-0 M & as above & 2.5.1 & ASE & fp32 & $6.0\times2$ & none (D3 off) \\
MACE-MH-1 & as above & 2.5.1 & ASE & fp32 & $6.0\times2$ & none (ZBL repulsion) \\
MACE-POLAR-1 S/M/L & as above, graph\_longrange 0.4.0 & 2.5.1 & ASE & fp32 & $6.0\times1/2/3$ & learned Gaussian charges and dipoles; reciprocal-space sum, $|\mathbf k|\le1.85$~\AA$^{-1}$ \\
revPBE-D3OPT & as MACE-OFF23 M & 2.5.1 & ASE & fp32 & $6.5\times2$ & none (D3 in training labels) \\
OrbMol-v2 & orb-models 0.7.0 & 2.10--2.11 & ASE & fp32 & $6.0\times5$ & learned charges, PME Coulomb \\
OrbMol-v3 & orb-models 0.7.0 & 2.10--2.11 & ASE & fp32 & $6.0\times5$ & none (ZBL repulsion) \\
UMA-S 1.1, 1.2.1 & fairchem-core 2.21.0 & 2.8.0 & ASE & fp32 & $6.0\times4$ & none \\
AIMNet2 & aimnet 0.2.0 & 2.10.0 & ASE & fp32 & $5.0\times3$ & Coulomb (DSF, 15~\AA) and D3(BJ) (to 15~\AA) \\
DPA4 Nano/Neo/Air & DeePMD-kit 3.2.0 & 2.11.0 & i-PI & fp32 & $6.0\times2/2/3$ & none \\
SPLICE-L, -C-L & SPLICE (\texttt{mlip\_space} 8298a1e9), Equinox 0.13.8 & JAX 0.10.2 & native & fp32, TF32 linears & $6.0\times2$ & none \\
SPLICE-C-S & as above & JAX 0.10.2 & native & fp32, TF32 linears & $6.0\times2$ & none \\
SPLICE-OMol-7 & as above & JAX 0.10.2 & native & fp32, TF32 linears & $6.0\times3$ & none \\
eSEN-OMol & SPLICE eSEN port, as above & JAX 0.10.2 & native & fp32 & $6.0\times4$ & none \\
\bottomrule
\end{tabular}

\end{table}

\begin{table}[htbp]
\centering
\caption{MD5 checksums of the SPLICE and eSEN-OMol model and driver files used in the reported runs.
Driver checksums are abbreviated. All runs used the \texttt{mlip\_space} source at commit \texttt{8298a1e9};
MD5 checksums for the molecular barostat implementation are \texttt{barostat.py} 22187bed259390f2cd4f52fc66a2870f
and \texttt{molecules.py} 4301c3f4a45df7fa3943e58f3c3785cc.}
\label{tab:si-splice-ids}
\footnotesize\renewcommand{\arraystretch}{1.15}
\setlength{\tabcolsep}{3pt}
\begin{tabular}{@{}L{2.35cm}L{4.9cm}L{5.45cm}L{3.0cm}@{}}
\toprule
Model & Weights (MD5) & Architecture (MD5) & Driver (MD5 prefix) \\
\midrule
SPLICE-L & \path{cw128_tr512_L2_SPICE.eqx} (899c1421c772b968\allowbreak{}d478dffc6a005ca2) & \path{cw128_tr512_L2_SPICE_arch.yaml} (f7c7987a73a39570\allowbreak{}ab7f6ce639ab74c5) & \path{splice_water.py} (1262dfba) \\
SPLICE-C-L & \path{cw128_tr512_S2C.eqx} (2adcca4d40a8d20a\allowbreak{}4276347fd94340ee) & \path{cw128_tr512_S2C_arch.yaml} (fdb7f7f80e13735d\allowbreak{}7ccdb46613f17cec) & as above \\
SPLICE-C-S & \path{s2c_s_cw32_tr128_s64_S2C.eqx} (aefecd98e6776a0d\allowbreak{}afe811491da2fd1e) & \path{s2c_s_cw32_tr128_s64_S2C_arch.yaml} (f39037883f7d16d5\allowbreak{}84c82e4f2c342912) & as above \\
SPLICE-OMol-7 & \path{cw512_tr3072_head256_OMOL.eqx} (090b9e760059b865\allowbreak{}170a6783e0c2bf3d) & \path{cw512_tr3072_head256_OMOL_arch.yaml} (341446d25c778734\allowbreak{}81c01b32d1154362) & \path{splice_water.py} (3c05f8b7) \\
eSEN-OMol & Reference energies zeroed \path{esen_sm_omol.eqx} (c81c3b06d5e2d84b\allowbreak{}382c0a445f4dae01), converted from checkpoint \path{esen_sm_conserving_all.pt} (e6697a7a114c80d2\allowbreak{}809dc775ba587c33) & \path{esen_sm_omol_arch.yaml} (d0954a85c8b64f52\allowbreak{}88169ef17ac1ffad) & \path{splice_water_v2.py} (c1911a75) \\
\bottomrule
\end{tabular}

\smallskip
\begin{minipage}{\linewidth}\footnotesize
Driver checksums in full: 1262dfba30a804dbb3181535f301234e (SPLICE-L, -C-L and -C-S, all stages),
3c05f8b76b7784d06b5576af54246696 (SPLICE-OMol-7), c1911a75e1367119615761ee18dd1525 (eSEN-OMol). The two
\path{splice_water.py} versions differ only in the unit-cell record written to the $NVT$/$NVE$ \texttt{topology.pdb}.
\end{minipage}
\end{table}

\clearpage

\subsection{Trajectory selection and sampled states}
Time correlations use contiguous segments with consistent atom ordering
and uniform output intervals. Segments with invalid POLAR coordinates
are excluded. OFF24-M's ambient replica~0 is excluded from
viscosity because its saved coordinates and velocities do not correspond
to the same configurations. Its coordinate-based observables are retained.
MH-1 (SPICE) NPT replica~0 at 310~K is excluded from density and
expansivity; this exclusion does not apply to its separate NVT/NVE
trajectories. OrbMol-v2 corrected diffusion uses 3, 2, 2 and 1 replicas
at 277.15, 290, 298.15 and 310~K, respectively; ambient structure and
hydrogen-bond results use three. The ambient corrected diffusion uses
replicas 1 and 2, whose mean raw diffusion is 0.2150~\AA$^2$/ps;
it is not corrected from the three-replica mean of
0.2207~\AA$^2$/ps. Per-run exclusions identify the affected observables.

\textbf{Table~\ref{tab:si_states}} reports measured temperatures and densities
for the structural comparisons. OrbMol-v2 retains three 90~ps ambient
NVE segments at mean $T=298.50$~K and
$\rho=1.09239$~g\,cm$^{-3}$. eSEN's single ambient NVE segment retains 90~ps
at $T=300.34$~K and $\rho=1.14138$~g\,cm$^{-3}$.
SO3LR-Tauri-M likewise uses one 90~ps retained NVE segment,
at $T=301.42$~K and $\rho=0.98791$~g\,cm$^{-3}$. Fixed-volume NVE
temperatures and densities need not coincide exactly with the target
near-one-bar states, and their temperature series need not follow an
isobar.
{\small\setlength{\tabcolsep}{4pt}
\begin{longtable}{llrrrr}
\caption{Sampling of the near-ambient MB-pol, OrbMol-v2, eSEN, SO3LR-Tauri-M and AMOEBA14 trajectories. Times use each trajectory\textquotesingle s recorded clock; only elapsed intervals enter correlation functions. $\Delta t_s$ is the spacing of frames used for collective and dynamical analysis, distinct from the integration timestep and from structural subsampling. Each row uses 200 uniformly spaced structural frames in five blocks. Exact selections at other temperatures are in \texttt{analysis\_run\_selection.csv}; the numerical supplement also contains the per-run tables for the other models.}\label{tab:si_analysis_selection}\\
\toprule
Model & Replica & Window (ps) & $\Delta t_s$ (fs) & Frames & Ensemble\\
\midrule
\endfirsthead
\toprule
Model & Replica & Window (ps) & $\Delta t_s$ (fs) & Frames & Ensemble\\
\midrule
\endhead
MB-pol & 0 & 26.2--166.2 & 40 & 3501 & NVE\\
MB-pol & 1 & 26.2--166.2 & 40 & 3501 & NVE\\
MB-pol & 2 & 90.6--230.6 & 40 & 3501 & NVE\\
OrbMol-v2 & 0 & 10.0--100.0 & 20 & 4501 & NVE\\
OrbMol-v2 & 1 & 10.0--100.0 & 20 & 4501 & NVE\\
OrbMol-v2 & 2 & 10.0--100.0 & 20 & 4501 & NVE\\
AMOEBA14 & 0 & 10.0--100.0 & 20 & 4501 & NVE\\
AMOEBA14 & 1 & 10.0--100.0 & 20 & 4501 & NVE\\
AMOEBA14 & 2 & 10.0--100.0 & 20 & 4501 & NVE\\
eSEN & 0 & 10.0--100.0 & 20 & 4501 & NVE\\
SO3LR-Tauri-M & 0 & 10.0--100.0 & 20 & 4501 & NVE\\
\bottomrule
\end{longtable}
}

\subsection{AllScAIP energy conservation and potential modification}
\label{sec:si_allscaip_modification}
Short NVE tests of AllScAIP-OMol102M-md-cons\cite{s054} with
fairchem-core~2.21.0 identified two contributions to NVE energy drift.
A binary neighbor mask in a bond-orientational-order (BOO) input feature
produces abrupt energy changes when edges disappear, even when their
separate attention weights are already small. Local agreement between
forces and energy derivatives does not compensate these finite jumps.
The constructor also enables TensorFloat-32 (TF32) matrix arithmetic;
rounding periodic image offsets introduces additional numerical error.
Drift did not decrease systematically on reducing the timestep,
supporting causes beyond ordinary integration error.

Two interventions were examined. Disabling TF32 after model loading
restores IEEE single-precision (FP32) matrix arithmetic without changing
the mathematical potential. The settings are
\path{torch.set_float32_matmul_precision("highest")},
with \path{torch.backends.cuda.matmul.allow_tf32} and
\path{torch.backends.cudnn.allow_tf32} set to \texttt{False}.
Double precision is denoted FP64.
Separately, the BOO spherical-harmonic average becomes
\begin{equation}
\overline{Y}_{\ell m}=
\frac{\sum_j w(x_j)Y_{\ell m,j}}{\max(\sum_j w(x_j),1)},\qquad
w(x)=
\begin{cases}
1,&x\leq0.9,\\
\tfrac12[1+\cos(\pi(x-0.9)/0.1)],&0.9<x<1,\\
0,&x\geq1.
\end{cases}
\end{equation}
Here $x$ is the soft-kNN graph's dimensionless envelope coordinate,
not distance divided by a universal cutoff. This taper changes the
trained network's input features and hence the potential, despite
unchanged weights; in the tested 128-water configurations, the RMS
force change was approximately 1.4\% of the native force RMS.
The taper's continuous first derivative does not establish global
smoothness of the complete potential.

In a 128-water test at 0.5~fs, restoring IEEE FP32 reduced
drift from $+1.58$ to $+1.18$~meV/atom/ps over 6~ps after 2~ps burn-in.
With both interventions, 729-water NVE tests gave
$+0.011$, $+0.022$, $+0.013$ and $+0.017$~meV/atom/ps at
277.15, 290, 298.15 and 310~K. Each slope used a 20~ps observation
window after 4~ps settling and 2~ps burn-in. These short-window results
show improvement with residual drift, not long-time conservation.

\begin{figure}[p]\centering
\includegraphics[width=\linewidth,height=.625\textheight,keepaspectratio]{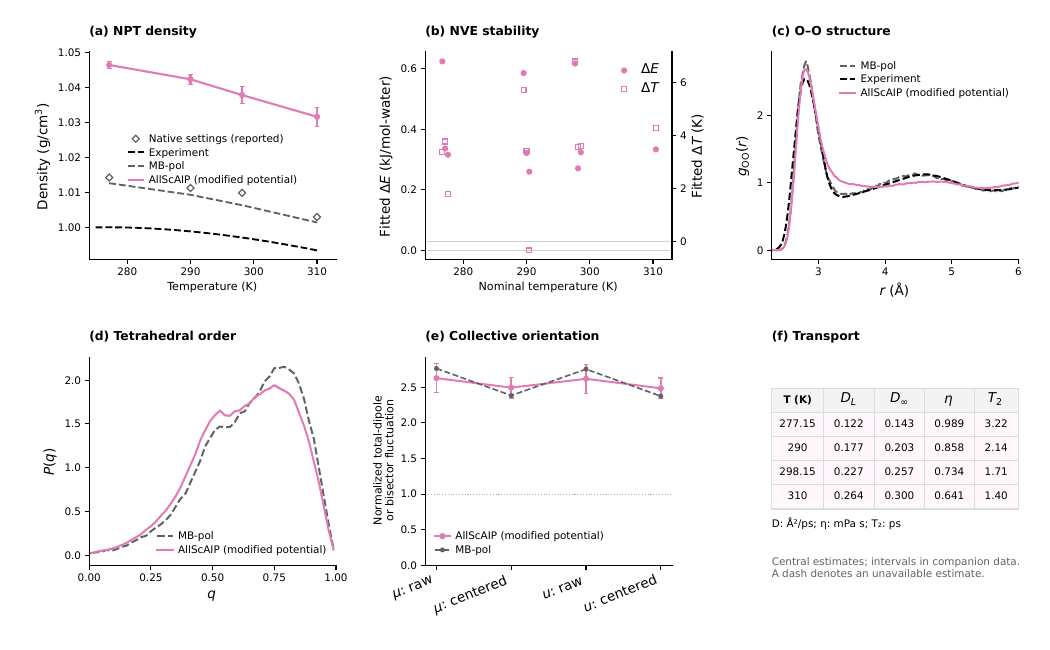}
\caption{AllScAIP bulk diagnostics for a modified potential using IEEE FP32 matrix multiplication
and a plateau BOO taper. (a) NPT density compared with experiment, classical MB-pol, and
reported native-setting aggregate means. The native-setting markers have no uncertainty estimate
and do not form a matched statistical comparison. (b) Fitted total-energy and temperature changes
over each retained NVE trajectory; filled circles use the left axis and open squares the right
axis. Small horizontal offsets separate replicas; these are finite-window changes, not drift
rates. (c,d) Ambient O--O RDF and tetrahedral-order distribution. Shading shows the reported
sampling uncertainty. (e) Raw and mean-centered normalized fluctuations using molecular dipoles
($\mu$) and unit molecular bisectors ($u$); the dotted line is unity. This common mapping does not
give a physical dielectric constant. (f) Transport estimates at nominal temperatures: finite-box
$D_L$, Yeh--Hummer-corrected $D_\infty$, viscosity $\eta$, and bisector reorientation time $T_2$.
Corrected diffusion uses matched diffusion and viscosity trajectories that pass the stated
validity checks; missing results are left blank. Full uncertainty intervals, measured
temperatures and retained-state details accompany the data. Residual energy drift limits
interpretation of these estimates. The modified bulk potential is distinct from the native
potential used for isolated-cluster energies; these results are not included in the main-text
model comparison.}
\label{fig:si_allscaip_modified_bulk}
\end{figure}

Longer 729-water trajectories with IEEE FP32 arithmetic and the BOO taper
retain fitted total-energy changes of 0.26--0.62~kJ/mol water and
temperature changes up to 6.8~K over the analyzed 90 or 190~ps windows
(\textbf{Figure~\ref{fig:si_allscaip_modified_bulk}(b)}). These are changes across each
retained window, not drift rates. They characterize the modified potential
and do not establish conservation for the native model.

Modified NPT calculations used 729 flexible waters, a 0.5~fs timestep,
1~bar, Nos\'e--Hoover temperature control (coupling
1~ps$^{-1}$), and Monte Carlo pressure moves: three 100~ps
continuations per temperature. The software environment was
PyTorch~2.8.0+cu128, OpenMM~8.5.2 and openmm-ml~1.7; the GPU
evaluated the model while OpenMM's Reference platform integrated
the dynamics, with \path{MLIP_ASAIP_FIX=ieee+plateau}.
\textbf{Table~\ref{tab:si_allscaip_density}} shows a 2.8--3.2\% density increase.
The modified mean at 298.15~K is $1.03773\pm0.00241$~g\,cm$^{-3}$ from
three replicas, consistent with direct mass/volume analysis. Native density comparators
are aggregate means; per-replica records and their uncertainty
definitions remain necessary for a statistical comparison.

The native evaluation's near-experimental density is therefore sensitive
to interventions targeting energy-conservation problems, raising concern
that numerical or sampling errors contributed to its apparent agreement.
Arithmetic and the potential changed together, so this comparison
neither assigns a unique cause nor establishes the unmodified potential's
equilibrium density. The modified calculations constitute a distinct
diagnostic comparison; improved conservation alone does not validate
their thermodynamics, transport or transferability.

\textbf{Figure~\ref{fig:si_allscaip_modified_bulk}} summarizes the modified-potential
density, structural, orientational and transport diagnostics. At 310~K,
replica~2 fails molecular-geometry validation and is excluded. Replica~0
lacks a validated retained kinetic temperature and does not contribute to
temperature-dependent equilibrium comparisons or the Yeh--Hummer correction.
Residual drift limits interpretation of the remaining trajectories.
The native isolated-cluster energies and these modified-potential bulk
results must therefore be considered separately.

\begin{table}[ht]
\centering
\small
\caption{Reported NPT water densities (g\,cm$^{-3}$) at 1~bar with native
AllScAIP evaluation settings and IEEE FP32 evaluation plus BOO tapering.
The latter changes the potential. Values summarize three replicas per
state; percentage changes are relative to native settings. Arithmetic,
potential and sampling contributions to the shift are not isolated.
Native-setting aggregates lack matched averaging-window and uncertainty
definitions. The modified potential's ambient sampling uncertainty is
reported in the text; no matched uncertainty is assigned to the density shift.}
\label{tab:si_allscaip_density}
\begin{tabular}{rrrr}
\toprule
$T$ (K) & Native settings & IEEE FP32 + BOO taper & Change (\%)\\
\midrule
277.15 & 1.0142 & 1.0463 & $+3.2$\\
290.00 & 1.0112 & 1.0422 & $+3.1$\\
298.15 & 1.0098 & 1.0377 & $+2.8$\\
310.00 & 1.0029 & 1.0315 & $+2.9$\\
\bottomrule
\end{tabular}

\end{table}

\subsection{Experimental and MB-pol references}
The RDF reference is Soper's 295~K EPSR curve, linearly interpolated
within its digitized support; extraction precision is not experimental
uncertainty.\cite{s055} MB-pol provides reference tetrahedral-order
and angular distributions, molecular reorientation and hydrogen-bond
correlations, calculated with the same definitions as the other models.
IAPWS-95 supplies density and thermodynamic
reference values; its ideal-gas-minus-liquid enthalpy is distinguished
from saturation latent heat.\cite{s056} MB-pol density,
compressibility and expansivity are calculated from the NPT simulations
described above. Its vaporization enthalpy is the published classical
value of 10.93~kcal/mol at 298~K/1~atm, for which no uncertainty was
reported.\cite{s057} The MB-pol NVE trajectories sampled every
40~fs provide raw diffusion, reorientation and hydrogen-bond references.
These analyzed records contain no saved velocities, so no viscosity or
viscosity-corrected diffusion is assigned to them.
Experimental diffusion uses
$D=1.635(T/215.05-1)^{2.063}$ in \AA$^2$/ps over 273.15--373.15~K;
out-of-domain states have no extrapolated experimental comparison.\cite{s058}
Experimental viscosity uses IAPWS-2008.\cite{s059}

{\small\setlength{\tabcolsep}{5pt}
\begin{longtable}{lrrrr}
\caption{Measured states used for the ambient structural comparisons. Temperature and density are means across trajectories; $n$ counts trajectories. NPT equilibrium densities are reported separately in \textbf{Table~\ref{tab:si_family_thermo}.}}\label{tab:si_states}\\
\toprule
Model & Ensemble & $n$ & $T$ (K) & $\rho$ (g\,cm$^{-3}$)\\
\midrule
\endfirsthead
\toprule
Model & Ensemble & $n$ & $T$ (K) & $\rho$ (g\,cm$^{-3}$)\\
\midrule
\endhead
MH-1 (OMol) & NVE & 3 & 297.85 & 1.0349\\
MH-1 (SPICE) & NVE & 3 & 297.58 & 1.0047\\
revPBE-D3OPT (MLIP) & NVE & 3 & 296.46 & 1.0053\\
OFF23-M & NVE & 3 & 298.34 & 1.1666\\
OFF23-L & NVE & 3 & 295.43 & 1.0998\\
OFF24-M & NVE & 3 & 298.73 & 1.0873\\
POLAR-M & NVE & 3 & 298.40 & 1.1094\\
POLAR-L & NVE & 3 & 295.99 & 1.0861\\
AIMNet2 & NVE & 1 & 299.18 & 0.5831\\
MP-0 & NVE & 3 & 298.90 & 0.9227\\
UMA 1.1 & NVE & 2 & 298.32 & 1.1107\\
UMA & NVE & 3 & 298.73 & 1.0867\\
OrbMol-v2 & NVE & 3 & 298.50 & 1.0924\\
OrbMol-v3 & NVE & 3 & 298.88 & 1.0932\\
DPA4 Air & NVE & 3 & 299.18 & 1.0630\\
DPA4 Neo & NVE & 3 & 299.35 & 1.0362\\
DPA4 Nano & NVT & 1 & 298.27 & 0.7693\\
eSEN & NVE & 1 & 300.34 & 1.1414\\
SPLICE-C-L & NVE & 3 & 296.46 & 1.0434\\
SPLICE-C-S & NVE & 3 & 297.75 & 1.0900\\
SPLICE-L & NVE & 3 & 297.58 & 1.0003\\
SPLICE-OMol-7 & NVE & 1 & 297.78 & 1.0567\\
TIP3P & NVE & 1 & 298.60 & 0.9888\\
SPC/E & NVE & 1 & 297.95 & 1.0151\\
SPC/Fw & NVE & 1 & 298.95 & 1.0040\\
TIP3P/Fw & NVE & 1 & 294.78 & 1.0276\\
OPC & NVE & 1 & 296.41 & 0.9795\\
OPC3 & NVE & 1 & 302.90 & 0.9832\\
TIP4P-Ew & NVE & 1 & 300.45 & 1.0050\\
TIP4P/2005f (harmonic) & NVE & 1 & 297.53 & 0.9883\\
MB-pol & NVE & 3 & 296.88 & 0.9972\\
AMOEBA14 & NVE & 3 & 296.83 & 0.9954\\
SO3LR-Tauri-M & NVE & 1 & 301.42 & 0.9879\\
\bottomrule
\end{longtable}
}

\section{Comparisons within model families and full structural distributions}
\label{sec:si_families}
\textbf{Tables~\ref{tab:si_family_thermo} and~\ref{tab:si_family_dynamics}}
compare models near ambient temperature at the measured states listed
in \textbf{Table~\ref{tab:si_states}.} Temperature-dependent values and uncertainties
are provided in the supplementary data. DPA4 Nano's single NPT trajectory
shows a large density deficit, but slow volume fluctuations limit the
interpretation of its compressibility. UMA~1.1 and 1.2.1 differ in
preparation and sampled density, so their comparison does not isolate
the effect of changing the model version.

The SPLICE family illustrates why a single bulk property is insufficient.
L gives nearly experimental density but faster diffusion and low collective
dipole fluctuations. C-S is more overdense but avoids the strong collective
cancellation of L/C-L; OMol-7 has low tetrahedral order and rapid diffusion.
OMol-7 has only one trajectory per state. These contrasts are
consistent with differing interaction-error balances, without establishing
a unique mapping from cluster errors to liquid observables.

\begin{figure}[p]\centering
\includegraphics[width=\linewidth,height=.745\textheight,keepaspectratio]{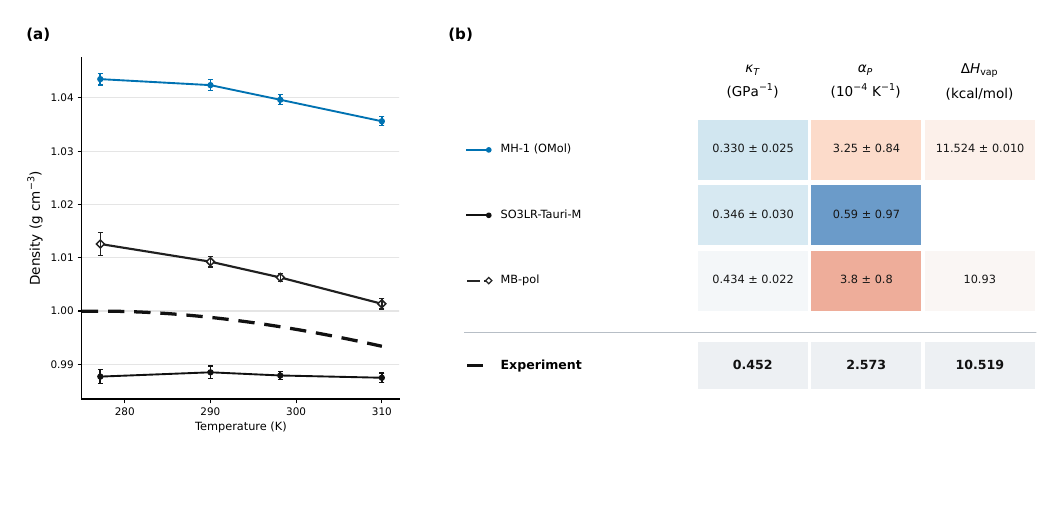}
\caption{SO3LR-Tauri-M thermodynamics. Mass density at 1~bar and near-ambient isothermal
compressibility and thermal expansivity, compared with MH-1/OMol, MB-pol, and experiment.
SO3LR results use one NPT trajectory at each temperature; uncertainty estimates describe
within-trajectory sampling and the stated finite-difference analysis. No matched gas-phase
monomer energy is available for a vaporization-enthalpy estimate. The weak temperature
dependence of density should not be interpreted as accurate thermal expansivity.}
\label{fig:si_so3lr_thermo}
\end{figure}

\begin{figure}[p]\centering
\includegraphics[width=\linewidth,height=.745\textheight,keepaspectratio]{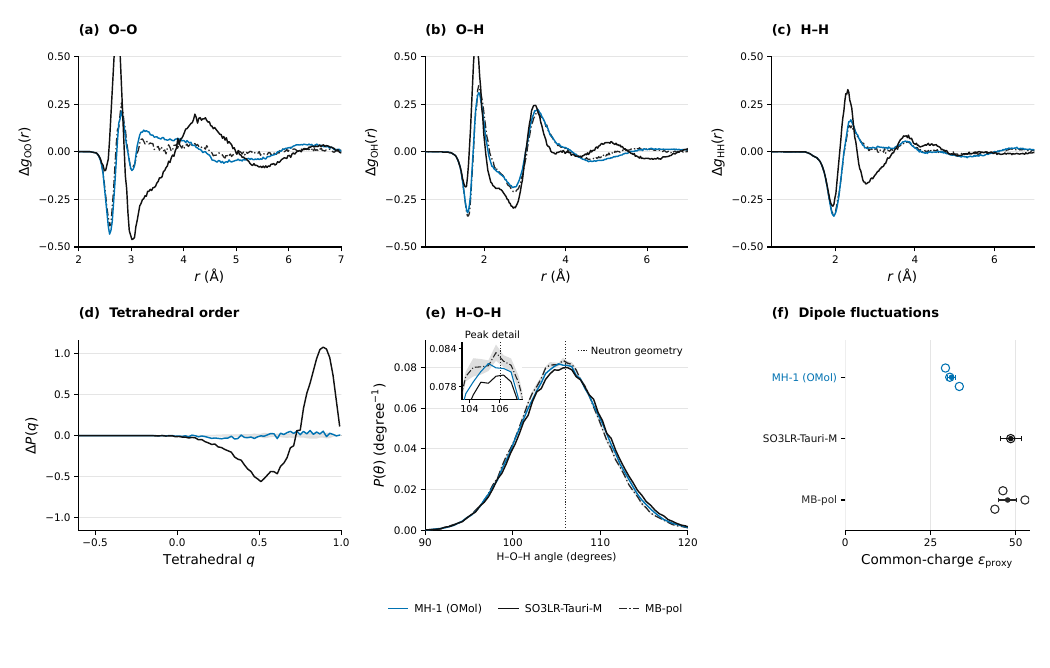}
\caption{SO3LR-Tauri-M water structure and collective dipole fluctuations. The RDF panels show
deviations from experiment, and tetrahedral order is shown relative to MB-pol. Intramolecular
angle distributions and the common-charge dipole-fluctuation proxy follow the definitions in
the main text. SO3LR uses one 100~ps NVE trajectory with 90~ps retained, saved every 5~fs,
at a mean temperature of 301.42~K. The proxy's sampling uncertainty does not capture all
finite-time effects: its variation between half-windows exceeds the block sampling error.
The common-charge proxy is not a physical dielectric constant, and no independent-replica
convergence is established here.}
\label{fig:si_so3lr_structure}
\end{figure}

\begin{figure}[p]\centering
\includegraphics[width=\linewidth,height=.745\textheight,keepaspectratio]{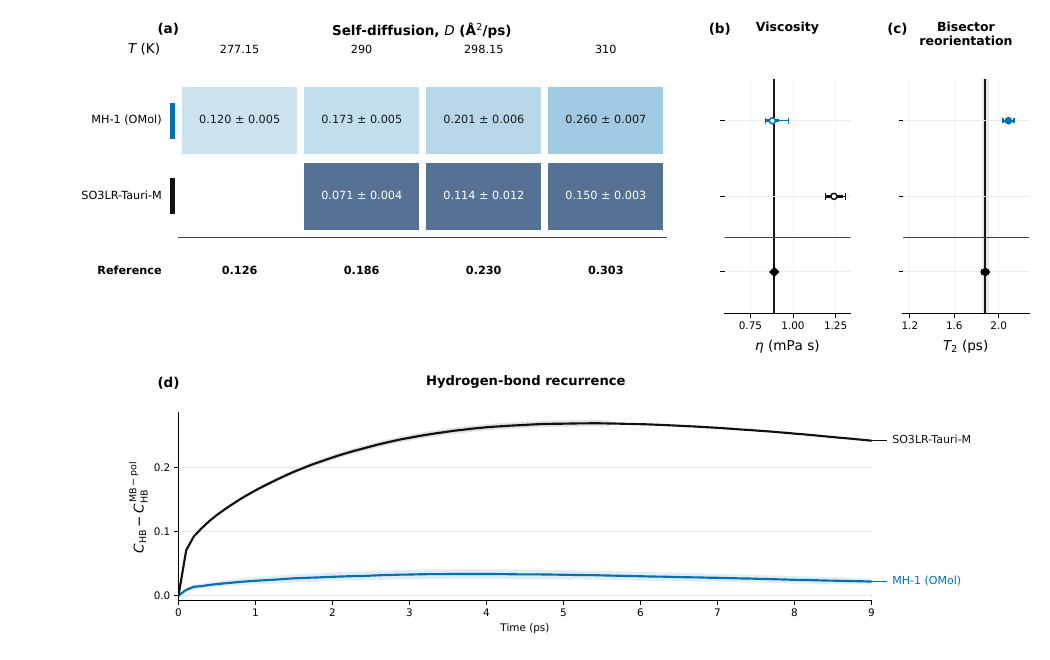}
\caption{SO3LR-Tauri-M transport and hydrogen-bond recurrence. Diffusion includes the matched
model-specific Yeh--Hummer correction; viscosity includes the stated sampling and finite-wavevector
sensitivity allowances. Table columns identify nominal temperatures, while comparisons with
experiment use measured temperatures. One 90~ps retained NVE trajectory is used at each state.
Diffusion at 277.15~K is omitted because the trajectory does not satisfy the adopted diffusive-regime
criterion. The ambient full-curve bisector fit gives a decay time of 5.37~ps, but a reliable
block-fit uncertainty is unavailable, so the uncertainty-bearing scalar comparison is left blank.
Hydrogen-bond recurrence is shown relative to MB-pol; its long-time decay is not fully resolved,
and no converged exchange lifetime is inferred. Shading is drawn only where the required
uncertainty estimates are available.}
\label{fig:si_so3lr_dynamics}
\end{figure}

\begin{figure}[p]\centering
\includegraphics[width=\linewidth,height=.745\textheight,keepaspectratio]{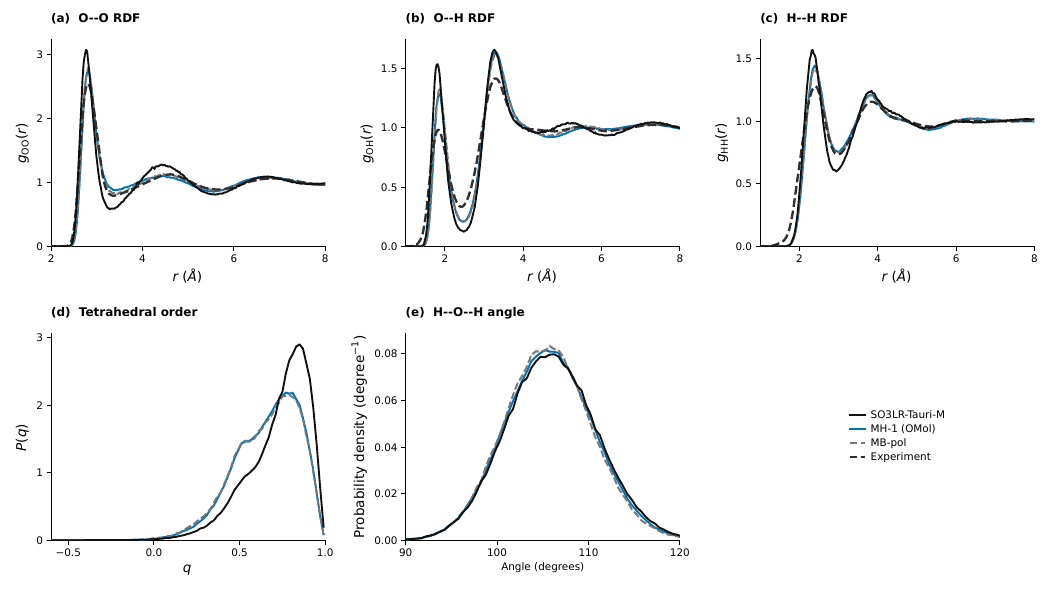}
\caption{Absolute SO3LR-Tauri-M structural distributions. O--O, intermolecular O--H and H--H
RDFs, tetrahedral order, and intramolecular H--O--H angles for the same ambient NVE state used
in \textbf{Figure~\ref{fig:si_so3lr_structure}.} MH-1/OMol and MB-pol provide model comparisons;
experimental curves are shown for the RDFs. Shading denotes available sampling uncertainties.
The plotted coordinate ranges focus on the populated distributions; the supplied numerical
tables retain their full evaluated ranges.}
\label{fig:si_so3lr_absolute_structure}
\end{figure}

SO3LR-Tauri-M gives a slightly low ambient density and a nearly flat
density--temperature relation. Its compressibility is below experiment,
while its expansivity has an uncertainty comparable to the estimate
(\textbf{Figure~\ref{fig:si_so3lr_thermo}}). Its oxygen network has greater
tetrahedral order than MB-pol, with slower diffusion and higher
viscosity than experiment at the sampled near-ambient state
(\textbf{Figs.~\ref{fig:si_so3lr_structure}--\ref{fig:si_so3lr_absolute_structure}}).
These comparisons use one trajectory per state; their sampling and
fit limitations are specified below. No matched monomer energy or
cluster-isomer calculation is available for SO3LR.
\clearpage
{\small\setlength{\tabcolsep}{5pt}
\begin{longtable}{lrrrr}
\caption{Thermodynamic properties near ambient temperature. Units: density g\,cm$^{-3}$, compressibility GPa$^{-1}$, expansivity $10^{-4}$ K$^{-1}$, vaporization enthalpy kcal/mol. Uncertainties and temperature series are provided in the numerical supplement. OrbMol-v2 compressibility remains qualified because temporal continuity across restarts is not fully established; its uncertainty allowance combines sampling and retained-window sensitivity. MB-pol density, compressibility and expansivity use NPT simulations at 1 atm; its vaporization enthalpy uses the published estimate. eSEN vaporization enthalpy uses NVE liquid energies at 300.34 K; its components and uncertainty are given in \textbf{Table~\ref{tab:si_esen_hvap_nve}.} A dash denotes an unavailable result.}\label{tab:si_family_thermo}\\
\toprule
Model & $\rho_{\rm NPT}$ & $\kappa_T$ & $10^4\alpha_p$ & $\Delta H_{\rm vap}$\\
\midrule
\endfirsthead
\toprule
Model & $\rho_{\rm NPT}$ & $\kappa_T$ & $10^4\alpha_p$ & $\Delta H_{\rm vap}$\\
\midrule
\endhead
MH-1 (OMol) & 1.040 & 0.330 & 3.248 & 11.524\\
MH-1 (SPICE) & 1.004 & 0.449 & 3.925 & 10.802\\
revPBE-D3OPT (MLIP) & 1.009 & 0.329 & 3.314 & 21.535\\
OFF23-M & 1.187 & -- & -- & --\\
OFF23-L & 1.097 & -- & -- & --\\
OFF24-M & 1.076 & 0.426 & 9.261 & 11.257\\
POLAR-M & 1.098 & 0.346 & 7.700 & 11.486\\
POLAR-L & 1.089 & -- & -- & --\\
AIMNet2 & -- & -- & -- & --\\
MP-0 & 0.919 & -- & -- & --\\
UMA 1.1 & 1.103 & 0.332 & 7.177 & --\\
UMA & 1.091 & 0.290 & 5.962 & 11.572\\
OrbMol-v2 & 1.090 & 0.331 & 5.280 & 11.528\\
OrbMol-v3 & 1.093 & -- & -- & --\\
DPA4 Air & 1.063 & 0.395 & 2.084 & 11.686\\
DPA4 Neo & 1.036 & 0.410 & 4.625 & --\\
DPA4 Nano & 0.769 & 1.293 & 9.732 & --\\
eSEN & 1.141 & 0.295 & 7.680 & 11.723\\
SPLICE-C-L & 1.043 & 0.405 & 6.106 & 11.015\\
SPLICE-C-S & 1.090 & 0.377 & 8.398 & 11.260\\
SPLICE-L & 1.000 & 0.626 & 4.407 & 10.774\\
SPLICE-OMol-7 & 1.057 & 0.100 & 1.878 & 11.368\\
TIP3P & 0.985 & -- & 8.053 & --\\
SPC/E & 0.998 & -- & 5.191 & --\\
SPC/Fw & 1.010 & 0.459 & 4.662 & --\\
TIP3P/Fw & 1.030 & 0.460 & 6.872 & --\\
OPC & 0.996 & -- & 2.393 & --\\
OPC3 & 0.996 & -- & 3.468 & --\\
TIP4P-Ew & 0.994 & -- & 3.420 & --\\
TIP4P/2005f (harmonic) & 0.995 & 0.499 & 2.321 & --\\
MB-pol & 1.006 & 0.434 & 3.826 & 10.930\\
AMOEBA14 & 0.999 & 0.454 & 1.800 & --\\
SO3LR-Tauri-M & 0.988 & 0.346 & 0.585 & --\\
\bottomrule
\end{longtable}
}

\clearpage
{\small\setlength{\tabcolsep}{5pt}
\begin{longtable}{lrrrrrr}
\caption{Structure and transport at the ambient states in \textbf{Table~\ref{tab:si_states}.} Units: diffusion \AA$^2$/ps, viscosity mPa s, reorientation ps. $D_L$ is finite-box diffusion; $D_\infty$ includes the model-specific Yeh--Hummer correction. eSEN transport uses validated NVE trajectories. Finite-box and corrected diffusion are distinguished; unavailable quantities are shown as dashes. Other transport entries use NVE. OrbMol-v2 raw and corrected diffusion use the same two replicas, while its other ambient properties use three replicas. MB-pol trajectories supply raw diffusion and reorientation but not viscosity or corrected diffusion. A dash denotes an unavailable result. Error and sensitivity definitions are supplied in the numerical data.}\label{tab:si_family_dynamics}\\
\toprule
Model & $\langle q\rangle$ & $\epsilon_{\rm proxy}$ & $D_L$ & $D_\infty$ & $\eta$ & $T_2$\\
\midrule
\endfirsthead
\toprule
Model & $\langle q\rangle$ & $\epsilon_{\rm proxy}$ & $D_L$ & $D_\infty$ & $\eta$ & $T_2$\\
\midrule
\endhead
MH-1 (OMol) & 0.660 & 31.15 & 0.178 & 0.201 & 0.878 & 2.087\\
MH-1 (SPICE) & 0.654 & 27.05 & 0.215 & 0.240 & 0.790 & 1.868\\
revPBE-D3OPT (MLIP) & 0.654 & 53.97 & 0.225 & 0.253 & 0.703 & 1.856\\
OFF23-M & 0.586 & -- & 0.179 & -- & -- & 1.362\\
OFF23-L & 0.601 & -- & 0.222 & -- & -- & 1.343\\
OFF24-M & 0.619 & 5.51 & 0.189 & 0.211 & 0.909 & 1.698\\
POLAR-M & 0.617 & 39.42 & 0.206 & 0.229 & 0.882 & 1.536\\
POLAR-L & 0.615 & -- & 0.221 & -- & -- & 1.498\\
AIMNet2 & 0.429 & -- & 0.391 & -- & -- & 2.175\\
MP-0 & 0.869 & -- & -- & -- & -- & --\\
UMA 1.1 & 0.605 & 4.72 & 0.229 & 0.256 & 0.759 & 1.363\\
UMA & 0.617 & 9.92 & 0.239 & 0.267 & 0.735 & 1.435\\
OrbMol-v2 & 0.619 & 59.09 & 0.215 & 0.242 & 0.777 & 1.484\\
OrbMol-v3 & 0.615 & -- & 0.226 & -- & 0.748 & 1.371\\
DPA4 Air & 0.638 & 10.34 & 0.224 & 0.249 & 0.808 & 1.739\\
DPA4 Neo & 0.630 & 8.64 & 0.252 & 0.281 & 0.696 & 1.426\\
DPA4 Nano & 0.624 & 22.23 & -- & -- & -- & --\\
eSEN & 0.595 & 13.00 & 0.224 & 0.249 & 0.812 & 1.268\\
SPLICE-C-L & 0.656 & 6.00 & 0.179 & 0.202 & 0.878 & 2.111\\
SPLICE-C-S & 0.617 & 55.71 & 0.227 & 0.254 & 0.782 & 1.487\\
SPLICE-L & 0.637 & 5.53 & 0.247 & 0.277 & 0.681 & 1.636\\
SPLICE-OMol-7 & 0.580 & 12.46 & 0.296 & 0.327 & 0.647 & 1.115\\
TIP3P & 0.563 & 87.38 & 0.571 & 0.636 & 0.303 & 0.866\\
SPC/E & 0.631 & 64.27 & 0.256 & 0.286 & 0.656 & 1.882\\
SPC/Fw & 0.639 & 80.07 & 0.251 & 0.281 & 0.657 & 2.070\\
TIP3P/Fw & 0.586 & 156.93 & 0.360 & 0.399 & 0.513 & 1.392\\
OPC & 0.664 & 56.71 & 0.215 & 0.243 & 0.721 & 2.280\\
OPC3 & 0.634 & 64.54 & 0.248 & 0.278 & 0.669 & 2.073\\
TIP4P-Ew & 0.653 & 63.70 & 0.268 & 0.300 & 0.629 & 1.887\\
TIP4P/2005f (harmonic) & 0.664 & 60.86 & 0.246 & 0.276 & 0.661 & 1.989\\
MB-pol & 0.655 & 47.59 & 0.215 & -- & -- & 1.878\\
AMOEBA14 & 0.678 & 36.99 & 0.199 & 0.224 & 0.799 & 2.333\\
SO3LR-Tauri-M & 0.726 & 48.50 & 0.097 & 0.114 & 1.240 & --\\
\bottomrule
\end{longtable}
}

\begin{table}[ht]
\centering\small
\caption{eSEN NVE transport. $D_L$ denotes finite-box diffusion from the cohort used for the model-specific Yeh--Hummer correction, $D_\infty$, using matched viscosity. A dash denotes an unavailable estimate. Sampling and fit-sensitivity intervals are supplied in the accompanying data tables.}
\label{tab:si_esen_nve}
\begin{tabular}{rrrrr}
\toprule
Nominal $T$ (K) & Measured $T$ (K) & $D_L$ (\AA$^2$/ps) & $D_\infty$ (\AA$^2$/ps) & $\eta$ (mPa s)\\
\midrule
277.150 & 276.161 & 0.121 & 0.139 & 1.092\\
290.000 & 290.144 & 0.162 & 0.183 & 0.949\\
298.150 & 300.344 & 0.224 & 0.249 & 0.812\\
310.000 & 306.743 & 0.247 & 0.277 & 0.724\\
\bottomrule
\end{tabular}

\end{table}

\begin{figure}[p]\centering
\includegraphics[width=\linewidth,height=.745\textheight,keepaspectratio]{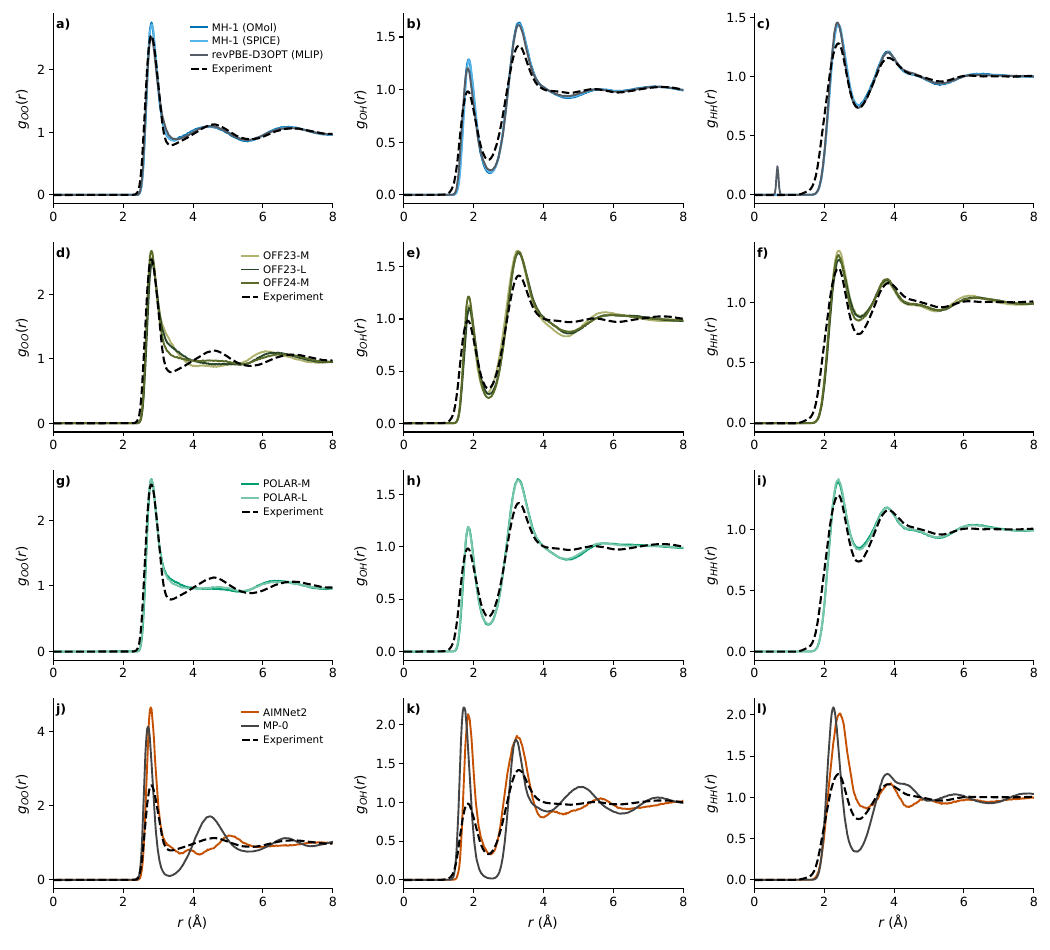}
\caption{Absolute RDFs for the MH-1, revPBE-D3OPT, OFF, POLAR,
AIMNet2 and MP-0 models. Rows group related models; columns show O--O,
intermolecular O--H and intermolecular H--H distributions. Dashed black
curves show the 295~K experimental EPSR reference. Each axis retains the
complete plotted curve range, so scales may differ by row. Measured
temperatures, densities and trajectory ensembles are listed in
\textbf{Table~\ref{tab:si_states}.}}
\label{fig:si_rdf1}
\end{figure}

\begin{figure}[p]\centering
\includegraphics[width=\linewidth,height=.745\textheight,keepaspectratio]{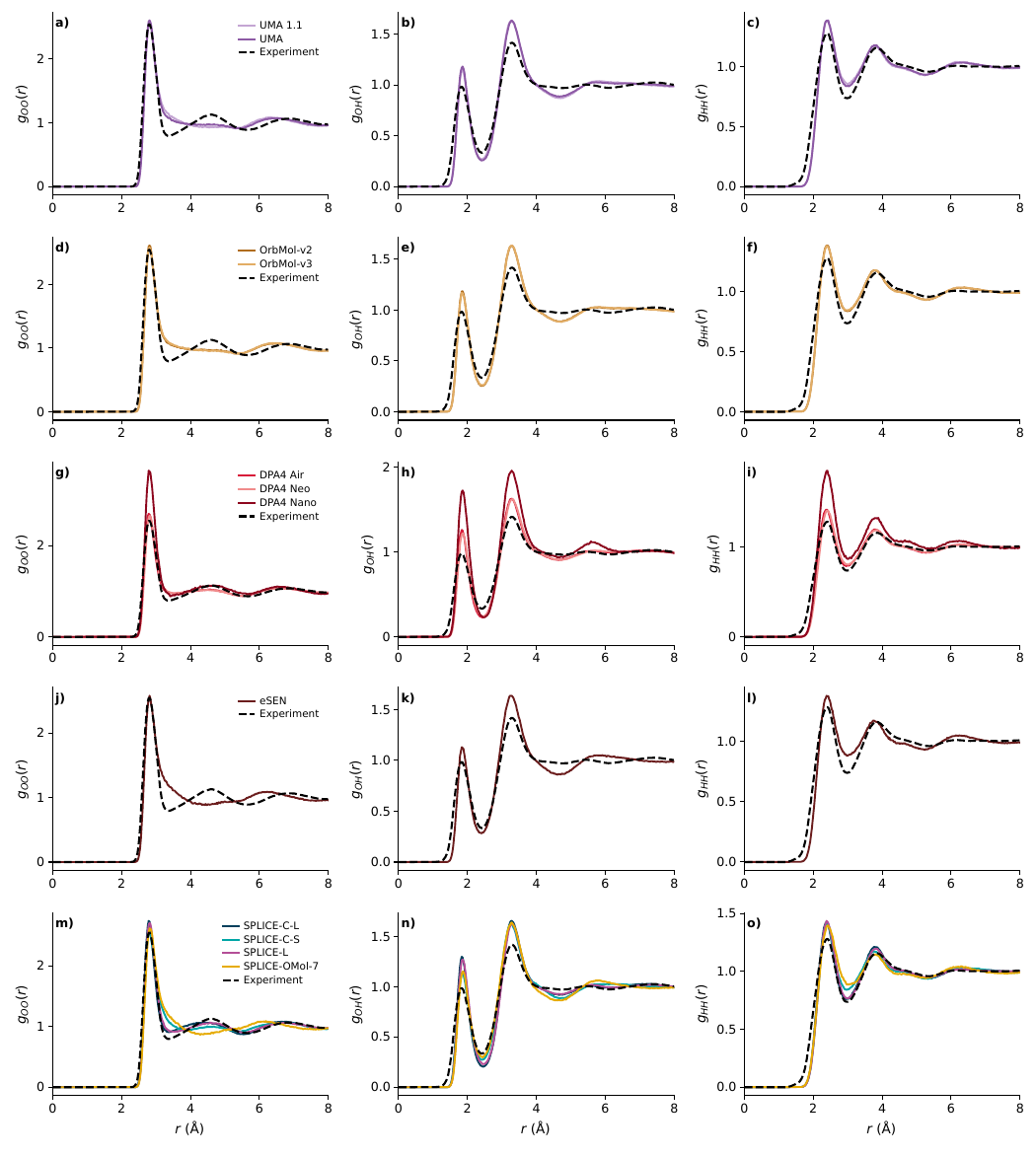}
\caption{Absolute RDFs for UMA, OrbMol, DPA4, eSEN and SPLICE, using
the pair definitions and experimental reference of \textbf{Figure~\ref{fig:si_rdf1}.}
UMA denotes version~1.2.1; version~1.1 is labeled explicitly. OrbMol-v2
is the long-range model, while OrbMol-v3 is the conservative checkpoint
specified in Section~\ref{sec:si_protocols}. DPA4 Nano uses an
NVT trajectory; the other curves, including eSEN, use NVE trajectories. Measured
states and accepted replica counts are given in \textbf{Table~\ref{tab:si_states}.}}
\label{fig:si_rdf2}
\end{figure}

\begin{figure}[p]\centering
\includegraphics[width=\linewidth,height=.745\textheight,keepaspectratio]{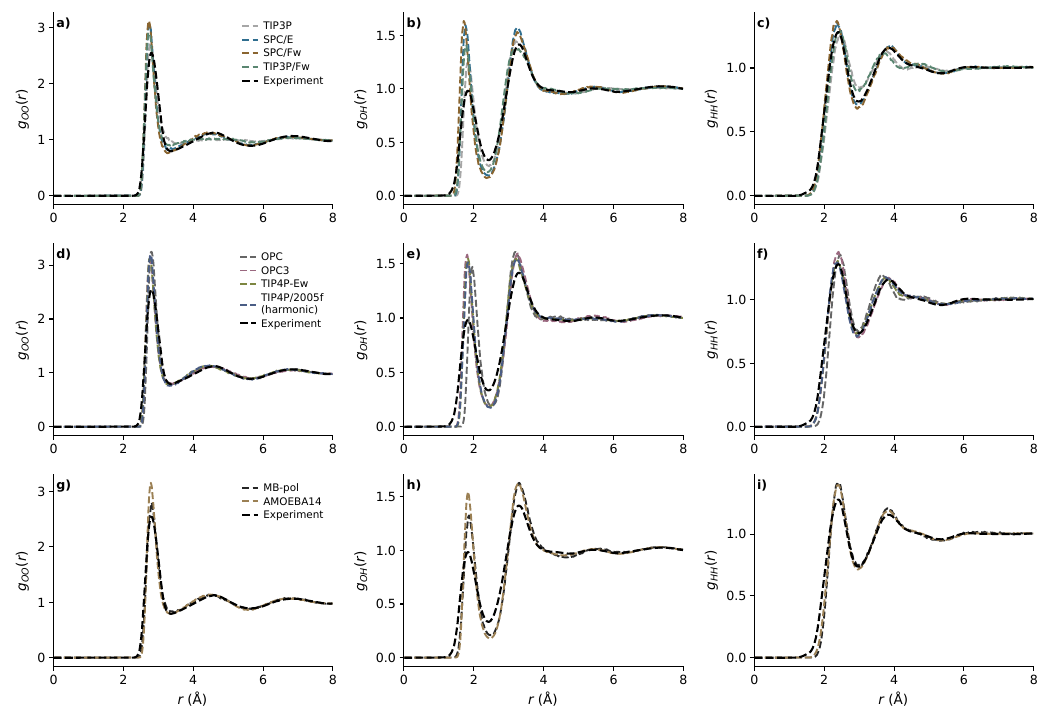}
\caption{Absolute RDFs for the empirical water potentials and classical
MB-pol. TIP3P, SPC/E, SPC/Fw, TIP3P/Fw, OPC, OPC3, TIP4P-Ew and
the harmonic-bond TIP4P/2005f variant each use one NVE trajectory per state; AMOEBA14 and MB-pol
use three. The MB-pol reference retains 140~ps per replica at a mean
measured temperature of 296.9~K and density of 0.9972~g\,cm$^{-3}$.
All distributions use physical oxygen/hydrogen atoms and the same
intermolecular pair exclusions, including for models with virtual sites.}
\label{fig:si_rdf3}
\end{figure}

\begin{figure}[p]\centering
\includegraphics[width=\linewidth,height=.745\textheight,keepaspectratio]{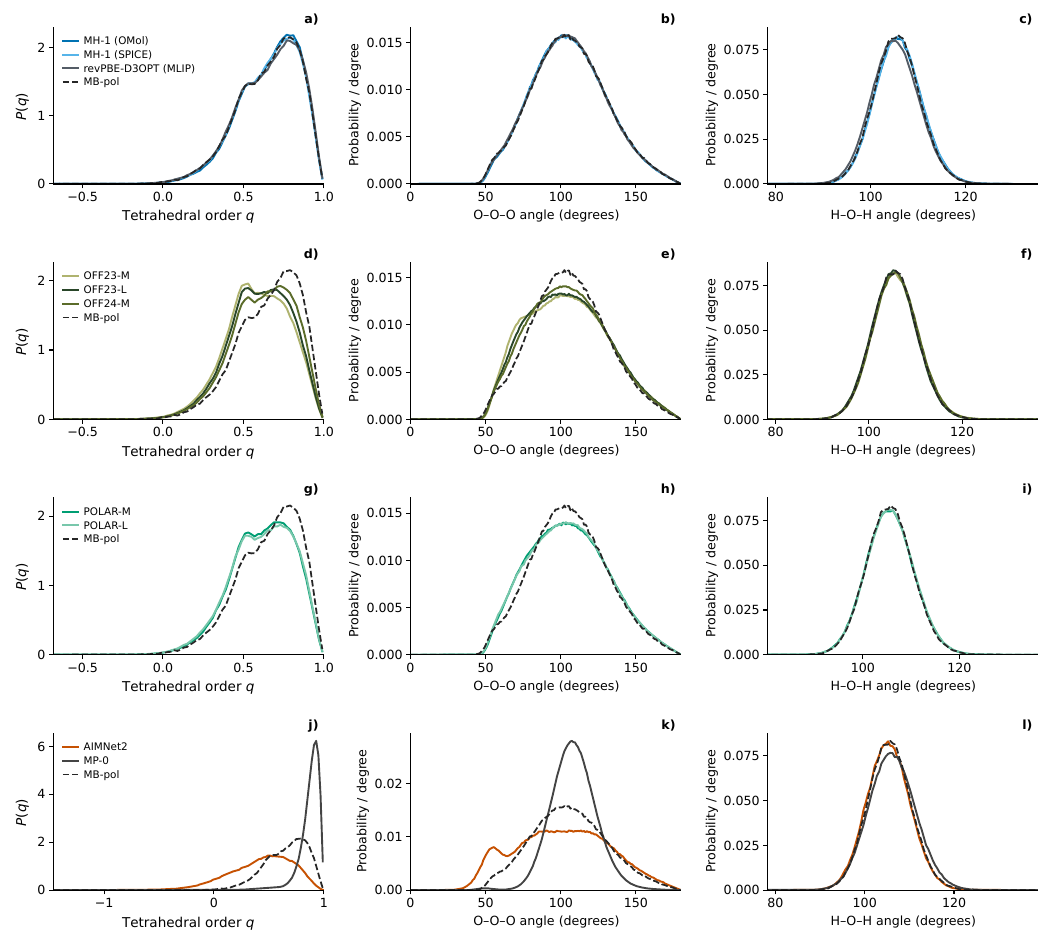}
\caption{Absolute tetrahedral-order, O--O--O angle and intramolecular
H--O--H angle distributions for MH-1, revPBE-D3OPT, OFF, POLAR,
AIMNet2 and MP-0. The dashed MB-pol curves provide a common comparison.
Axis ranges include the occupied histogram support and may differ
between rows. State points are specified in \textbf{Table~\ref{tab:si_states}.}
All curves use NVE configurations with classical nuclei.}
\label{fig:si_full_angular_1}
\end{figure}

\begin{figure}[p]\centering
\includegraphics[width=\linewidth,height=.745\textheight,keepaspectratio]{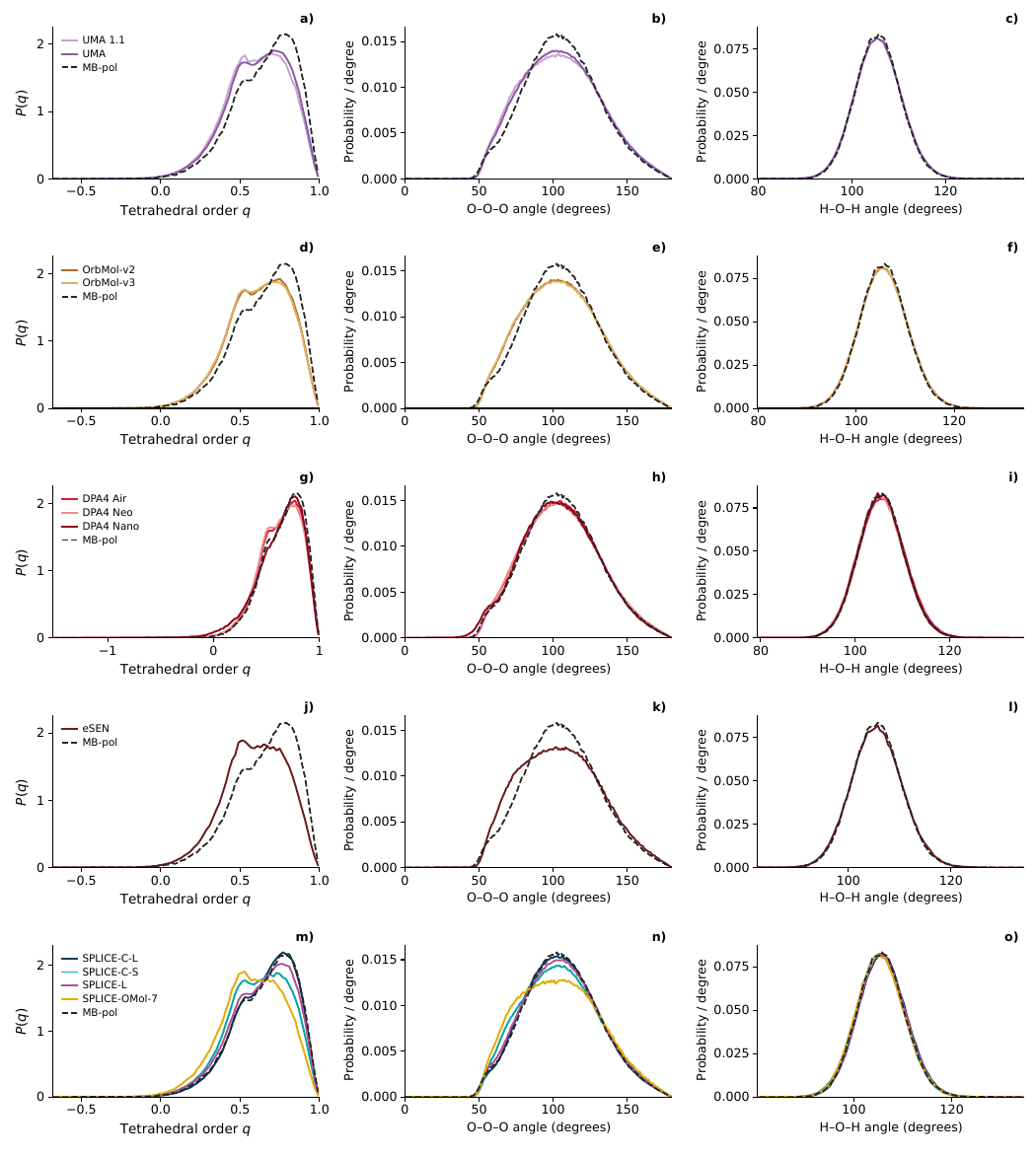}
\caption{Absolute tetrahedral-order, O--O--O angle and intramolecular
H--O--H angle distributions for UMA, OrbMol, DPA4, eSEN and SPLICE,
using the definitions and MB-pol comparison of
\textbf{Figure~\ref{fig:si_full_angular_1}.} DPA4 Nano uses NVT
configurations; the other curves, including eSEN, use NVE configurations. State points
are specified in \textbf{Table~\ref{tab:si_states}.}}
\label{fig:si_full_angular_2}
\end{figure}

\begin{figure}[p]\centering
\includegraphics[width=\linewidth,height=.745\textheight,keepaspectratio]{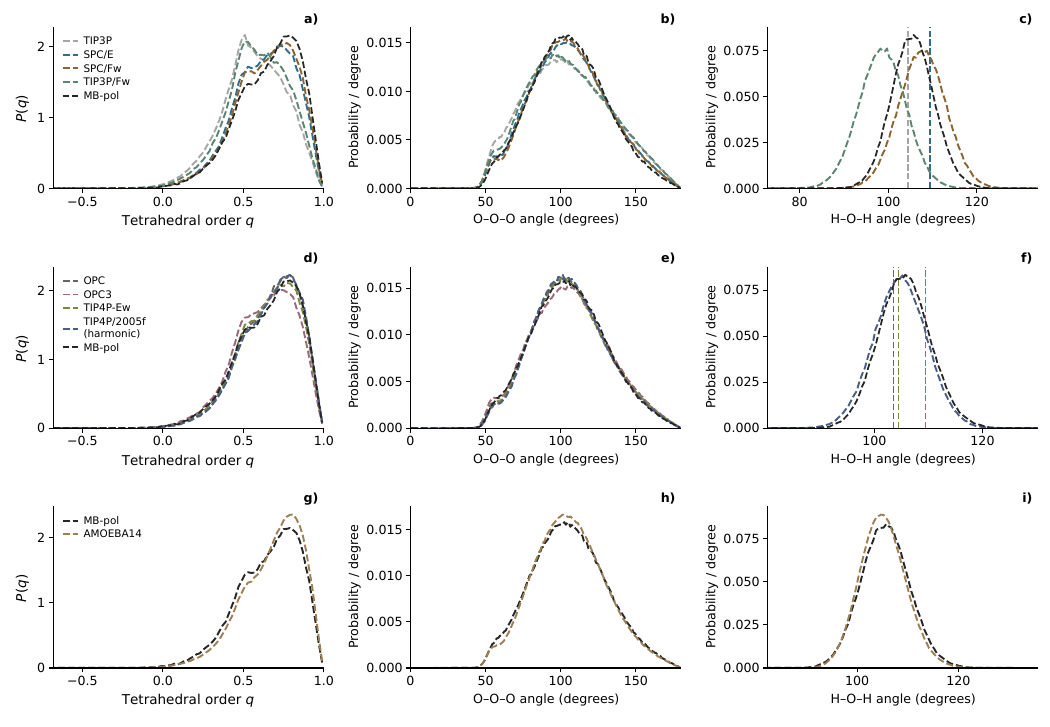}
\caption{Absolute tetrahedral-order, O--O--O angle and intramolecular
H--O--H angle distributions for empirical water potentials and classical
MB-pol. Dashed curves denote reference potentials. Rigid models'
H--O--H angles are represented by vertical markers at the fixed angle;
marker heights do not represent probability-density values. Axis ranges
include the occupied histogram support and may differ between rows.
All curves use NVE configurations at the states in
\textbf{Table~\ref{tab:si_states}.}}
\label{fig:si_full_angular_3}
\end{figure}

\textbf{Figures~\ref{fig:si_rdf1}--\ref{fig:si_rdf3}} show absolute RDFs,
including models omitted or clipped in the main deviation plots. O--H
and H--H retain the intermolecular pair exclusions. Molecular membership
uses the recorded OHH topology, not nearest-oxygen reassignment. Each
frame is normalized by its eligible pair count, shell volume and cell
volume. Radial bins are 0.025~\AA{} out to 8~\AA{} or half the shortest
cell length. Up to 200 uniformly spaced frames/run and five contiguous
blocks are used for structural analysis, including MB-pol, OrbMol-v2
and eSEN. Replica histograms receive equal weight.
The $q$, H--O--H and O--O--O bins are respectively 0.02 on $[-3,1]$,
$0.5^\circ$ and $1^\circ$. O--O--O includes all six angles among the four
nearest oxygen neighbors, without a radial cutoff or division by
$\sin\theta$. Rigid bond angles are not represented as continuous
distributions.
\textbf{Figures~\ref{fig:si_full_angular_1}--\ref{fig:si_full_angular_3}} give
the absolute $q$, O--O--O and H--O--H distributions, with the same
MB-pol reference used in the main comparison. DPA4 Nano uses NVT
structural data; eSEN uses NVE.

\section{Collective orientational correlations and sampling}
\label{sec:si_collective}
The common-charge fluctuation proxy is defined in Methods. To separate
molecular self and intermolecular cross contributions, we use
\begin{equation}
S=\sum_i\langle|\boldsymbol\mu_i|^2\rangle,\quad
X=\sum_{i\ne j}\langle\boldsymbol\mu_i\cdot\boldsymbol\mu_j\rangle,
\qquad R_0=1+X/S,\qquad
R_c=R_0-|\langle\mathbf M\rangle|^2/S .
\end{equation}
Here $R_0$ uses the uncentered total-dipole second moment and $R_c$
subtracts the mean total dipole. Both denominators use the same molecular
self contribution. For unit geometric
bisectors that denominator is exactly $N$. The same charges are applied
to physical O/H atoms in TIP3P, OPC, MB-pol and AMOEBA14; native virtual
sites and induced dipoles are excluded from this geometric comparison.

\begin{figure}[p]\centering
\includegraphics[width=\linewidth,height=.745\textheight,keepaspectratio]{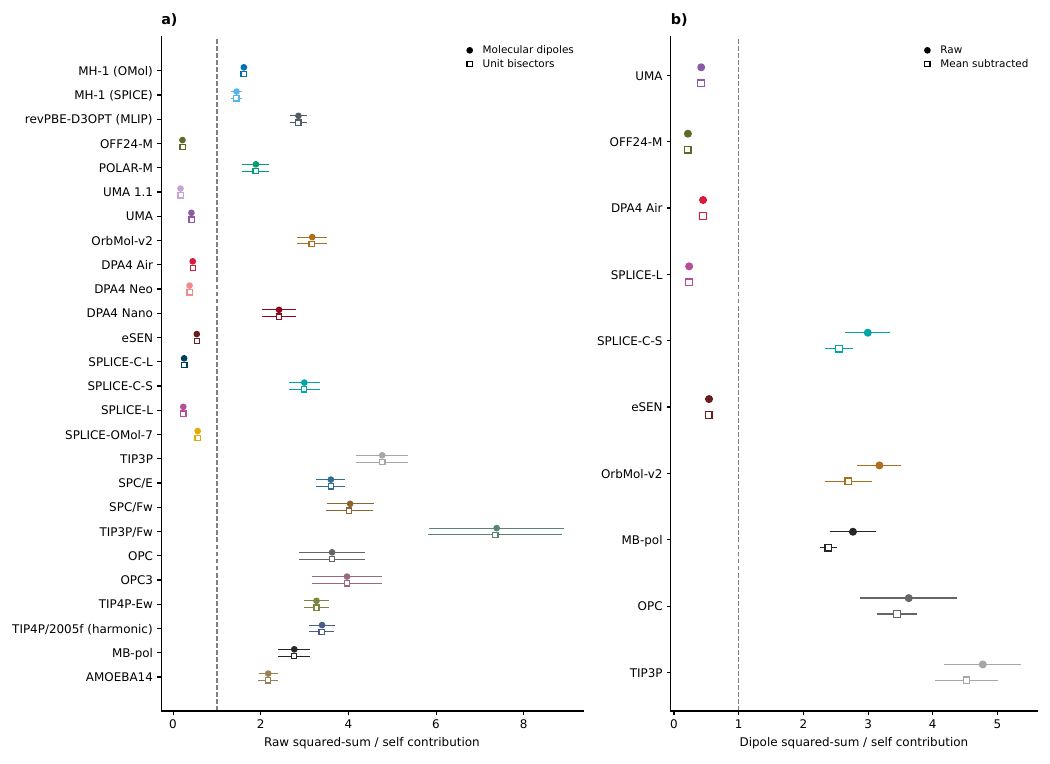}
\caption{Collective orientational cancellation at the nominal ambient
states. (a) Raw squared-sum ratios for common-charge molecular dipoles
and unit geometric bisectors; unity is the independent-isotropic
self-term normalization. (b) Raw and mean-subtracted dipole ratios for
selected models. Mean subtraction changes only the numerator. Error
bars represent between-replica or within-run sampling uncertainties as
specified in Section~\ref{sec:si_estimators}; single-trajectory results
do not measure independent-replica variability. eSEN uses one NVE
trajectory and MB-pol uses three NVE replicas. These finite-cell
geometric comparisons exclude native induced and electronic response.}
\label{fig:si-dipole-correlations}
\end{figure}

\textbf{Figure~\ref{fig:si-dipole-correlations}} compares raw/centered and
dipole/bisector ratios. UMA, OFF24-M, DPA4 Air and SPLICE-L have
small ratios when mean subtraction is removed. The close agreement between
dipole and unit-bisector ratios identifies an orientational effect
without relying on the magnitude of the assigned dipoles. eSEN also has
suppressed ratios ($R_0=0.5416$ for dipoles and 0.5430 for unit
bisectors), but its one NVE trajectory provides no independent-replica test.
The raw cross/self term is $R_0-1$; it does not locate the correlations
in space or supply a model-native dielectric constant.

\begin{figure}[p]\centering
\includegraphics[width=\linewidth,height=.745\textheight,keepaspectratio]{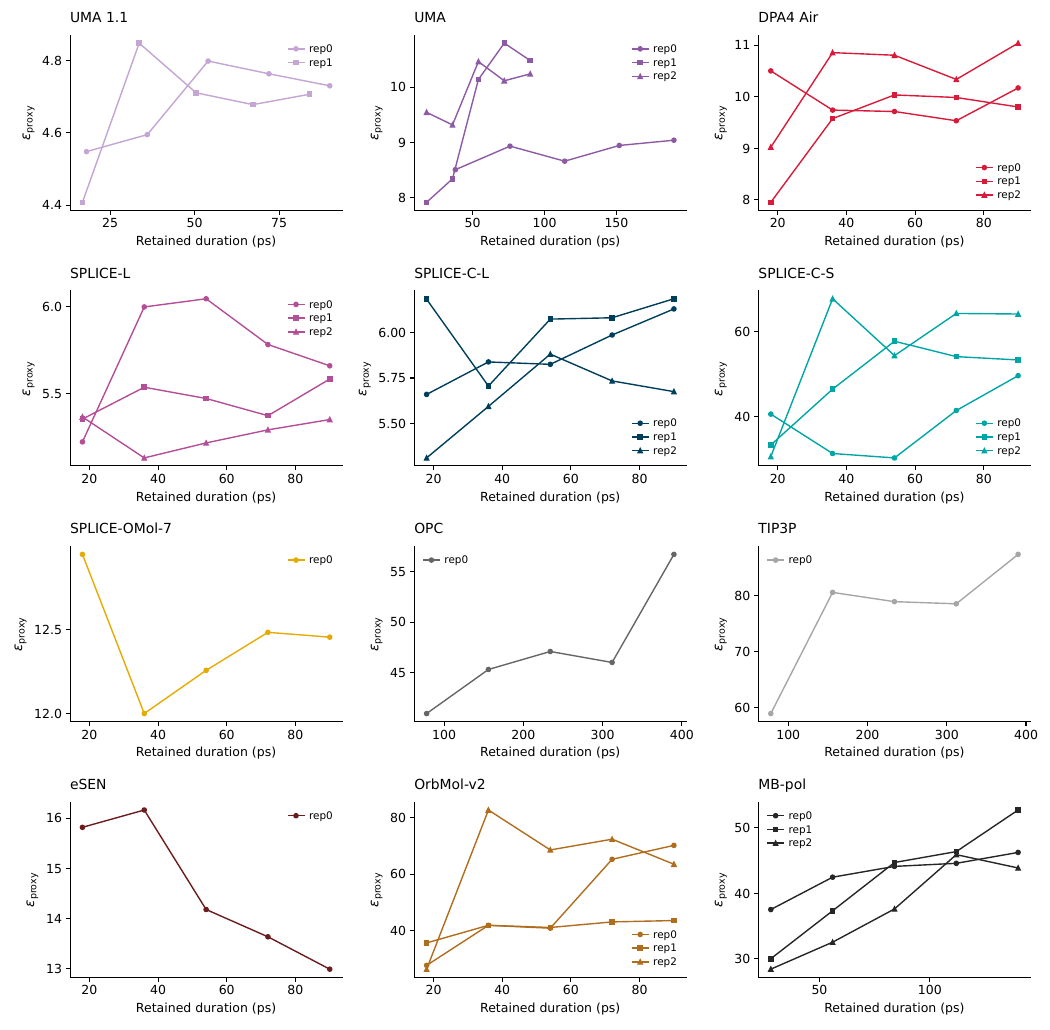}
\caption{Cumulative estimates of the centered fluctuation proxy for
selected MLIPs and empirical references. Each curve represents one
ambient trajectory. Estimates over increasing durations share samples
and each uses its own mean dipole. Duration dependence tests sampling
sensitivity; small finite-trajectory block errors alone do not establish
convergence of collective fluctuations. Measured states and ensemble
assignments are given in \textbf{Table~\ref{tab:si_states}.}}
\label{fig:si_collective_convergence}
\end{figure}

Collective fluctuations are sampled every 50~fs for MH-1, POLAR-M,
OFF24-M, UMA~1.1 and the revPBE-D3OPT MLIP; every 20~fs
for UMA~1.2.1, DPA4, SPLICE, OrbMol-v2, eSEN, SO3LR, AMOEBA14 and
the eight rigid/flexible empirical potentials; and every 40~fs for MB-pol.
The eSEN and SO3LR series use every fourth frame of the 5~fs saved streams.
Whole-trajectory
estimates use the trajectory mean dipole. Each block is centered
independently when estimating within-run errors, so its variance omits
changes between block means. Five-block diagnostics, cumulative estimates
over increasing durations, and half-trajectory comparisons with a common
full-trajectory mean test this sampling sensitivity. The cumulative
estimates in \textbf{Figure~\ref{fig:si_collective_convergence}} share samples;
their duration dependence shows why small block errors do not justify
fine ranking of closely spaced values.

For eSEN, $\varepsilon_{\rm proxy}=13.0\pm1.3$, while the
half-window difference is 3.94. For SO3LR at the ambient state,
the corresponding values are $48.5\pm3.1$ and 16.02. The half-window
changes exceed the block standard errors, so these bars do not
establish convergence. SO3LR's ambient raw and centered dipole
ratios are 2.672 and 2.490. At nominal 290~K, they are 3.378 and
1.079: the smaller centered value reflects substantial sampled mean
polarization and must not be interpreted as raw dipolar
anticorrelation or a converged temperature dependence.

\section{Estimator settings and uncertainty}
\label{sec:si_estimators}
For $n$ replicas with within-run standard errors $s_i$, the combined
within-run error of the mean is $(\sum_i s_i^2)^{1/2}/n$.
Density and viscosity use the larger of this estimate and the
between-replica standard error when both are available. The same rule
is used for scalar structural and collective quantities from UMA~1.2.1,
DPA4, SPLICE and AMOEBA14. MB-pol and OrbMol-v2 also use this rule for
mean $q$, $\epsilon_{\rm proxy}$, uncentered dipole/bisector ratios,
raw diffusion, and $T_2$, and for their structural and relaxation curves.
Their centered-ratio error bars use between-replica variability.
For the other MLIPs with multiple replicas, scalar structural and
collective quantities use between-replica errors. eSEN, SO3LR and single-trajectory
empirical-model results use within-run errors. These measures describe sampling variability;
numerical, fit-choice and state-point limitations are treated separately
below. Overlapping time origins are not independent replicas.

\subsection{Density, compressibility, and thermal expansivity}
NPT density is averaged over the retained terminal windows, with equal
weight for each replica. Compressibility is obtained from NVT
pressure--density fits for both MH-1 heads, POLAR-M, OFF24-M, UMA~1.1
and the revPBE-D3OPT MLIP. Volume fluctuations in NPT are used for
UMA~1.2.1, DPA4, SPLICE, eSEN, AMOEBA14, SPC/Fw, TIP3P/Fw and
TIP4P/2005f, as well as MB-pol, OrbMol-v2 and SO3LR-Tauri-M.
The latter estimator uses the volume sample variance
with $N_{\rm samples}-1$ normalization, divided by
$k_B T\langle V\rangle$, with block/jackknife sampling errors.

OrbMol-v2 uses the terminal 400 saved volume records from each of three
NPT replicas. Variances are calculated separately and then averaged;
differences between replica mean volumes are not pooled into the
equilibrium variance. The estimate is 0.331~GPa$^{-1}$, with a
primary sampling error of 0.030~GPa$^{-1}$. The union of sampling
intervals from the final 400, 300 and 200 records spans
0.283--0.362~GPa$^{-1}$; the displayed symmetric allowance is
0.048~GPa$^{-1}$. Records were intended to be saved every 0.5~ps,
but local restart resets prevent a fully reconstructed global time
axis. This sampling/window-sensitivity allowance is neither a calibrated
confidence interval nor a bound on unsampled slow volume modes.

The pressure--density calculation uses 180 frames from each of three
NVT density states,
separated by 2.5~ps after 50~ps discard. Molecular COM positions and
cell vectors are scaled at fixed internal geometry. Symmetric volume
strains 0.005/0.01 give a Richardson pressure derivative; 0.01/0.02
test sensitivity. The molecular ideal kinetic term uses nominal NVT
temperature. Full periodic energies retain long-range cell response,
including for POLAR. A weighted linear pressure--density fit yields
the 1-bar crossing and compressibility. Pressure uncertainty is the
larger 45/90~ps block SEM; 10,000 resamples of five 90~ps blocks
propagate crossing/slope covariance with fixed fit weights and
$\sqrt{5/4}$ variance calibration. Plotted errors are sampling SDs.
Two-state fits test fit-range sensitivity; they are not extra data.

Thermal expansivity uses the derivative of a quadratic interpolant
through 290, 298.15 and 310~K. Both MH-1 heads, POLAR-M and the
revPBE-D3OPT MLIP use mean volume; the other models use mean density.
The full Jacobian propagates the derivative and normalizing mean,
assuming independent temperature groups. Sparse-stencil truncation and
residual equilibration bias are not included. UMA's NPT clock limitation
and DPA4-Nano's slow volume variation remain relevant despite small
sampling errors.

\subsection{Vaporization enthalpy and monomer references}
Flexible-monomer integration uses coordinates $(r_1,r_2,\theta)$ and
measure $r_1^2r_2^2\sin\theta$. A Hessian-based Gaussian transformation
sets Gauss--Hermite nodes; the full model potential supplies Boltzmann
weights. For MH-1, POLAR-M, OFF24-M and the revPBE-D3OPT MLIP,
orders 10, 16 and 22 test refinement within the intact-water domain:
0.5--1.6~\AA{} bonds and 0.5--2.8~rad angles. Quadrature energies are
reweighted to measured liquid temperatures. Liquid energies are per
water in fixed-density NVE states.
Kinetic terms cancel under the
flexible classical convention; no nuclear quantum correction or
unmeasured liquid $pV$ contribution is introduced.

Single-point gas and periodic-liquid calculations check that the energy
reference and arithmetic conventions are consistent before subtraction.
For UMA, the composition embedding is averaged over the actual atoms
in the configuration. DPA4 atomic energy outputs are summed in double
precision. The revPBE-D3OPT MLIP uses its own isolated-monomer energy;
its monomer error therefore contributes to the vaporization estimate.

eSEN uses one 1000-water NVE trajectory over 10--100~ps, comprising
1801 thermodynamic records at a mean temperature of 300.344~K.
The order-22 monomer quadrature is reweighted to this temperature;
the gas and $RT$ terms are also evaluated at the temperature paired
with each liquid-energy block. The model and energy convention match
the periodic-frame check: before additive elemental references,
three bulk NVT-frame energies are reproduced within
$1.49\times10^{-5}$~kJ/mol-water. NPT, NVT and NVE use the same
documented model and driver. The sampling estimate is the maximum
of paired four-, five- and eight-block vaporization-enthalpy standard
errors and the five-block liquid-energy standard error; the
numerical allowance is added separately. This gives
$11.723\pm0.004$~kcal/mol (\textbf{Table~\ref{tab:si_esen_hvap_nve}}),
with within-trajectory uncertainty rather than replica variability.
As time-window diagnostics, retaining 50--100~ps instead changes the
estimate by 0.0054~kcal/mol, and the two halves differ by
0.013~kcal/mol. Their mean temperatures also differ by 0.97~K;
these comparisons test time and sampled-state sensitivity, not
independent-replica reproducibility.
\begin{table}[ht]
\centering\small
\caption{Components of eSEN's classical vaporization enthalpy at the measured NVE temperature. The estimate is $\langle U_{\rm gas}\rangle-\langle U_{\rm liq}\rangle/N+RT$, without a nuclear-quantum correction. The uncertainty combines within-trajectory blocking and numerical allowance as described in the text; it does not establish independent-replica reproducibility or bound all finite-time effects.}
\label{tab:si_esen_hvap_nve}
\begin{tabular}{lr}
\toprule
Quantity & eSEN\\
\midrule
Measured temperature (K) & 300.34\\
Liquid potential energy (kcal/mol water) & -14.005520\\
Thermal monomer potential energy (kcal/mol) & -2.879580\\
$RT$ (kcal/mol) & 0.596845\\
$\Delta H_{\rm vap}$ (kcal/mol) & $11.723 \pm 0.004$\\
\bottomrule
\end{tabular}

\end{table}

For AllScAIP, a gas reference matching the BOO-modified liquid potential
has not been established, so no vaporization enthalpy is assigned to
that variant.

SPLICE uses FP32 monomer quadrature plus the mean gas-phase
$U_{\mathrm{TF32}}-U_{\mathrm{FP32}}$ under FP32 Boltzmann weights, with
TF32-enabled liquid evaluations. Here the energy subscripts distinguish
TF32-enabled evaluations from standard FP32 evaluations.
This approximates the gas energy offset without resampling the
canonical distribution of the TF32-enabled potential. Its uncertainty interval adds
sampling standard error and a separate precision-sensitivity allowance.
For models other than eSEN and SPLICE, the interval uses the maximum of the available
replica/block sampling errors and numerical allowance. UMA~1.2.1,
DPA4 Air, SPLICE and eSEN block estimates evaluate the gas and $RT$ terms at
the temperature paired with that block's liquid potential energies.
These intervals exclude model error in the monomer and thermodynamic
bias from using a fixed-density liquid state that may differ from the
1-bar state. MB-pol's vaporization enthalpy is instead the published
classical value specified in Section~\ref{sec:si_protocols}; the local
NPT thermodynamic uncertainties do not apply to that literature value.

\subsection{Diffusion and viscosity}
Translational mean-squared displacements use unwrapped coordinates,
remove centroid drift, and average over molecules and time origins.
Molecular centers of mass are used for UMA~1.2.1, DPA4 Air/Neo, AMOEBA14 and
SPLICE; oxygen coordinates are used for the other models.
The primary 10--30~ps fit requires positive slope, $R^2\geq0.98$ and
logarithmic exponent 0.8--1.2. Alternative 5--20, 10--40, 20--50 and
50--100~ps fits are saved when supported. Two-half/four-block diagnostics
provide sampling errors, not the full fit-window sensitivity.

The Yeh--Hummer correction uses each model's viscosity and measured
state.\cite{s060} For MH-1, POLAR-M, OFF24-M, UMA~1.1,
OrbMol-v2 and the revPBE-D3OPT MLIP, it uses the group mean $T/L$
divided by the mean viscosity. UMA~1.2.1, DPA4 Air/Neo, AMOEBA14 and SPLICE
are corrected per run before equal-replica averaging. eSEN and SO3LR
use their single trajectories' matched diffusion, viscosity, measured
temperature and box size. These and the single-run empirical-model
corrections combine diffusion sampling error with the
asymmetric viscosity interval and a temperature allowance. Temperature
is varied jointly in the correction and experimental reference. For
per-run corrections, sensitivity envelopes are averaged without an
additional $1/\sqrt n$ reduction. Corrected diffusion is omitted when
the trajectory or viscosity estimate fails the fit-quality criteria.
SO3LR at nominal 277.15~K has a logarithmic MSD exponent of 0.780,
below the adopted diffusive-regime criterion, so corrected diffusion
is omitted at that state.
The analyzed 40~fs MB-pol records contain no saved velocities;
no viscosity is assigned from their sparsely sampled coordinates,
and their raw diffusion is retained without Yeh--Hummer correction.
The eSEN NVE trajectories contain saved velocities and support
viscosity and corrected diffusion in the main comparison.
\textbf{Table~\ref{tab:si_esen_nve}} gives the temperature series.

Transverse-current viscosity uses molecular COM positions and velocities,
four cubic reciprocal shells with integer squared lengths 1--4,
16 wavevector directions in total and two transverse components.\cite{s061} Covariances
are pooled with lag-dependent origin counts and normalized at zero lag.
The fitted hydrodynamic form is
\begin{equation}
C''+\tau^{-1}C'+\nu k^2\tau^{-1}C=0,
\qquad C(0)=1,\quad C'(0)=0,
\end{equation}
with $\eta[\mathrm{mPa\,s}]=0.01\rho[\mathrm{g\,cm^{-3}}]
\nu[\text{\AA}^2/\mathrm{ps}]$. Positive fits whose parameters do not reach the imposed bounds require
weighted $R^2\geq0.90$ and RMSE $\leq0.08$, with tail/window checks.
For MH-1, POLAR-M, OFF24-M, UMA~1.1, OrbMol-v3 and the
revPBE-D3OPT MLIP, velocities are reconstructed by centered coordinate
differences at native cadence, using four nonoverlapping windows of
at most 20~ps. OrbMol-v2 uses saved atomic velocities converted to
\AA/ps and mass-averaged to molecular centers of mass. Four evenly
spaced native-cadence windows have length equal to the smaller of
100~ps and one-quarter of the retained trajectory (22.5~ps near ambient
temperature). UMA~1.2.1, DPA4 Air/Neo, SPLICE, eSEN, SO3LR, AMOEBA14 and the rigid/flexible
empirical potentials use saved velocities and four windows of at most
100~ps, shortened to fit the available trajectory. eSEN and SO3LR
use native 5~fs saved velocities and four 22.5~ps windows for their
90~ps retained ambient trajectories. Correlations extend
to 5~ps, or less for short windows.

\begin{figure}[p]\centering
\includegraphics[width=\linewidth,height=.745\textheight,keepaspectratio]{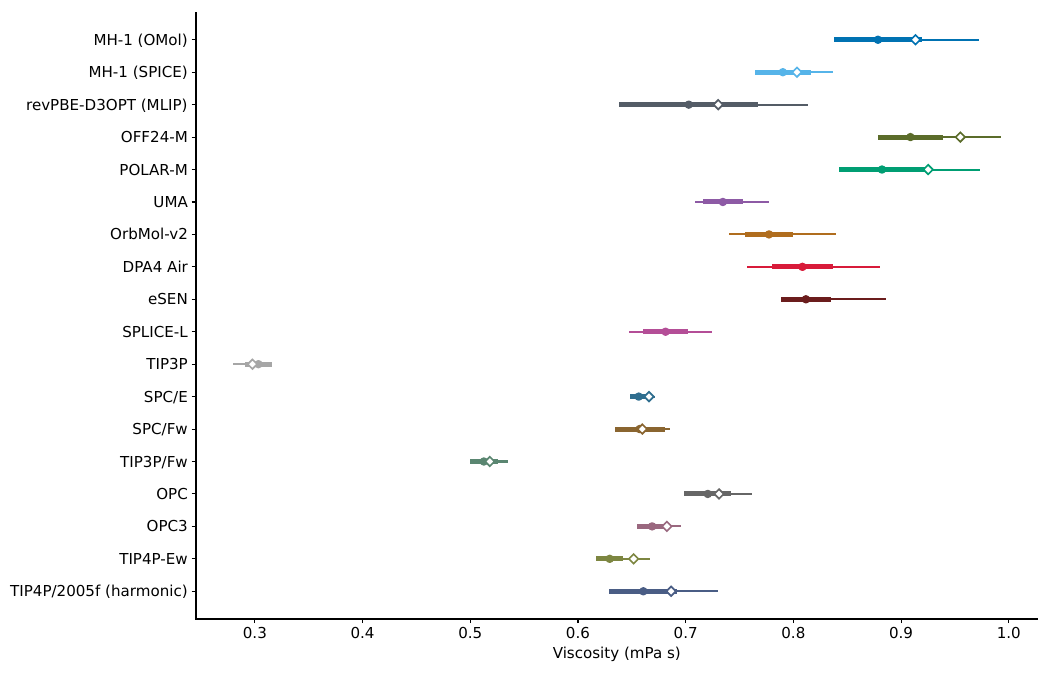}
\caption{Ambient viscosity sampling and extrapolation sensitivity.
Filled circles show four-shell central estimates and open diamonds
show three-shell estimates where available. Thick intervals represent sampling
uncertainty; thin intervals include three-/four-shell fit sensitivity
and sampling uncertainty. Across replicas, the per-run sensitivity
bounds are retained without treating them as independent sampling noise.
These intervals do not establish box-size convergence.
State-specific temperatures, accepted trajectory counts and uncertainty
components are provided in the transport tables.}
\label{fig:si_viscosity}
\end{figure}

The reported viscosity is the four-shell extrapolation. The outer interval is the
union of three-/four-shell sampling intervals; the inner interval shows
sampling only (\textbf{Figure~\ref{fig:si_viscosity}}). This checks extrapolation
choice without proving box-size convergence. Corrected diffusion
propagates the viscosity bounds nonlinearly; the larger arm may be
displayed symmetrically, with both arms retained in the data.

\subsection{Rotation and hydrogen-bond recurrence}
The bisector $C_2$ fit starts at the first crossing below 0.8 after
0.1~ps and ends at the subsequent crossing below 0.1. It requires at
least eight samples, 0.1~ps span, zero baseline, $0\leq A\leq2$ and
$R^2\geq0.95$, plus decay/tail checks. Unresolved decays have no fitted
$T_2$. This parameter is not an integral, O--H spectroscopic, or collective
dielectric relaxation time. MB-pol uses 40~fs sampling; OrbMol-v2,
eSEN and SO3LR use 20~fs, with four contiguous blocks for within-run
diagnostics. eSEN follows the standard fit criterion: its ambient
fit spans 0.10--2.62~ps and gives $T_2=1.268\pm0.025$~ps from
within-run fitted-block variation. SO3LR's decays are unresolved
at nominal 277.15 and 290~K. Its ambient and 310~K full-curve fits
give 5.37 and 3.66~ps, respectively, but no reliable block-fit
uncertainty is available. These values are therefore omitted from
scalar comparisons with error bars; an integral standard error is
not substituted for a fit standard error.

Intermittent hydrogen-bond correlations divide the number of identities
bonded at both endpoints by bonded origins eligible at that lag.
The strict distance/angle thresholds are given in Methods. Native-lag
trapezoidal integration stops at 9~ps. This finite recurrence integral
allows bond breaking and reformation; it is not a continuous bond
lifetime. Comparisons use shared supported lags;
differences from MB-pol do not interpolate through unresolved initial
decay. Continuous-survival diagnostics
require the identity at every saved frame and remain cadence dependent.
The eSEN NVE recurrence series uses 20~fs analysis spacing.
Sub-grid breaking and reformation remain unresolved by any finite
sampling interval. SO3LR's ambient intermittent correlation has a
tail of 0.127 through 22.5~ps, so its displayed curve does not
establish a converged exchange lifetime. Rotational and hydrogen-bond
curves, fit diagnostics and finite-window recurrence integrals are
supplied with the numerical data.

\section{Geometry-resolved interaction errors}
\label{sec:si_isomers}
The 20 cluster geometries comprise one dimer, one trimer, three tetramers, seven
pentamers and eight hexamers, requiring 776 nonempty subset evaluations.
All fragments are isolated neutral singlets at frozen parent coordinates.
The accompanying table contains signed 2B--6B errors for all 17 methods.
Every parent has equal weight; orders beyond its size are structural zeros.
Units are kcal/mol per cluster and monomer deformation is excluded.

Tetramer/pentamer references were reconstructed from MB-pol contributions
and plotted errors; independent printed totals agree
within 0.00057~kcal/mol. Graphical precision estimates of 0.02/0.03~kcal/mol
per order are not statistical errors. Numerical hexamer references and
published $\omega$B97M-V errors are used directly.\cite{s062,s063}
The reference values used in these calculations are provided in the
numerical supplement.

The revPBE-D3OPT molecular calculation uses PySCF~2.10.0/GPU4PySCF~1.4.3,
aug-cc-pVQZ, density fitting with the software-selected auxiliary basis,
grid level~6, SCF energy tolerance $10^{-11}$~Hartree and orbital-gradient
tolerance $10^{-7}$, without counterpoise correction. Zero-damping D3
parameters are $s_6=1$, $s_8=1.21$, $r_{s,6}=0.923$, $r_{s,8}=1$ and
$\alpha=14$.\cite{s038} The reported energies use $s_9=0$;
$s_9=1$ tests sensitivity to three-body dispersion, whose convention in
the MLIP training calculations is unresolved. Grid, density-fitting
and triple-/quadruple-zeta checks change individual orders by at most
0.00134, 0.000128 and 0.0919~kcal/mol, respectively.

Numerical precision is model specific. SPLICE, AllScAIP and eSEN
fragment calculations use FP32 model parameters.
AllScAIP/eSEN omit additive elemental baselines
before interaction-energy subtraction. UMA uses the composition averaging
described above. DPA4's network and accumulation use FP64, with some
auxiliary buffers at native precision. An FP64 prism calculation for eSEN changes
any order by at most 0.000271~kcal/mol. AllScAIP retains measurable
orientation sensitivity (up to about 0.40~kcal/mol in a checked body order,
despite small total-energy changes); its tabulated results use the canonical
benchmark orientation.
These AllScAIP fragment energies use the native binary-BOO potential,
not the modified bulk variant in Section~\ref{sec:si_allscaip_modification}.
eSEN fragments use the PyTorch checkpoint, whereas its bulk simulations
use a JAX port. Agreement of selected energies supports the monomer
reference convention but does not establish full force or
configuration-space equivalence between these implementations.

\begin{figure}[p]\centering
\includegraphics[width=\linewidth,height=.745\textheight,keepaspectratio]{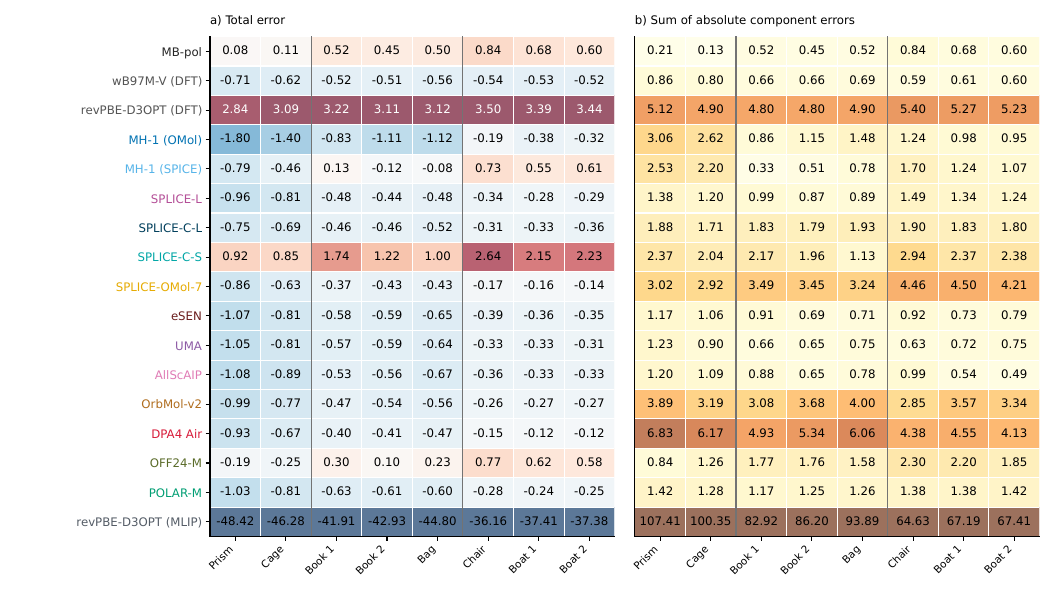}
\caption{Geometry-dependent compensation for the eight hexamers.
(a) Signed total interaction-energy error. (b) Sum of absolute 2B--6B
errors within each geometry. Values are in kcal/mol per hexamer and
exclude monomer deformation. Shading saturates at $\pm3$ and 8,
respectively; annotations retain uncapped values. Compact (prism/cage),
intermediate (books/bag) and cyclic (chair/boats) groups are separated.}
\label{fig:si_hexamer_total_and_component_errors}
\end{figure}

\begin{figure}[p]\centering
\includegraphics[width=\linewidth,height=.745\textheight,keepaspectratio]{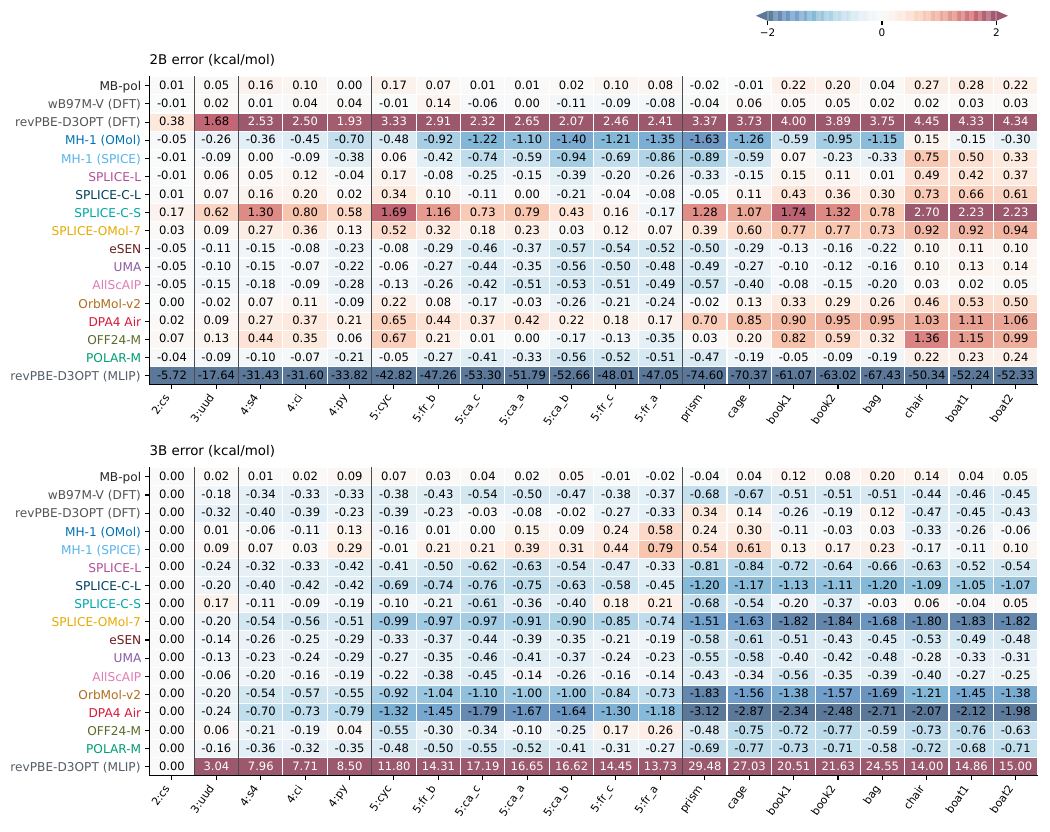}
\caption{Signed two- and three-body interaction-energy errors for all
20 geometries and 17 methods, in kcal/mol per cluster. Columns follow
increasing cluster size; hexamers are ordered prism, cage, book~1,
book~2, bag, cyclic chair, cyclic boat~1 and cyclic boat~2. Shading
saturates outside $\pm2$, while labels show uncapped values rounded to
two decimal places. Full-precision values are provided in
\texttt{isomer\_errors\_all20.csv}. Structurally absent orders are
shown as 0.00. The SI includes additional methods beyond the selected
main-text comparison.}
\label{fig:si_orders_low}
\end{figure}

\begin{figure}[p]\centering
\includegraphics[width=\linewidth,height=.745\textheight,keepaspectratio]{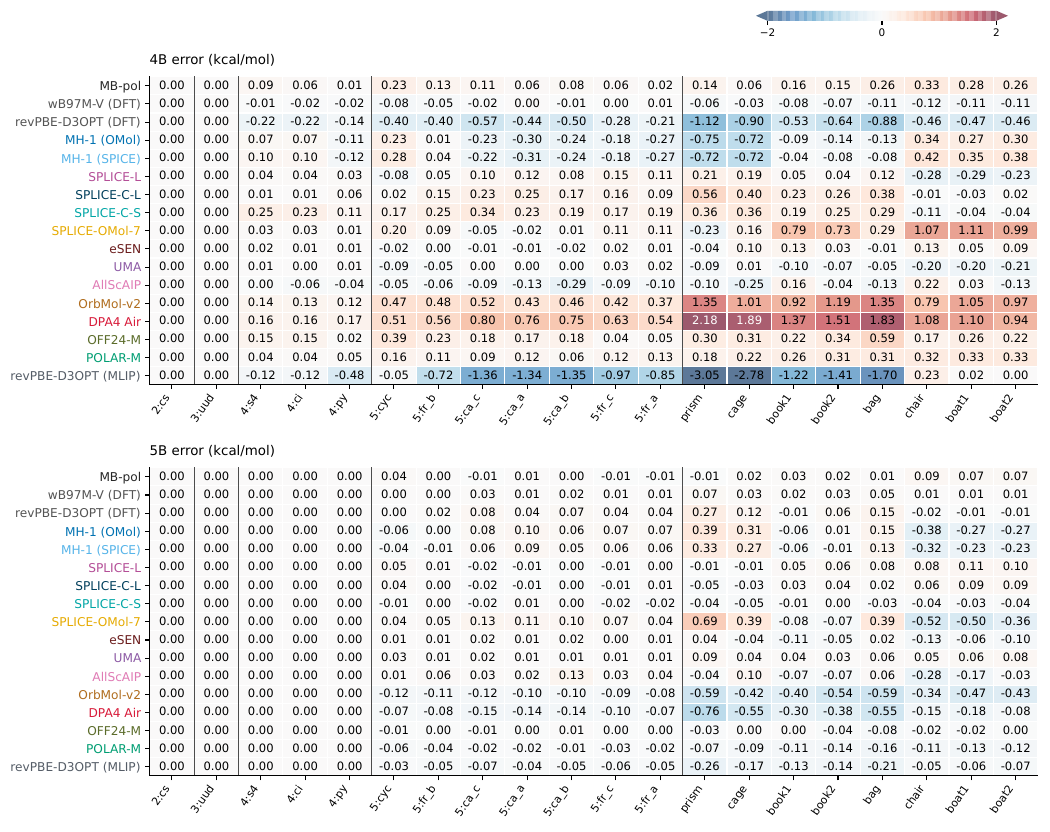}
\caption{Signed four- and five-body interaction-energy errors, using
the geometry order, units, numerical-label convention and $\pm2$
shading limits of \textbf{Figure~\ref{fig:si_orders_low}.} Opposite signs across
configurations can conceal substantial errors in a small signed mean.
AllScAIP fragment calculations use the native potential and canonical
geometry orientations; the modified bulk diagnostic is described
separately in Section~\ref{sec:si_allscaip_modification}. Its measured
orientation sensitivity is documented in Section~\ref{sec:si_isomers}.}
\label{fig:si_orders_mid}
\end{figure}

\begin{figure}[p]\centering
\includegraphics[width=\linewidth,height=.745\textheight,keepaspectratio]{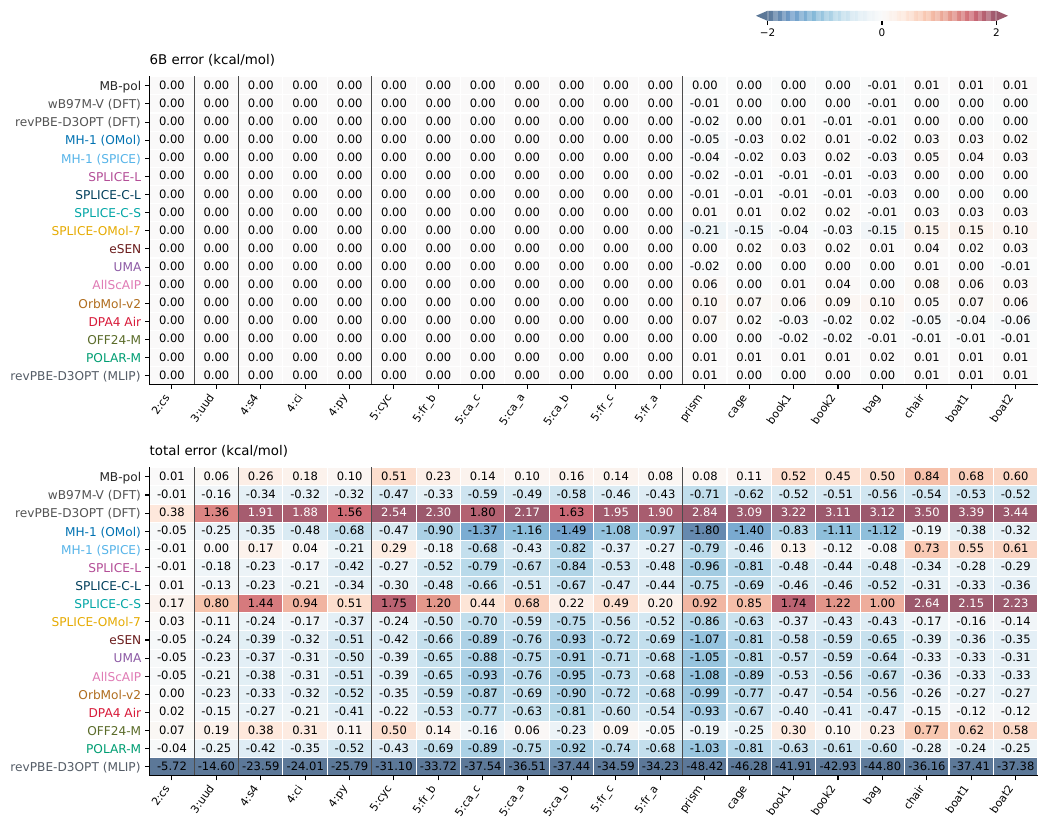}
\caption{Signed six-body and total interaction-energy errors, using
the geometry order and $\pm2$ shading limits of
\textbf{Figure~\ref{fig:si_orders_low}.} Total errors include every order through
6B and exclude monomer deformation. Labels show uncapped values,
including the large errors of the revPBE-D3OPT MLIP; the shared color
scale is not a bound on their magnitude.}
\label{fig:si_orders_high}
\end{figure}

\textbf{Figure~\ref{fig:si_hexamer_total_and_component_errors}} exposes compensation
between orders; \textbf{Figs.~\ref{fig:si_orders_low}--\ref{fig:si_orders_high}}
resolve signed errors across all geometries. Within-order cancellation is
distinct: MH-1/OMol's small mean 3B error hides opposite compact/cyclic
signs, as does SPLICE-L's mean 2B error
(\textbf{Table~\ref{tab:si_within_order_cancellation}}). Cyclic structures are
particularly revealing for OFF24 and several SPLICE variants, but are
not universally the hardest cases.

SPLICE-C-S underbinds cyclic hexamers by 2.34~kcal/mol versus 0.89 for
prism/cage, favoring compact arrangements relative to the reference despite
overall underbinding. OMol-7 has cyclic total MAE 0.16 but summed component
errors 4.39~kcal/mol. Such geometry-dependent compensation offers a plausible
connection to packing and local-order errors. It does not predict density
alone: MB-pol, SPLICE-L and OMol-7 have similar compact--cyclic total-error
contrasts despite differing liquid densities. Cluster minima do not measure
rearrangement barriers or explain the collective dipole anomalies.
\begin{table}[t]
\centering
\small
\caption{Cancellation between configurations within a body order. All values are errors relative to the adopted coupled-cluster references, in kcal/mol per cluster. Mean and MAE give equal weight to all 20 isomers; orders absent for a smaller cluster are structurally zero. The last two columns are signed means over prism/cage (two geometries) and chair/boat~1/boat~2 (three geometries). Near-zero overall means conceal oppositely signed errors. These are distinct from compensation between different body orders within one geometry. Monomers are frozen in their parent geometries; intramolecular deformation is excluded.}
\label{tab:si_within_order_cancellation}
\begin{tabular}{llrrrr}
\hline
Model & Order & Mean & MAE & Prism/cage & Cyclic \\
\hline
MH-1/OMol & 3B & +0.033 & 0.145 & +0.269 & -0.218 \\
SPLICE-L & 2B & +0.004 & 0.191 & -0.244 & +0.427 \\
\hline
\end{tabular}

\end{table}

\section{Liquid--vapor interface}
\label{sec:si_interface}
The 512-water slab is initialized from the published
\path{canonical/VLEn512.data} configuration in a
$20\times20\times100$~\AA$^3$ cell.\cite{s064} LAMMPS
\path{patch_10Dec2025-380-g50e46bea6d-modified} with Kokkos~5.0.0
uses the compiled MH-1 OMol head and 6~\AA{} cutoff. Velocity seeds are
2026082501--2026082503; initial linear/angular momentum is removed, with
no momentum removal during production. The temperature is 400~K;
thermostat parameters are given in Methods. Each trajectory provides
1~ns after 25~ps equilibration. Force evaluation uses mixed precision,
with TF32 enabled for the first 100~ps of analyzed production and
disabled thereafter.

\begin{figure}[p]\centering
\includegraphics[width=\linewidth,height=.745\textheight,keepaspectratio]{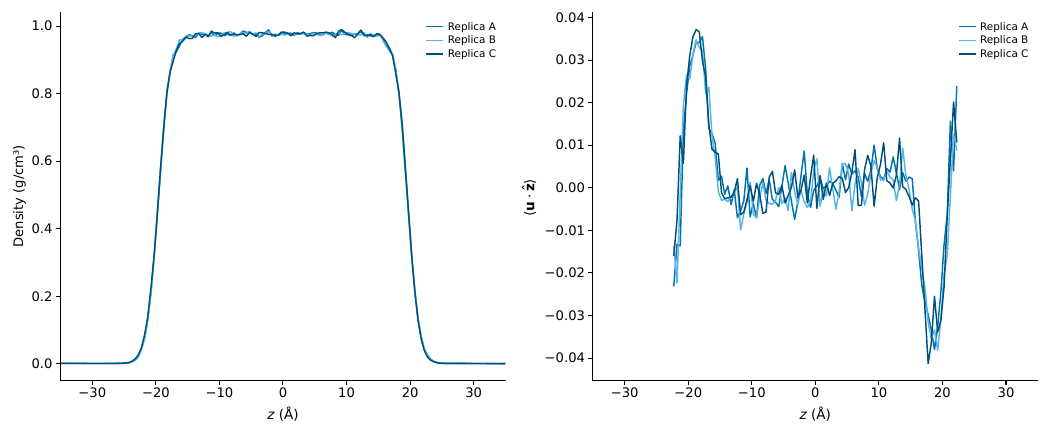}
\caption{MH-1/OMol interface diagnostics: density and signed geometric
bisector-orientation profiles for each of the three 400~K trajectories.
Curves use the same slab-centering convention and sampling duration.
Orientation is shown only in bins with density at least
0.02~g\,cm$^{-3}$ and at least five occupied blocks in every replica.
Mean orientation in the slab interior and blocking information are
provided in the numerical data. These profiles describe molecular
orientation and do not directly determine the interfacial electric field.}
\label{fig:si_interface}
\end{figure}

Profiles are centered on the circular mean oxygen-$z$ coordinate, using
0.5~\AA{} bins and the signed projection of each unit molecular bisector
on laboratory $+z$. Twenty 50~ps blocks per
replica span 25--1025~ps; 10/100~ps blocks test sensitivity.
The interior is $|z|\leq10$~\AA{}. Orientation bins require density
at least 0.02~g\,cm$^{-3}$ and five occupied blocks in every replica.
\textbf{Figure~\ref{fig:si_interface}} shows the replica profiles. Interior-orientation
and blocking results are provided in the numerical supplement. Main-text
shading spans replica means. Published MB-pol/DNN profiles provide
qualitative comparisons because their precise temperature and dipole
construction could not be established from the reported
panel.\cite{s065} Molecular orientation alone does not
determine the interfacial electric field.

\par\Needspace{12em}
\phantomsection\label{si-bibliography}
\phantomsection

\clearpage
\phantomsection\addcontentsline{toc}{section}{Supplementary figures}
\clearpage

\clearpage

\clearpage

\clearpage

\clearpage

\clearpage

\clearpage

\clearpage

\clearpage

\clearpage

\clearpage

\clearpage

\clearpage

\clearpage

\clearpage

\clearpage

\clearpage

\clearpage

\clearpage

\end{document}